\documentclass[12pt]{article}
\usepackage{tikz}
\usetikzlibrary{decorations.pathreplacing,fit,backgrounds}\usepackage{enumitem}
\usepackage{amsmath,amssymb,setspace,amsfonts,enumitem,fullpage,amsthm,color,bm}
\usepackage[longnamesfirst]{natbib}
\usepackage{palatino}
\usepackage[margin=10pt,labelfont=bf,labelsep=endash,justification=raggedright,singlelinecheck=false]{caption}
\usepackage[colorlinks]{hyperref}
\usepackage[dvipsnames]{xcolor}
\usepackage{titlesec}
\usepackage{chngcntr}
\usepackage{apptools}
\usepackage{adjustbox}
\usepackage{comment}
\AtAppendix{\counterwithin{lemma}{section}}
\AtAppendix{\counterwithin{proposition}{section}}
\allowdisplaybreaks
\definecolor{dark-blue}{rgb}{0.15,0.15,0.75}
\hypersetup{pdftitle={Coup Stability},citecolor=dark-blue,urlcolor=BrickRed,linkcolor=dark-blue}
\makeatletter
\renewcommand\@seccntformat[1]{\csname the#1\endcsname.{\hskip.7em\relax}}
\renewenvironment{proof}[1][\proofname]{\par\pushQED{\qed}\normalfont\topsep6\p@\@plus6\p@\relax\trivlist\item[\hskip\labelsep\bfseries#1\@addpunct{.}]\ignorespaces}{\popQED\endtrivlist\@endpefalse}
\makeatother

\newtheorem{theorem}{Theorem}
\newtheorem{corollary}{Corollary}
\newtheorem{lemma}{Lemma}
\newtheorem{proposition}{Proposition}

\theoremstyle{definition}

\titlespacing\section{0pt}{10pt plus 2pt minus 2pt}{4pt plus 2pt minus 2pt}
\titlespacing\subsection{0pt}{6pt plus 2pt minus 2pt}{2pt plus 2pt minus 2pt}

\renewcommand{\epsilon}{\varepsilon}

\definecolor{PennBlue}{RGB}{001,031,091}
\definecolor{PennRed}{RGB}{153,0,0}
\usepackage{hyperref}
\usepackage{xurl}
\hypersetup{
	pdfborder = {0 0 0},
    colorlinks,
    citecolor=PennBlue,
    filecolor=PennRed,
    linkcolor=PennBlue,
    urlcolor=PennBlue
}

\usepackage[dvipsnames,svgnames,table]{xcolor}
\definecolor{CombinatoricaAqua}{HTML}{00698C}
\definecolor{CombinatoricaBlue}{HTML}{3A3293}
\definecolor{CombinatoricaBrown}{HTML}{66220C}
\definecolor{CombinatoricaRed}{HTML}{DF2A27}
\definecolor{HarvardCrimson}{rgb}{0.6471, 0.1098, 0.1882}

\usepackage{tikz}
\usepackage[justification=centering]{caption}
\usepackage{float}
\usepackage{graphicx}
\usepackage{booktabs}

\setcitestyle{round}

\newcounter{excount}

\begin{document}

\title{Stable Leadership and Coups in Political Networks}
\author{Matthew O. Jackson\thanks{Stanford University and Santa Fe Institute. 
} \and Shahir Safi\thanks{New Economic School. 
} \and Konstantin Sonin\thanks{University of Chicago; ksonin@uchicago.edu. 
}}
\date{December 2026}

\maketitle

\thispagestyle{empty}

\begin{abstract}
\fontsize{10}{10}\selectfont \baselineskip0.55cm 
\noindent Power often changes hands not through elections but through a ``coup'' within a limited elite. In a military junta, parliamentary faction, or corporate board, the security of the incumbent depends on both the number of supporters and their proximity. We study structural foundations of political stability within an elite connected by a network. We identify networks that admit a coup-stable leader: one whom no majority of the elite prefers to replace. First, we provide a counter-example that identifies the sorts of cycles in networks that preclude existence of a coup-stable leader.  Second, we extend the classic median voter theorem to several classes of networks that go well beyond linear trees and median networks.  Third, we show that a stable leader need not be a network median: a leader with many connections, whose connections are shared with potential challengers, or who is close to a majority of the elite can be protected from being replaced. Finally, we show that networks admitting coup-stable leaders differ in robustness: in a hierarchy (a tree), a leader can often be deposed by adding a single link, while a leader in a core-periphery (split) network can withstand far more substantial changes, as long as the leader's own ties to the core are left intact. Our results shed light on survival strategies of leaders who control elite network connections.
\end{abstract}

\textbf{JEL Classification:} D74, D72, D85, P16, C71

\textbf{Keywords:}  political economy;  networks; leaders; coups; stability; Condorcet winner.

\setcounter{page}{0}
 \clearpage

\baselineskip.65cm
\setcounter{section}{1}\selectfont
\setcounter{page}{1}
\section*{Introduction}
\label{sec:intro}

Leaders are often removed not by voters or mass movements but by a group of key individuals that surrounds them.
In May 1940, a revolt of Conservative MPs in the House of Commons ended Neville Chamberlain's premiership, and Winston Churchill formed an all-party coalition without an election \citep{Lukacs1999}.
In October 1964, Nikita Khrushchev was removed from the Soviet leadership by his colleagues in the party Presidium, in a move organized while he was on holiday \citep{Taubman2003}. In December 1981, General Roberto Viola was removed as president of Argentina by his fellow junta members, led by Army commander Leopoldo Galtieri \citep{Lewis2002}.
In January 1999, the management committee of \emph{Goldman Sachs}, at the instigation of Henry Paulson, ousted Jon Corzine as chief executive months before the firm's public offering \citep{Ellis2008}.
In July 2026, after a wave of ministerial resignations and mounting pressure from Labour MPs, Keir Starmer gave way to Andy Burnham, who became prime minister without a general election \citep{PBS2026}.

These episodes share three features.
The replacement takes place inside an existing elite, such as a management committee, a parliamentary party, or a ruling military junta.
It requires coordinated action by a sufficiently large fraction of that elite.
And, the members of the elite are tied to one another by long-standing personal, professional, regional, ideological, and institutional connections, which exist before and independently of the challenge.
The network of those connections shapes who is willing to support whom: closeness to a candidate means shared information, shared interests, and shared exposure to the candidate's success or failure.
Coups against autocrats are an extensively documented instance of this phenomenon \citep{Huntington1968,Tullock1971,Svolik2012,francois2015power}, but they also appear in corporate boards, partnerships, ruling parties, and legislative coalitions.
We use ``coup'' broadly, for any replacement of a leader through the action of a majority of an elite, whether by force, by a vote of no confidence, by a party revolt, or by a board resolution. 

British politics illustrates how common such episodes are, even in a stable democracy where elections are the formal route to office.
Over the past 150 years, governments have repeatedly fallen and formed without a general election.
Rosebery succeeded Gladstone in 1894, and Balfour succeeded Salisbury in 1902.
Asquith was replaced by Lloyd George in December 1916 \citep{Turner1992}.
The vote of Conservative MPs at the Carlton Club in 1922 ended Lloyd George's coalition and brought Bonar Law to office \citep{Morgan1979}.
The Labour government fell in 1931, and a National Government was formed under MacDonald with Conservative and Liberal support \citep{Williamson1992}.
Chamberlain gave way to Churchill's coalition in 1940.
Later insid turnovers include Eden to Macmillan after Suez in 1957, Macmillan to Douglas-Home in 1963, Wilson to Callaghan in 1976, Thatcher to Major in 1990, and Blair to Brown in 2007.
In the last decade alone, Cameron gave way to May in 2016, May to Johnson in 2019, Johnson to Truss and then Sunak in 2022, and Starmer to Burnham in 2026.
Some of these changes were orderly successions and others were revolts.
Several were ratified by elections within months, but in each case the leader was replaced, or the governing coalition was reshaped, by a decision within a small, densely connected elite and not by the voters.

In this paper, we introduce a network-based theory of coups and leadership stability for such elites. The elite is embedded in a network of personal, professional, ethnic, military, and bureaucratic ties through which access to power, information, and resources flows. The key to our analysis is that elite members' preferences over who leads them are defined by the network: each member prefers a leader who is closer to them.
The evidence of the impact of position and proximity in a political network is extensive and wide, covering politicians, families, lobbyists, and firms 
(e.g., see, for example, \citealp{fisman2001estimating,dal2009political,bertrand2014whom,acemoglu2016value,victor2017oxford,fafchamps2017politicians,saia2018random,battaglini2020effectiveness,canen2023social}).

A challenger's ability to organize a successful coup therefore depends on who prefers the challenger to the incumbent, and this is determined by the network structure. We define a leader to be \emph{coup-stable} if no other member of the elite is preferred to the leader by a strict majority; a rival so preferred \emph{defeats} the leader and a coup by that rival succeeds. This is an extension of the classic notion of a Condorcet winner to distance-based preferences on a network \citep{HansenThisse1981,demange1982single,bandeltbarthelemy1984}. We characterize a variety of large classes of network architectures that admit coup-stable leaders, and show by example that certain types of networks with chordless cycles can rule one out.

Stable leadership on networks can arise from two distinct logics.  One logic stems from 
networks that have that have highly central nodes (medians, local hubs and bridge nodes) that either outright defeat every other node by a majority, or are unbeatable.  
We call this \emph{stability from centrality} and this includes networks such as hierarchies (trees), as well as more general varieties of modular and partitionable networks. Stability follows a logic reminiscent of the standard median voter theorem on a one-dimensional policy space \citep{black1948}: there is a well-defined median (a node minimizing the total distance to all other nodes) that never loses a majority vote to any other node. 
Previous work showed that trees \citep{demange1982single} and cube-free median networks \citep{bandeltbarthelemy1984,buechel2014} admit Condorcet winners. 
We extend such results to median networks that contain cubes, and to a much more general class of modular networks that omit certain problematic cycles, as well as to a general class of partitionable networks. 
We show that in fact broad classes of networks admit coup-stable leaders via this sort of logic.  We identify  a general ``local hub'' condition (a median through whose neighbors the supporters of every rival are reached), which we show makes a node coup-stable.
We also provide a ``Partition Theorem'' in which there is a natural most central node---a node whose removal splits the elite into sub-majority groups---that is coup-stable.  That node need not necessarily be a median.  

\begin{figure}[t!]
\centering
\includegraphics[width=0.7\textwidth]{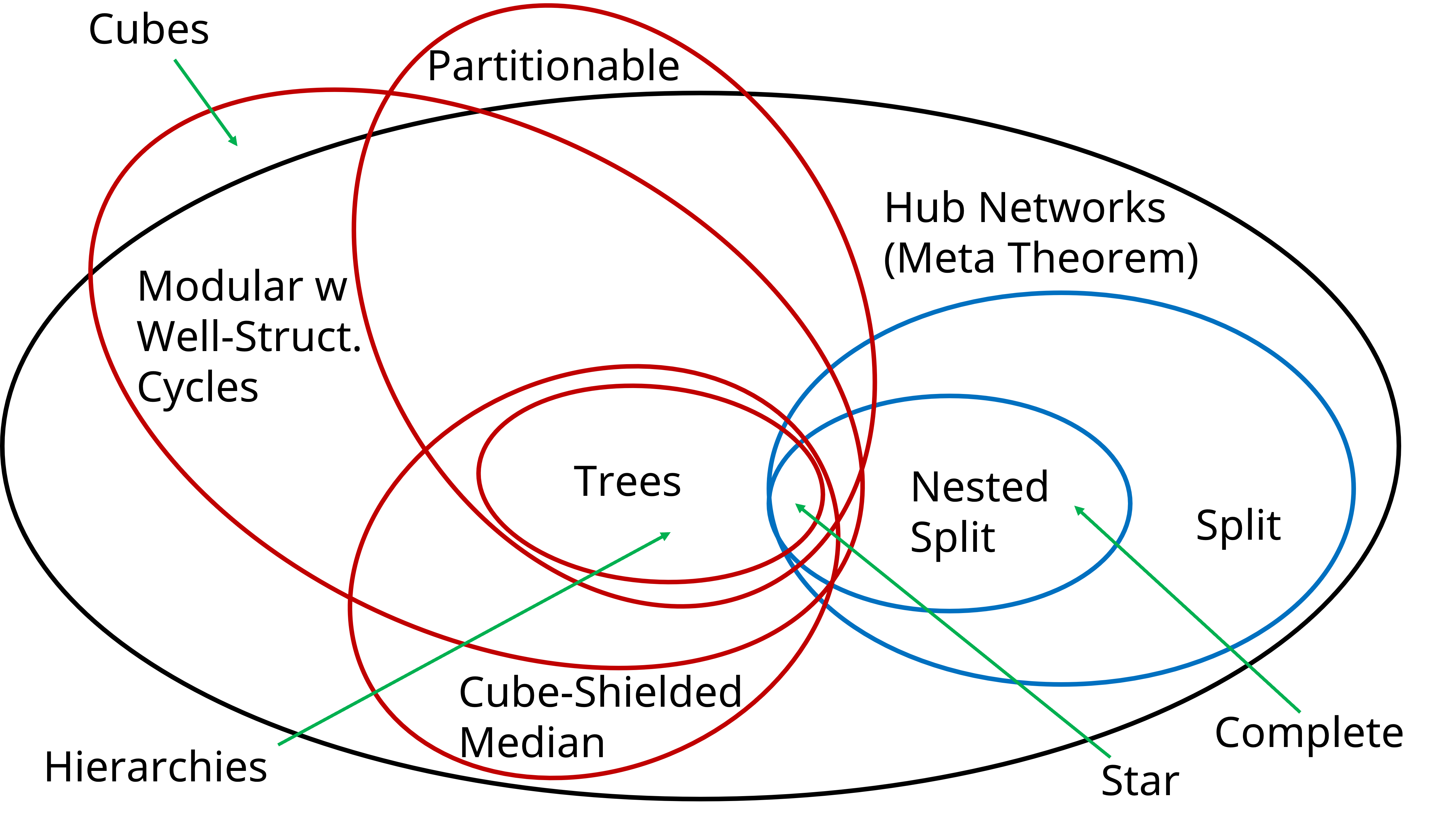}
\caption{{\footnotesize The class of networks covered by our Meta and Partition Theorems, including Trees, cube-shielded median networks, modular networks with well structured cycles, and split networks.  The tree, median, modular, and partitionable classes in red on the left work mainly from the stability from centrality logic, while the split network classes in blue on the right work mainly from the stability from balance logic.  }}
\label{fig:netsummary}
\end{figure}

A different logic applies to split networks.  Split networks include
what are often referred to as core-periphery networks in which nodes can be partitioned into a clique (the \emph{core}) and an independent set (the \emph{periphery}). 
Here stability comes not from a small set of highly central nodes, but instead from a sufficient balance in the clique at the core. Clique members are all equidistant from one another and indifferent between any pair of other clique members, and only peripheral nodes connected to a subset of the core have strict preferences. As long as no core node has a strict majority of exclusive connections peripheral nodes that some other core members . We call this \emph{stability from balance}: clique members are indifferent between each other and so are essentially balanced in their backers, and there are too few peripheral members to form a strict majority behind any single core member over others.\footnote{Of course, a special case of a split network is a star, which is also a tree.  So these two logics overlap in some trivial cases. }

Figure \ref{fig:netsummary} exhibits the relationship between the classes of networks that we show admit coup-stable nodes. The two logics discussed above lead to coup-stability for 
different reasons, and yet we show that they are largely unified by a ``Meta Theorem'' that identifies a sufficient condition, the local hub condition, satisfied in both classes (except for cubes), for a node to be coup-stable.  Partitionable networks are covered by a separate result, the Partition Theorem. 

Outside of these two general classes, and other networks satisfying the condition in the Meta Theorem,  are networks containing specific types of cycles in which every node is defeated by some other node, so no coup-stable leader exists. 
We provide such an example, and discuss how it is ruled out by our conditions, and what it means for a cycle to be well-structured.  

We also note that stability does not require the leader to be in a median position: a leader who is very close to a majority of the elite, or whose connections are shared with its challengers so that many elites abstain, need not be close on average to all nodes, and can even defeat all median nodes.

Beyond examining which sorts of political networks have some leader(s) who are coup-stable,  we also examine how robust a leader's stability is to changes in the network. Stability in hierarchies (trees) is fragile. In a line with at least five nodes, for instance, a single added link can depose a median and make a different node coup-stable.  More generally this is true of any tree in which the branch of a neighbor of the leader together with the nodes behind some node two steps from the leader in another branch holds a majority.\footnote{Note that this is not true in every tree: the center of a star is immune to added links.} 
In contrast, in split networks with large cores, rewiring among the other core members leaves a core leader's stability untouched, and any perturbation involving fewer links than the leader's margin (the number of additional supporters a rival needs to defeat it) leaves it coup-stable, provided that the leader's own ties to the core are left intact; severing those ties can depose a leader with a single deletion. Together, these results predict which political structures support stability and which are more fragile and susceptible to coups and cycles of instability. Our results also help explain why both stability and instability are common in settings ranging from totalitarian and democratic governments to private organizations. We also study adding or removing nodes (Section~\ref{sec:electorate-robust}) and stability at every level of a hierarchy (Section~\ref{sec:hierarchy}). Our results further suggest how leaders might engineer networks that make their position robust, either by purging members or by controlling which links exist.

\paragraph{A Historical Example: The Rise of the Medici}

\begin{figure}[t!]
\centering
\begin{tikzpicture}[
  fam/.style   = {draw=black!70, rounded corners=2pt, fill=white,
                  inner sep=2pt, font=\scriptsize},
  marr/.style  = {draw=blue!70!black,   line width=0.9pt},
  bus/.style   = {draw=red!75!black,    line width=0.9pt, dashed},
  both/.style  = {draw=violet!80!black, line width=1.5pt}
]

\node[fam] (Pazzi)        at (-4.4, 3.8) {Pazzi};
\node[fam] (Salviati)     at (-3.0, 1.4) {Salviati};
\node[fam] (Acciaiuoli)   at (-0.2, 3.4) {Acciaiuoli};
\node[fam] (Ginori)       at (-3.4,-0.6) {Ginori};
\node[fam] (Barbadori)    at (-1.6,-1.8) {Barbadori};
\node[fam] (Medici)       at ( 0.0, 0.0) {Medici};
\node[fam] (Albizzi)      at ( 1.6, 2.3) {Albizzi};
\node[fam] (Guadagni)     at ( 3.4, 1.8) {Guadagni};
\node[fam] (Lamberteschi) at ( 5.4, 2.6) {Lamberteschi};
\node[fam] (Bischeri)     at ( 5.2, 0.2) {Bischeri};
\node[fam] (Tornabuoni)   at ( 2.0, 0.8) {Tornabuoni};
\node[fam] (Ridolfi)      at ( 1.4,-1.0) {Ridolfi};
\node[fam] (Strozzi)      at ( 2.6,-0.6) {Strozzi};
\node[fam] (Peruzzi)      at ( 4.6,-1.8) {Peruzzi};
\node[fam] (Castellani)   at ( 1.6,-3.2) {Castellani};
\node[fam] (Pucci)        at (-4.0,-2.8) {Pucci};

\draw[marr]
  (Acciaiuoli) -- (Medici)
  (Albizzi)    -- (Ginori)
  (Albizzi)    -- (Guadagni)
  (Albizzi)    -- (Medici)
  (Bischeri)   -- (Strozzi)
  (Castellani) -- (Strozzi)
  (Guadagni)   -- (Tornabuoni)
  (Medici)     -- (Ridolfi)
  (Peruzzi)    -- (Strozzi)
  (Ridolfi)    -- (Strozzi)
  (Ridolfi)    -- (Tornabuoni);

\draw[bus]
  (Barbadori) -- (Ginori)
  (Barbadori) -- (Peruzzi)
  (Bischeri)  -- (Lamberteschi)
  (Ginori)    -- (Medici)
  (Medici)    -- (Pazzi);
\draw[bus, bend right=28] (Castellani) to (Lamberteschi);

\draw[both]
  (Barbadori)  -- (Castellani)
  (Barbadori)  -- (Medici)
  (Bischeri)   -- (Guadagni)
  (Bischeri)   -- (Peruzzi)
  (Castellani) -- (Peruzzi)
  (Guadagni)   -- (Lamberteschi)
  (Medici)     -- (Salviati)
  (Medici)     -- (Tornabuoni)
  (Pazzi)      -- (Salviati);

\begin{scope}[shift={(-4.6,-4.2)}]
  \draw[marr] (0, 0.00) -- (0.9, 0.00) node[right, font=\scriptsize] {marriage only};
  \draw[bus]  (0,-0.45) -- (0.9,-0.45) node[right, font=\scriptsize] {business only};
  \draw[both] (0,-0.90) -- (0.9,-0.90) node[right, font=\scriptsize] {both};
\end{scope}
\end{tikzpicture}
\caption{A network of business and marriage relationships in 15th Century Florence.}
\label{fig:medici}
\end{figure}
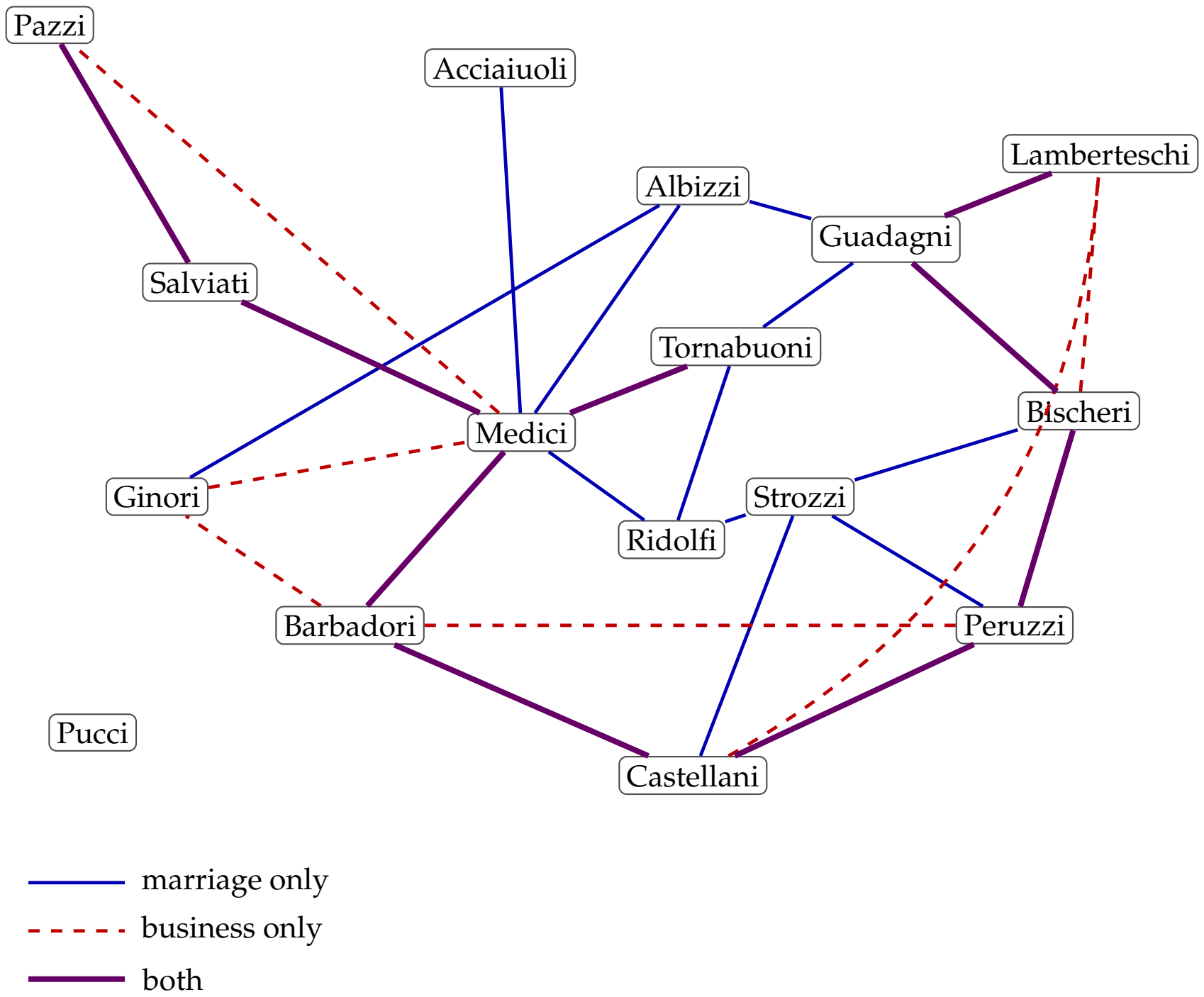

To preview some of the concepts, we discuss the 
rise of the Medici to leadership among elite families in 15th century Florence.  This makes use of network data collected by \cite{kent1978rise} and further analyzed by 
\cite{padgettansell1993}, with additional analysis in \cite{Jackson2008,jackson2019human}.  
Pictured in Figure \ref{fig:medici} are  16 key elite families and business and marriage relationships between them.
One of the families, the Pucci, is an isolate, and so we discard them from the analysis (and in fact, they supported the Medici in their rise against the Albizzi), leaving 15 families and requiring 8 supporters for in order to have a strict majority.

In 1434 the Medici rose to power and banished the Albizzi, who were a key rival family, from Florence.   
Following our definitions,  when comparing the Medici and the Albizzi, there are four families who are closer in the network to the Albizzi:  Albizzi, Guadangi, Bischeri, and Lambereschi;   one that is equally close to each: the Ginori,  and ten that are closer to the Medici: Medici, Acciaiuoli, Pazzi, Salviati, Tornabuoni, Ridolfi, Barbadori, Castellani, Strozzi, Peruzzi. 

It is easy to verify that the central position of the Medici makes them coup-stable:  there is no other family that has a majority of families preferring them to the Medici.   In fact, in this network, the Medici defeat every other family with the exception of the Ridolfi, who are also coup-stable.\footnote{Note that the Ridolfi are actually an isolate when it comes to the business network, while the Medici remain coup stable no matter which of the three networks are considered.  The network here is obviously a subset of the overall population in Florence. It comes from the UCINET version of the data. \cite{jackson2019human} adds the Guasconi, who were another prominent family who were connected to the Medici, Albizzi, Peruzzi and Strozzi.  That does not change the coup-stability of the Medici nor their defeat of the Albizzi.}
The history played out so that it was the Medici who rose to power, overcoming the Albizzi, and the support of other families was key in this rise.\footnote{For a summary of the history see \cite{jackson2019human} and for extensive detail see the book by \cite{kent1978rise}.  The Pucci and Ginori, who are indifferent in the diagram, ended up siding with the Medici, while the Castellani, Peruzzi, and Strozzi broke with the Medici to side with the Albizzi.  The Medici still held a majority and their centrality and support among the families allowed them to coordinate a rise to power and to banish the Albizzi.}

\paragraph{Background Literature} \

Our analysis connects to two strands of network theory: social choice on networks and adversarial relationships on networks. The literature on social choice on networks studies how preferences that are single-peaked or distance-based on trees and other networks with very strong median properties shape majority outcomes and strategy-proof rules.  That literature is the closest to our results linking coup-stable leaders to network medians, albeit our results apply to much more general networks. The literature on conflict in networks studies adversaries who attack and defend networks, conflict among agents located on a network, and coalition formation among agents with competing interests. It speaks to the strategic side of our problem, namely how challengers form a coalition against the incumbent, but is complementary in focusing on issues that we do not touch here.

In social choice, the starting point is the median voter theorem on a line \citep{black1948}. \citet{demange1982single} extends it to trees, showing that a Condorcet winner exists whenever preferences are single-peaked on a tree.\footnote{For distance-based preferences on a tree, it was shown that the locations that no other location defeats are exactly the medians \citep{HansenThisse1981,wendellmckelvey1981}.} \citet{bandeltbarthelemy1984} extended that result to cube-free median networks.\footnote{Further results for some classes of median networks and related spaces are due to \citet{barthelemymonjardet1981,bandeltbarthelemy1984,buechel2014,nehringpuppe2007}. Less related to our motivation, \citet{vohra1999} studies tree-structured preferences, and \citet{schummervohra2002} characterize strategy-proof rules for choosing a location on a network, 
and \citet{Demange2004} studies the stability of groups in hierarchies and networks.}
\cite{bandelt1985,bandeltdahlmannschutte1987} show that Condorcet winners exist in the class of absolute retracts, which generalize the cube free median networks.  

Our results go far beyond trees, cube-free median networks, and absolute retracts, and we also clarify two different logics for sustaining a coup-stable leader.   On the side of stability from centrality, we show that coup stable nodes exist on to median networks with cubes, as well as to the general class of modular networks that have well-structured cycles.  In addition, our counter example for existence shows exactly the role of such well-structured cycles by showing how if one adds links and changes the cycle to become well-structured, then the example changes from having non-existence to having existence.   

Moreover, our results on partitionable networks, and split networks, and our Meta Theorem, also have no analogs in the previous literature.  
The same is true of our robustness results.   

The second literature on conflict in networks, mentioned above, is much less closely related to our analysis, but still involves ``conflict'' and networks, in which a network (e.g., a transportation or distribution network) is being attacked by an adversary, and which a designer is trying to protect \citep{dziubinskigoyal2013,dziubinskigoyal2017,goyalvigier2014,blochduttadziubinski2020,blochchatterjeedutta2023}. 
In particular, there is a result that in some circumstances an optimal design is a star with all defense concentrated at the center. Our setting differs in where the threat comes from: in our setting a challenger is a member of the network and the network determines preferences; so the structure that matters is not how easily the network can be disconnected but how support for rival leaders is distributed.

Conflict among many groups on a network is also the subject of \citet{jackson2015networks}, who study networks of alliances that admit stability in the sense of an absence of conflict, and of \citet{konig2017networks}, who show how a network of alliances and enmities shapes the intensity of fighting.\footnote{Even further afield, Coalition formation among agents with competing interests is surveyed by \citet{blochdutta2011}, and \citet{blochsanchezpagessoubeyran2006} and \citet{bloch2012} study the endogenous formation of alliances in conflicts.} In such models, outcomes are determined by attack and defense technologies, by contest success functions, or by bargaining over coalitions. Our perspective is completely different, as the network itself determines each member's preferences over potential leaders, and we are interested in leadership. 

In political economy, networks have been studied for their influence on a wide range of political behaviors and institutional outcomes \citep{heaney2009social,AcemogluReedRobinson2014,jackson2015networks,victor2017oxford,barbera2020model,canen2023social}, but none of these papers examines how network architecture affects the stability of leadership.
Political theorists have studied how rulers build support coalitions, distribute rents, appoint loyalists, organize ruling parties, and design institutions to deter insider challenges, including theories of selectorates and winning coalitions \citep{BuenoDeMesquita2003,myerson2008autocrat}, authoritarian power sharing \citep{paine2021dictator}, political selection under dictatorship \citep{EgorovSonin2011,Zakharov2016}, and the design of authoritarian institutions \citep{GehlbachKeefer2011,gehlbach2016formal,AcemogluEgorovSonin2021}.  These models, despite their focus on related issues of leadership stability, do not involve any network elements.

\medskip

The rest of the paper is organized as follows. Section~\ref{sec:model} presents the setup. Sections~\ref{sec:preliminaries} provides preliminaries, while Section~\ref{sec:main} contains our main results. Section~\ref{sec:robust} studies fragility and robustness. Section~\ref{sec:hierarchy} analyzes iterated coup stability on hierarchies, and Section~\ref{sec:conclusion} concludes.

\section{The Model of Political Networks and Coup-Stability}
\label{sec:model}

\paragraph{Networks, Distance, and Network Medians.}

The polity consists of a finite set of $n\geq 2$  agents (nodes) \( N = \{1,\dots,n\} \) who are connected through a network \( g \), which lists the (unordered) pairs of nodes who are linked in the network.  We denote a link in the network by $ij\in g$.  Throughout, we take networks to be path-connected.\footnote{Networks with several components would require a convention for distances across components, which we do not pursue; this keeps statements of characterization results uncluttered.}

Nodes represent elites and links capture political ties. We use ``node'', ``agent'' and ``elite member'' interchangeably, and likewise ``network'' and ``graph'' (preferring the former); the node that holds power is the \emph{leader} or \emph{incumbent}, and a node that seeks to replace it is a \emph{challenger}. For each agent \( i \in N \), let \( N_i(g)=\{j:  ij\in g\} \subset N \) denote the set of elites connected to \( i \).  For ease of notation, we omit the notational dependence of $N_i$ on $g$, and simply write $N_i$, and similarly for many other definitions that follow and are obviously network-dependent.  

Let $I(i,j)$ denote the network {\sl interval} between $i$ and $j$:  that is all of the nodes that lie on shortest paths between $i$ and $j$, endpoints included \citep{mulder1980interval}. Let $d(i,j)$ denote the distance between $i$ and $j$ in the network $g$---the length of the geodesic (shortest path) between $i$ and $j$---with $d(i,i)=0$. Let $Med(g)\subset N$ denote the set of {\sl network medians}, the nodes that minimize the total distance to all other nodes:
$$Med(g)={\rm argmin}_i\, \sigma(i),\qquad\text{where } \sigma(i):=\sum_j d(i,j).$$
Network medians are the minimizers of total distance \citep{Hakimi1964,bavelas1950,sabidussi1966}.

\paragraph{Preferences.}
 
Agent $i$'s payoff from having $j$ as a leader is denoted by $U_i(j)$. The key condition that ties preferences to networks is that $U_i(j)>U_i(k)$ if and only if $d(i,j)<d(i,k)$.  
Thus, agents prefer to be closer to the leader.  

Let
\[
P(j,i) := \{k \in N : U_k(j) > U_k(i)\} = \{k \in N : d(k,j) < d(k,i)\}
\]    
denote the set of agents who prefer $j$ to $i$, the coalition of supporters of $j$ against $i$.  

These preferences have many possible interpretations. 
As we mentioned in the introduction, power, information and resources flow through the network, and being closer in the network provides more access and greater impact. 
Such preferences can also capture some ideological space---for instance, a generalization of a standard left-right political mapping.   A network can incorporate a variety of multi-dimensional spaces of preferences.

\paragraph{Coup Stability.}

One node $i$ is {\sl defeated} by another node $j$ if $|P(j,i)|>n/2$. Thus,  one node $i$ is defeated by another node $j$ if a strict majority of agents prefer $j$ to $i$. A node $i$ is {\sl coup-stable} if it is not defeated by any other node. A coup against $i$ by $j$ succeeds exactly when $j$ defeats $i$, which requires coordinated action by a strict majority of the elite.  

Note that $j$ is always in $P(j,i)$, since $d(j,j) = 0 < d(j,i)$: the challenger's own support is automatic, and a coup by $j$ needs $\lfloor n/2 \rfloor$ further supporters from $N \setminus \{i,j\}$.  If $U_k(j) = U_k(i)$, which occurs whenever $k$ is equidistant from $i$ and $j$, then agent $k$ is indifferent and contributes to {neither} side. Effectively, indifference is abstention, leaving the incumbent $i$ undisturbed unless a majority strictly prefers the challenger.  This is consistent with the idea that a coup involves costs and risks and so people only participate if they are strictly motivated to. Such indifference allows multiple coup-stable leaders to coexist: two incumbents who are each protected by a large enough pool of indifferent agents can simultaneously fail to be defeated by one another. 

Our notion of coup stability corresponds to the notion of a Condorcet winner when preferences are network distance-based.
Here a rival must be strictly preferred by more than half of all elite members. 
Under a relative-majority or plurality convention, in which a rival wins whenever more members strictly prefer it than strictly prefer the incumbent, every undefeated node is also coup-stable, but some coup stable nodes under our definition would fail to survive under a relative-majority convention. 
We discuss how our results extend with other definitions in the Online Appendix.

Let $\mathrm{CS}(g)$ denote the set of coup-stable leaders under network $g$.

\section{Preliminary Results}
\label{sec:preliminaries}

In this Section, we briefly recap the existing results from the literature and provide an extension. 

\subsection{Bipartite Networks}

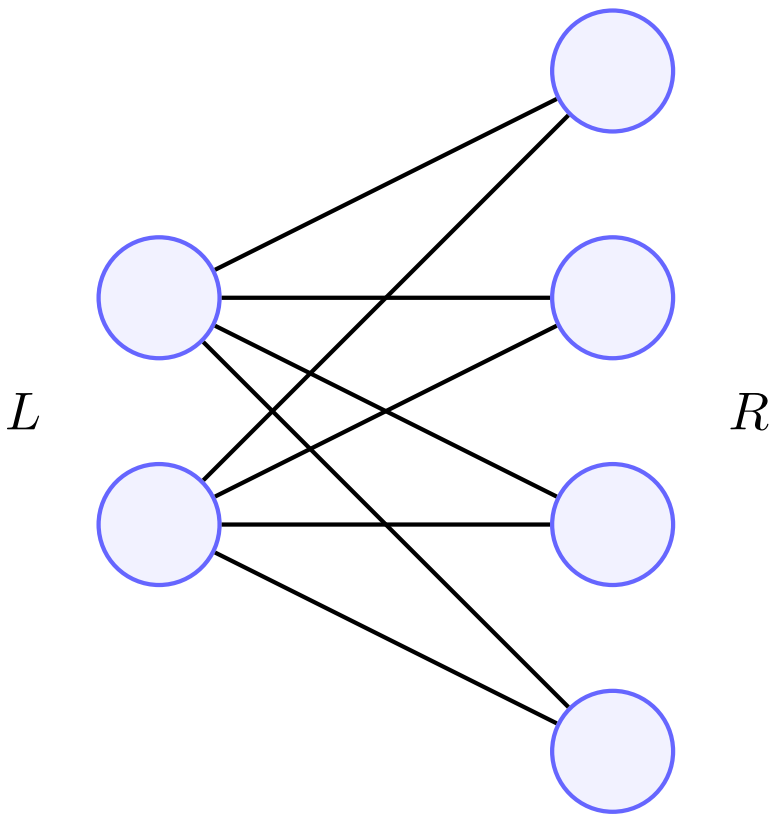
\begin{figure}[t!]
\centering
\begin{tikzpicture}[
    node/.style={circle, draw=blue!60, fill=blue!5, thick, minimum size=8mm, inner sep=0pt},
    edge/.style={thick}
]
\node[node] (L1) at (0,1.5)  {};
\node[node] (L2) at (0,0)    {};
\node[node] (R1) at (3,3)    {};
\node[node] (R2) at (3,1.5)  {};
\node[node] (R3) at (3,0)    {};
\node[node] (R4) at (3,-1.5) {};
\foreach \l in {L1,L2}{\foreach \r in {R1,R2,R3,R4}{\draw[edge] (\l) -- (\r);}}
\node at (-0.9,0.75) {\footnotesize $L$};
\node at (3.9,0.75) {\footnotesize $R$};
\end{tikzpicture}
\caption{A complete bipartite network $K_{p,q}$ with $p=2$ and $q=4$.}
\label{fig:kpq}
\end{figure}

We begin with an important class of networks that admit coup-stable nodes. Let $K_{p,q}$ denote the complete bipartite network with sides $L$ and $R$, $|L|=p$, $|R|=q$. Every node in $L$ is connected to every node in $R$, and there are no edges within a part, so $d(u,v)=1$ for nodes on opposite sides and $d(u,v)=2$ for nodes on the same side. Figure \ref{fig:kpq} shows a complete bipartite network with $p=2$ and $q=4$. A star network is the special case of a complete bipartite network in which $p=1$ and then the minority side is the center node.

For complete bipartite networks, the existence of coup-stable nodes is straightforward. In $K_{p,q}$ with $p<q$, the coup-stable nodes are exactly the nodes on the minority side $L$.  If $p=q$, then all nodes are coup-stable. Furthermore, the stability in complete bipartite networks is a special case of a more general observation.

\begin{proposition}
\label{prop:n2}
In any network, nodes that have at least $\frac{n}{2}$ connections are coup-stable.
\end{proposition}

The proof is straightforward: for any challenger $j$, neither $i$ nor any neighbor of $i$ other than $j$ strictly prefers $j$ to $i$, since each such node $k$ has $d(k,i)\le 1\le d(k,j)$. Hence $P(j,i)\subseteq\{j\}\cup\bigl(N\setminus(N_i\cup\{i\})\bigr)$ and $|P(j,i)|\le n-|N_i|\le n/2$.

\subsection{Median Networks}

The classic results that has implications for the existence of coup-stable nodes is concentrated around trees and other classes of median networks. 
The median voter theorem of \citet{black1948} that started a big formal literature in political economy implies that any median on a linear network is coup-stable. \cite{demange1982single} extended the existence results from lines to trees, that is, arbitrary connected networks with no cycles. It follows from her results that the coup-stable nodes on a tree are exactly the median nodes.

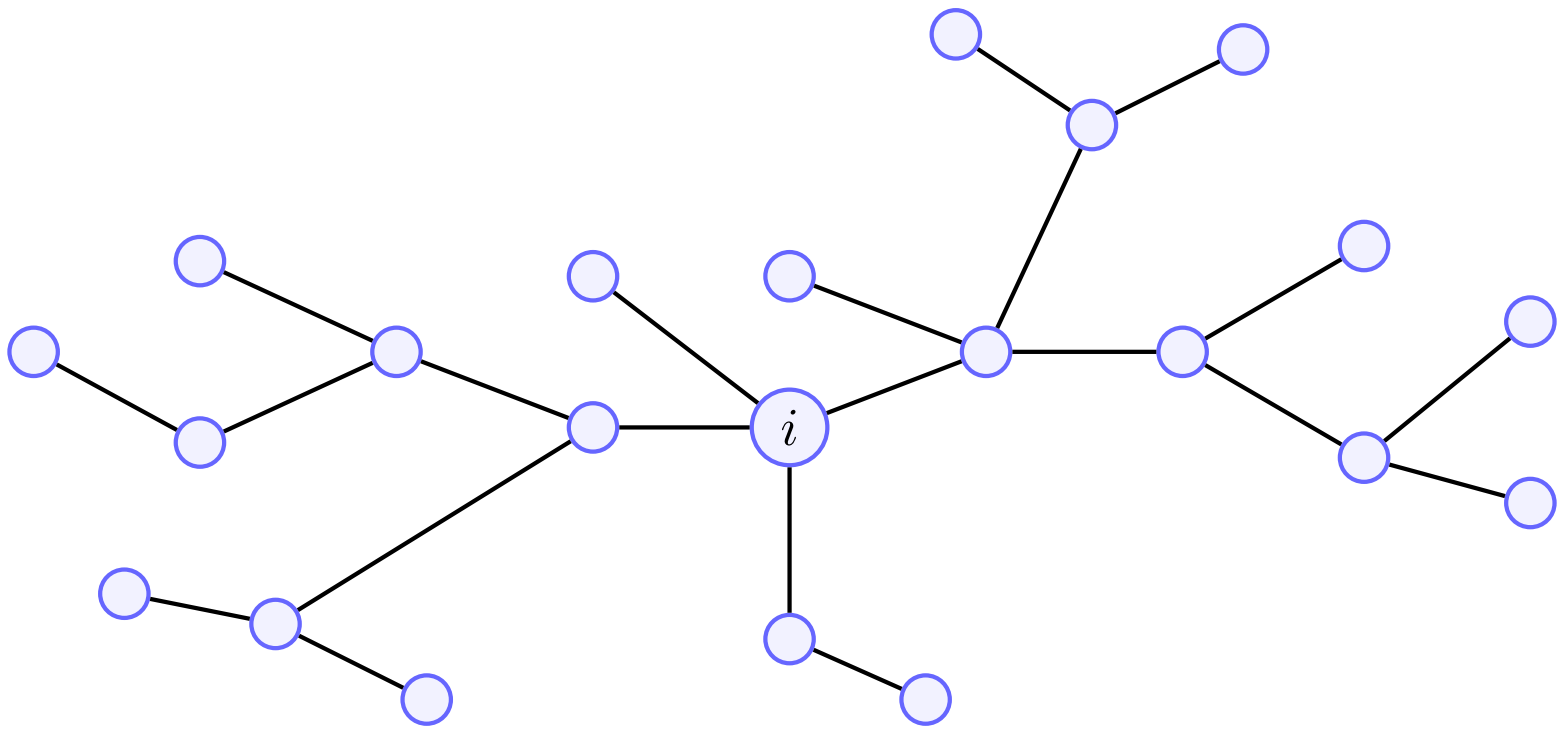
\begin{figure}[H]
\centering
\begin{tikzpicture}[
  node/.style={circle,draw=blue!60,fill=blue!5,thick,minimum size=5mm,inner sep=0pt,font=\footnotesize},
  small/.style={circle,draw=blue!60,fill=blue!5,thick,minimum size=3.2mm,inner sep=0pt},
  edge/.style={thick}]
  \node[small] (i)  at (0,0)   {};
  \node[small] (a1) at (1.3,0.5) {};
  \node[small] (a2) at (1.3,-0.5){};
  \node[small] (b1) at (2.6,0.5) {};
  \node[node] (b2) at (2.6,-0.5){$i$};
  \node[small] (c)  at (3.9,0)  {};
  \node[small] (j)  at (5.2,0)  {};
  \draw[edge] (b1)--(c)--(j);
  \draw[edge] (i)--(a2)--(b2)--(c);
  \draw[edge] (a1)--(b2); 
  \node[small] (bj1) at (6.4,0.7){}; \node[small] (bj2) at (6.4,-0.7){};
  \node[small] (bj3) at (7.5,0.2){}; \node[small] (bj4) at (7.5,-1.0){};
  \draw[edge] (j)--(bj1); \draw[edge] (j)--(bj2)--(bj3); \draw[edge] (bj2)--(bj4);
  \node[small] (aj1) at (4.6,1.5){}; \node[small] (aj2) at (5.6,2.0){}; \node[small] (aj3) at (3.7,2.1){};
  \draw[edge] (c)--(aj1)--(aj2); \draw[edge] (aj1)--(aj3);
  \node[small] (bi1) at (-1.3,0.6){}; \node[small] (bi2) at (-1.3,-0.6){};
  \node[small] (bi3) at (-2.4,0){};
  \draw[edge] (i)--(bi1); \draw[edge] (i)--(bi2)--(bi3);
  \node[small] (ai1) at (-0.8,-1.8){}; \node[small] (ai2) at (0.2,-2.3){}; \node[small] (ai3) at (-1.8,-1.6){};
  \draw[edge] (a2)--(ai1)--(ai2); \draw[edge] (ai1)--(ai3);
  \node[small] (I1) at (2.6,-1.9){}; \node[small] (I2) at (3.5,-2.3){};
  \draw[edge] (b2)--(I1)--(I2);
\end{tikzpicture}
\caption{A tree with median node $i$.}
\label{fig:tree-def}
\end{figure}

\begin{figure}[t!]
\begin{center}
\begin{tikzpicture}[
  node/.style={circle,draw=blue!60,fill=blue!5,thick,minimum size=6mm,inner sep=0pt,font=\footnotesize},
  win/.style={circle,draw=Green!60!black,fill=Green!12,thick,minimum size=6mm,inner sep=0pt,font=\footnotesize},
  edge/.style={thick}, x=1.3cm,y=1.3cm]
  \foreach \r in {0,1,2}{\foreach \c in {0,1,2,3}{\coordinate (n\r\c) at (\c,-\r);}}
  \foreach \r in {0,1,2}{\draw[edge] (n\r0)--(n\r1)--(n\r2)--(n\r3);}
  \foreach \c in {0,1,2,3}{\draw[edge] (n0\c)--(n1\c)--(n2\c);}
  \foreach \r/\c in {0/2,1/0,1/3,2/2}{\node[node] at (n\r\c) {};}
  \node[win] at (n11) {$*$}; \node[win] at (n12) {$*$};
  \node[node] at (n00) {$a$}; \node[node] at (n03) {$b$}; \node[node] at (n20) {$c$};
  \node[node] at (n01) {$1$}; \node[node] at (n23) {$2$}; \node[node] at (n21) {$3$};
\end{tikzpicture}
\end{center}
\caption{A $3\times4$ grid. Voters $1,2,3$ have preferences over the corners $a,b,c$ that cycle (voter $1$ ranks $a\succ b\succ c$, voter $2$ ranks $b\succ c\succ a$, voter $3$ ranks $c\succ a\succ b$), yet the two central nodes (marked $*$) are coup-stable.}
\label{fig:cycgrid}
\end{figure}
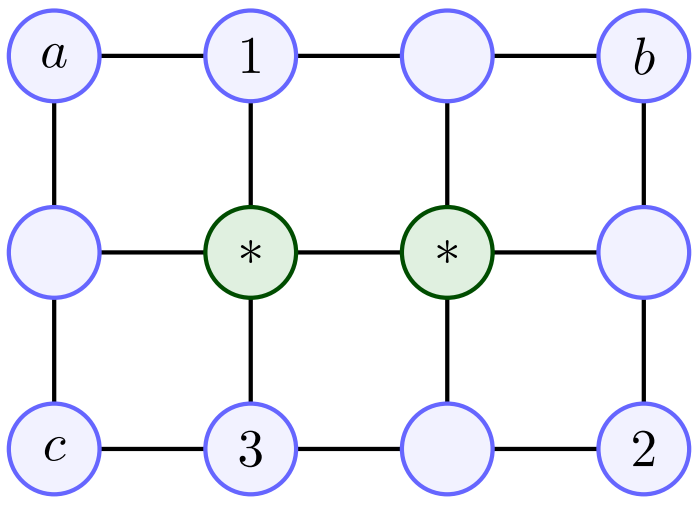

Distance-based preferences on trees are such that there are no Condorcet voting cycles.  However, this property does not extend to other networks that admit coup-stable nodes. Figure \ref{fig:cycgrid} demonstrates that a coup-stable node can coexist with preference cycles over triples of candidates. In the $3\times4$ grid in Figure \ref{fig:cycgrid}, three voters rank the corners $a,b,c$ in a cycle (a configuration that distance-based preferences on a tree rule out). Yet, the two central nodes marked by a $*$ are still each coup-stable.

This leads us to the next result, which was the first to go beyond tree networks.

A more general class of networks than trees are median networks; i.e., such networks that any trio of nodes have a unique node at the intersection of their shortest paths. 
That is, a \emph{median network} \citep{mulder1978} is a network such that for every three nodes $i,j,k$:
$$|I(i,j)\cap I(j,k)\cap I(i,k) |=1.$$ 

\begin{figure}[H]
\centering
\begin{tikzpicture}[
  node/.style={circle,draw=blue!60,fill=blue!5,thick,minimum size=5mm,inner sep=0pt,font=\footnotesize},
  small/.style={circle,draw=blue!60,fill=blue!5,thick,minimum size=3.2mm,inner sep=0pt},
  edge/.style={thick}]
  \node[node] (i)  at (0,0)   {$i$};
  \node[small] (a1) at (1.3,0.5) {};
  \node[small] (a2) at (1.3,-0.5){};
  \node[small] (b1) at (2.6,0.5) {};
  \node[small] (b2) at (2.6,-0.5){};
  \node[small] (c)  at (3.9,0)  {};
  \node[node] (j)  at (5.2,0)  {$j$};
  \draw[edge] (b1)--(c)--(j);
  \draw[edge] (i)--(a2)--(b2)--(c);
  \draw[edge] (a1)--(b2);
  \draw[edge] (i)--(a1);
  \draw[edge] (a1)--(b1);
  \node[small] (bj1) at (6.4,0.7){}; \node[small] (bj2) at (6.4,-0.7){};
  \node[small] (bj3) at (7.5,0.2){}; \node[small] (bj4) at (7.5,-1.0){};
  \draw[edge] (j)--(bj1); \draw[edge] (j)--(bj2)--(bj3); \draw[edge] (bj2)--(bj4);
  \draw[edge] (bj1)--(bj3);
  \node[small] (aj1) at (4.6,1.5){}; \node[small] (aj2) at (5.6,2.0){}; \node[small] (aj3) at (3.7,2.1){};
  \draw[edge] (c)--(aj1)--(aj2); \draw[edge] (aj1)--(aj3);
  \node[small] (bi1) at (-1.3,0.6){}; \node[small] (bi2) at (-1.3,-0.6){};
  \node[small] (bi3) at (-2.4,0){};
  \draw[edge] (i)--(bi1); \draw[edge] (i)--(bi2)--(bi3);
  \draw[edge] (bi1)--(bi3);
  \node[small] (ai1) at (-0.8,-1.8){}; \node[small] (ai2) at (0.2,-2.3){}; \node[small] (ai3) at (-1.8,-1.6){};
  \draw[edge] (a2)--(ai1)--(ai2); \draw[edge] (ai1)--(ai3);
  \node[small] (I1) at (2.6,-1.9){}; \node[small] (I2) at (3.5,-2.3){};
  \draw[edge] (b2)--(I1)--(I2);
\end{tikzpicture}
\caption{A median network. Each branch attached to $i$ or $j$ closes into a diamond (a $4$-cycle), and the spine between them closes into two more, giving every triple of nodes a unique median.}
\label{fig:mediangraph}
\end{figure}
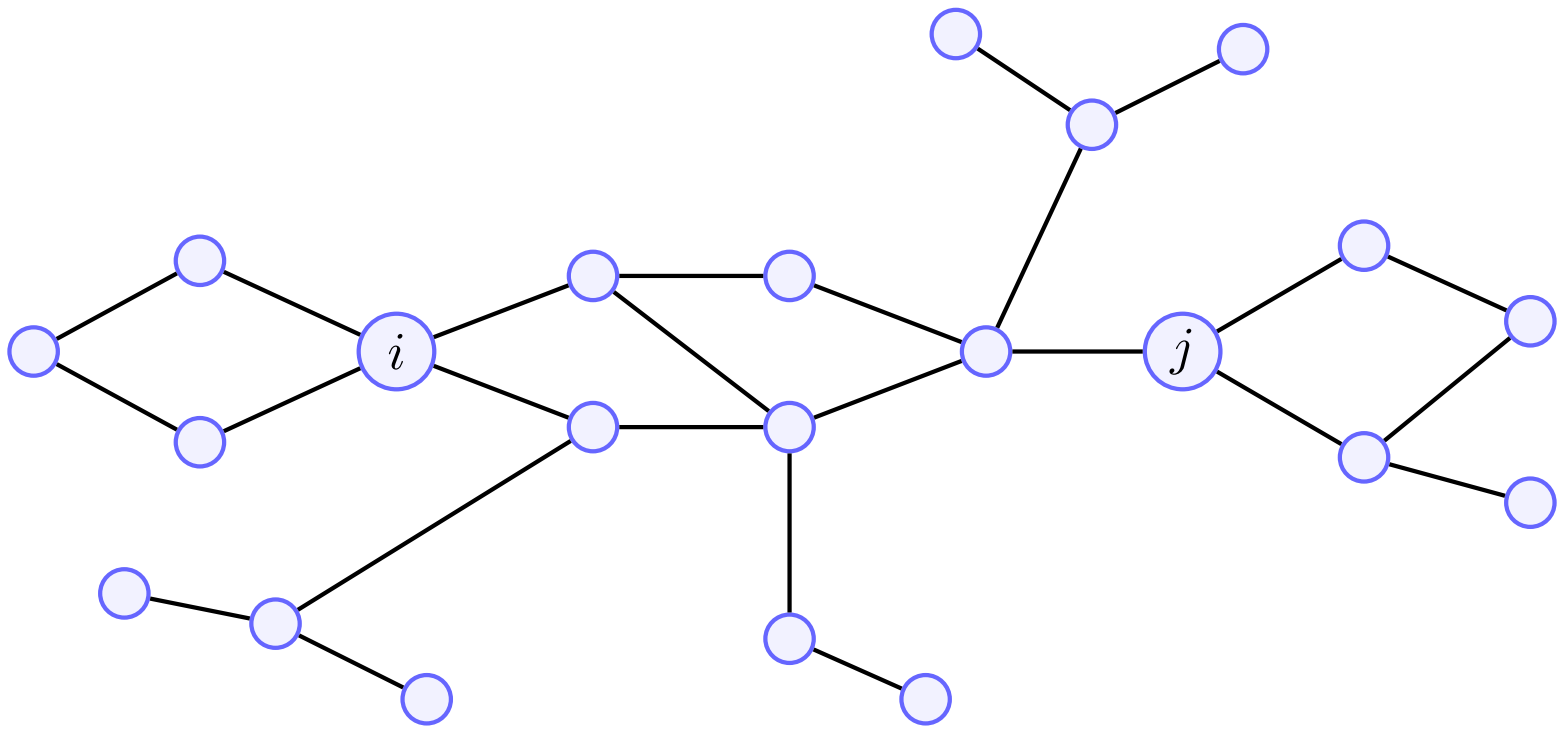

Naturally, trees are median networks. However, median networks admit cycles, which make them much more realistic as a model of any real-life political network. 
For example, the network in Figure \ref{fig:cycgrid} is a median network, but median networks can also take more less ``regular'' shapes, as shown in the
median network pictured in Figure \ref{fig:mediangraph}.

The following Proposition \ref{fact:cubefree} is the most general result
from the previous literature that covers median networks and has implications for coup-stability, adapted from  \cite{bandeltbarthelemy1984} to our setup.

A median network is \emph{cube-free} if it does not contain a subgraph which is isomorphic to the cube $Q_3$.   Note that the network in Figure \ref{fig:cycgrid} is a cube-free median network.   

\begin{proposition}[\citealp{bandeltbarthelemy1984}]
\label{fact:cubefree}
In a cube-free median network, median nodes are coup-stable.
\end{proposition}

In the Online Appendix, we extend Proposition~\ref{fact:cubefree} to median networks that contain cubes: a median remains coup-stable as long as enough of the elite lies on its side of any cube that separates it from a challenger. We call such a median \emph{cube-shielded}, since the elite on its side of each cube shields it from challengers beyond.

\section{Main Theorems on Existence of Coup-Stable Nodes}
\label{sec:main}

We now provide new results that provide larger and more varied classes of networks that admit coup-stable nodes.  We also provide results showing networks in which there are no coup-stable nodes.  

\subsection{Non-Existence of Coup-Stable Nodes}
\label{sec:nonexistence}

Before moving on to other characterizations, we show a network 
that has no coup-stable nodes, as that helps show what sorts of more general conditions are needed to ensure existence.  
In particular, the example has a particular kind of cycle in it.

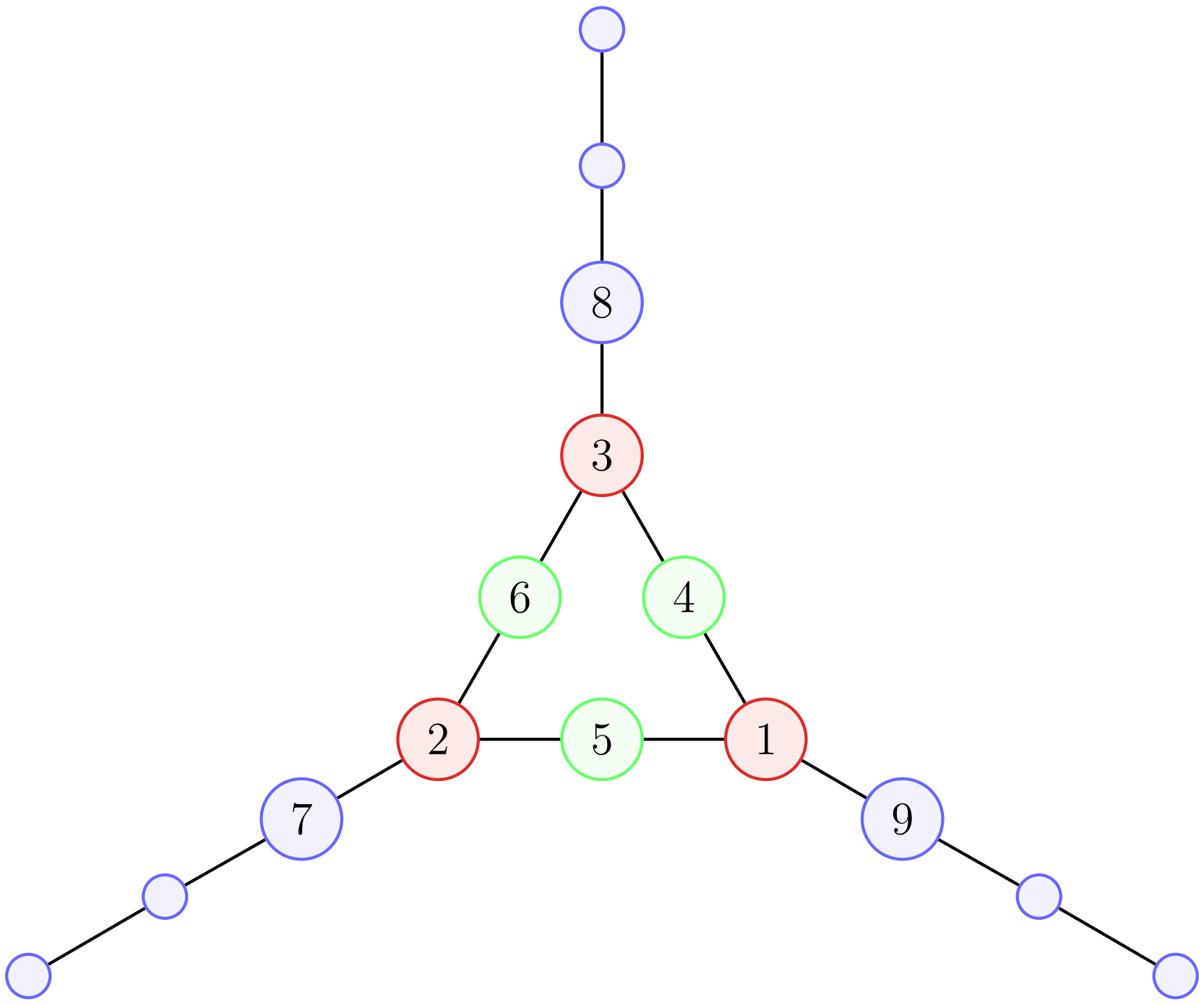
\begin{figure}[t!]
\centering
\begin{tikzpicture}[
    node/.style={circle, draw=blue!60, fill=blue!5, thick, minimum size=3mm},
    sigma/.style={circle, draw=CombinatoricaRed, fill=CombinatoricaRed!10, thick, minimum size=3mm},
    sigma2/.style={circle, draw=green!60, fill=green!5, thick, minimum size=3mm},
    edge/.style={thick}
]

\coordinate (P2) at (-1.5, 0);
\coordinate (P7) at (1.5, 0);
\coordinate (P3) at (0, 2.6);

\node[sigma] (N2) at (P2) {$2$};
\node[sigma] (N7) at (P7) {$1$};
\node[sigma] (N3) at (P3) {$3$};

\node[sigma2]  (N1) at (0, 0)   {$5$};
\node[sigma2]  (N4) at (-0.75, 1.3) {$6$};
\node[sigma2]  (N0) at (0.75, 1.3) {$4$};

\node[node] (N8) at (2.75, -0.73) {$9$};
\node[node]  (N5) at (-2.75, -0.73)  {$7$};
\node[node]  (N6) at (0, 4)  {$8$};

\node[node] (N9) at (4, -1.44) {};
\node[node]  (N10) at (-4, -1.44)  {};
\node[node]  (N11) at (0, 5.25)  {};

\node[node] (N12) at (5.25, -2.167) {};
\node[node]  (N13) at (-5.25, -2.167)  {};
\node[node]  (N14) at (0, 6.5)  {};

\draw[edge] (N2) -- (N4);
\draw[edge] (N4) -- (N3);
\draw[edge] (N3) -- (N0);
\draw[edge] (N0) -- (N7);
\draw[edge] (N7) -- (N1);
\draw[edge] (N1) -- (N2);
\draw[edge] (N7) -- (N8);
\draw[edge] (N2) -- (N5);
\draw[edge] (N3) -- (N6);
\draw[edge] (N6) -- (N11);
\draw[edge] (N11) -- (N14);
\draw[edge] (N5) -- (N10);
\draw[edge] (N10) -- (N13);
\draw[edge] (N8) -- (N9);
\draw[edge] (N9) -- (N12);
\end{tikzpicture}
\caption{A six-cycle of hub nodes ($1,2,3$ red, $4,5,6$ green) with three legs of length $3$ hanging off the alternating hubs $1,2,3$. No node in this network is coup-stable.}
\label{fig:counterexample-multi}
\end{figure}

The example pictured in Figure \ref{fig:counterexample-multi} is, to our knowledge, the first showing that there are networks that do not have any coup-stable nodes.\footnote{Previous examples of non-existence of (Condorcet winners) involved settings in which votes on various nodes are arbitrarily weighted, which makes it easy to find cycles of preferences.  With arbitrary weightings, one is left with little more than trees.} 
The example gives us insights into structures that cause challenges for existence. Such cycles are a network analogue of the nonexistence of majority-rule equilibria in multidimensional policy spaces \citep{plott1967,mckelvey1976}.

The network on Figure \ref{fig:counterexample-multi} is a six-cycle of hub nodes $1$--$5$--$2$--$6$--$3$--$4$, with a leg of three further nodes attached at each of the hubs $1,2,3$ and a total of $n=15$ nodes.  Thus, a strict majority requires at least $8$ supporters. Nodes not sitting on the interior cycle are defeated by the closest node on the cycle to them. Node $1$ loses to $6$, whose supporting coalition $\{2,3,6,7,8\}$ together with the four nodes on the legs behind $7$ and $8$ totals $9>8$; node $4$ loses to node $1$ in the same way (its coalition is $\{1,2,5,7,9\}$ together with the four nodes on the legs behind $7$ and $9$, again $9>8$), and the threefold rotational symmetry of the construction ($1\to2\to3$ and $4\to5\to6$) delivers the remaining defeats, tracing out the voting cycle $1\to6\to3\to5\to2\to4\to1$. Every node on the network cycle is thus defeated by some other node, so $\mathrm{CS}(g)=\emptyset$.

\subsection{Modular Networks}
\label{sec:modular}

Although this example demonstrates how cycles can preclude existence, we know from our previous discussion that it is possible to have networks with both cycles and coup-stable nodes. 

Next, in Theorem \ref{thm:modular}, we show that one can extend the existence results well beyond trees and other median networks, to a more general class of modular networks, as long as we rule out certain kinds of cycles (in particular ones like the one in the non-existence example). 

A network $g$ is \emph{modular} \citep[see][]{bandeltchepoi2008} if for all distinct $i,j,k \in N$, 
$$|I(i,j)\cap I(j,k)\cap I(i,k)| \ge 1.$$

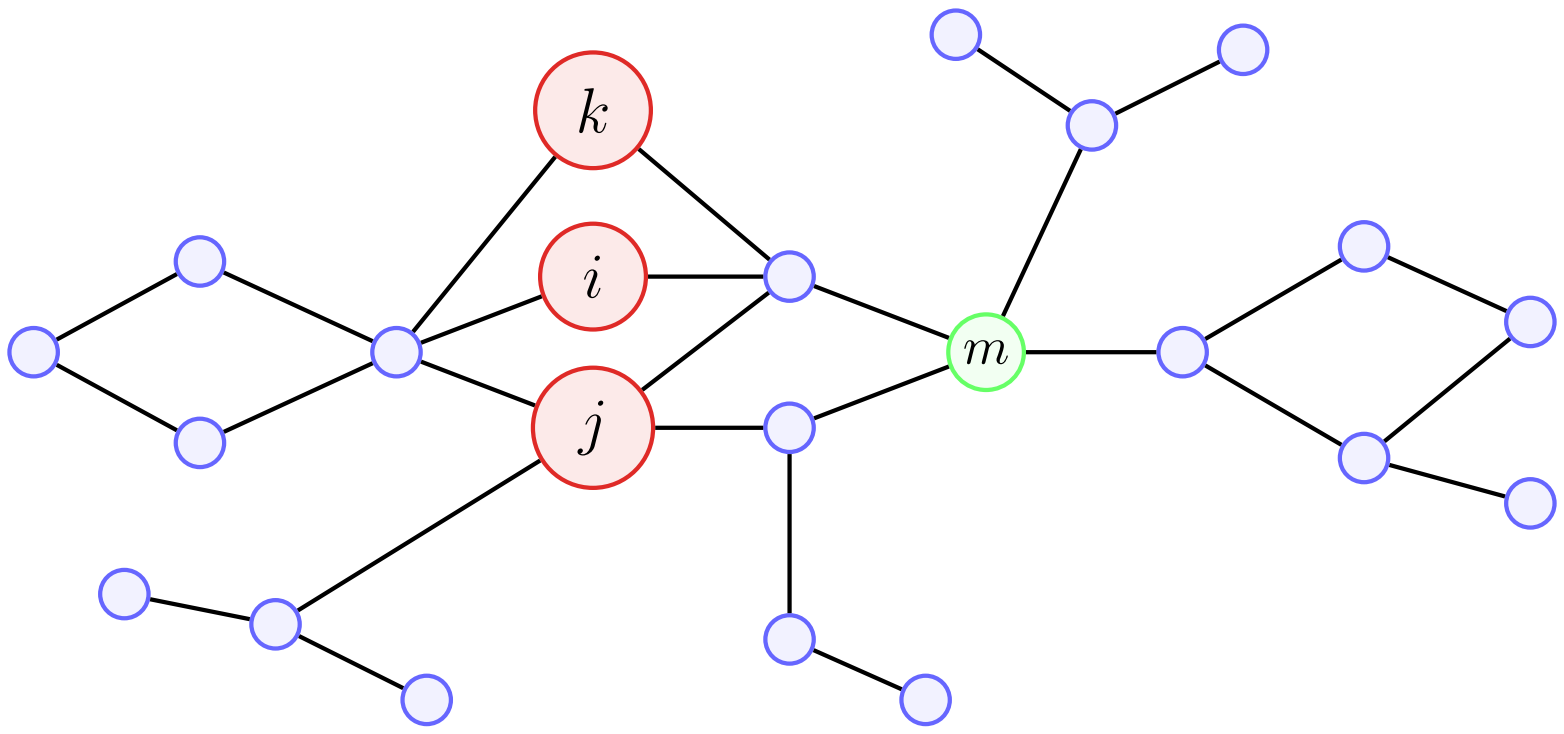
\begin{figure}[t!]
\centering
\begin{tikzpicture}[
  node/.style={circle,draw=green!60,fill=green!5,thick,minimum size=5mm,inner sep=0pt,font=\footnotesize},
    sigma/.style={circle, draw=CombinatoricaRed, fill=CombinatoricaRed!10, thick, minimum size=3mm},
  small/.style={circle,draw=blue!60,fill=blue!5,thick,minimum size=3.2mm,inner sep=0pt},
  edge/.style={thick}]
  \node[small] (i)  at (0,0)   {};
  \node[sigma] (a1) at (1.3,0.5) {$i$};
  \node[sigma] (a2) at (1.3,-0.5){$j$};
  \node[small] (b1) at (2.6,0.5) {};
  \node[small] (b2) at (2.6,-0.5){};
  \node[node] (c)  at (3.9,0)  {$m$};
  \node[small] (j)  at (5.2,0)  {};
  \node[sigma] (N)  at (1.3,1.6) {$k$};
  \draw[edge] (b1)--(c)--(j);
  \draw[edge] (i)--(a2)--(b2)--(c);
  \draw[edge] (a2)--(b1);
  \draw[edge] (i)--(a1);
  \draw[edge] (a1)--(b1);
  \draw[edge] (i)--(N); \draw[edge] (N)--(b1);
  \node[small] (bj1) at (6.4,0.7){}; \node[small] (bj2) at (6.4,-0.7){};
  \node[small] (bj3) at (7.5,0.2){}; \node[small] (bj4) at (7.5,-1.0){};
  \draw[edge] (j)--(bj1); \draw[edge] (j)--(bj2)--(bj3); \draw[edge] (bj2)--(bj4);
  \draw[edge] (bj1)--(bj3);
  \node[small] (aj1) at (4.6,1.5){}; \node[small] (aj2) at (5.6,2.0){}; \node[small] (aj3) at (3.7,2.1){};
  \draw[edge] (c)--(aj1)--(aj2); \draw[edge] (aj1)--(aj3);
  \node[small] (bi1) at (-1.3,0.6){}; \node[small] (bi2) at (-1.3,-0.6){};
  \node[small] (bi3) at (-2.4,0){};
  \draw[edge] (i)--(bi1); \draw[edge] (i)--(bi2)--(bi3);
  \draw[edge] (bi1)--(bi3);
  \node[small] (ai1) at (-0.8,-1.8){}; \node[small] (ai2) at (0.2,-2.3){}; \node[small] (ai3) at (-1.8,-1.6){};
  \draw[edge] (a2)--(ai1)--(ai2); \draw[edge] (ai1)--(ai3);
  \node[small] (I1) at (2.6,-1.9){}; \node[small] (I2) at (3.5,-2.3){};
  \draw[edge] (b2)--(I1)--(I2);
\end{tikzpicture}
\caption{A modular network that is not a median network.  
Nodes $i,j,k$ have two intersections of their shortest paths on either side.  Node $m$ is the unique median and the unique coup-stable node.}
\label{fig:modulargraph}
\end{figure}

For example, Figure \ref{fig:modulargraph} gives  an example of a modular network that is not a median network (and hence not a tree),
and yet still admits a coup-stable node.

Let us now rule out problematic cycles, like the one in Figure \ref{fig:counterexample-multi}.  

First, we need some auxiliary definitions.   

A \emph{block} of a network is a maximal set of nodes that is connected through the links among its nodes and stays connected when any one of its nodes is removed.

Recall that a (three dimensional) \emph{cube} $Q_3$ is the network on eight nodes, its \emph{corners}, labeled by the binary strings $000,\dots,111$, in which two corners are linked when their labels differ in one position. 

Note that in a cube, the corners split into two sets of four, $\{000,011,101,110\}$ and $\{100,010,001,111\}$, with no link inside either set.  
A cube $Q_3$ within a network is \emph{open} if each of these two sets contains a corner with no link leaving the cube.

Let us say that a network has \emph{well-structured cycles} 
if every cycle of six or more nodes either has a chord or is
part of a block in the network that is an open cube.  

Note that cycle the network in Figure \ref{fig:counterexample-multi} is not 
well-structured.   
It would become well-structured if we either added a chord (e.g., from node 1 to 6) or embedding it in a open cube by adding a node that connects to nodes $1,2,3$ and another node that connects to nodes $4,5,6$.
If we make either of those changes, then the network becomes a modular network that has well-structured cycles and there would exist a coup-stable node (node 6 in the first case, and the node linked to $1,2,3$ in the other case).

\begin{theorem}\label{thm:modular}
Consider a modular network with well-structured cycles. Then every median node is coup-stable.  
\end{theorem}

Note that if there is just one coup-stable node, it must be a median node.
There are modular networks with well-structured cycles that have non-median nodes be coup stable, as we show in the Online Appendix.

The proof of Theorem \ref{thm:modular} is non-trivial.  It leverages properties of median nodes to show that they cannot be defeated.  We return to the intuition behind the result when we present our ``Meta Theorem'' (Theorem \ref{thm:meta}) below.  

Theorem~\ref{thm:modular} goes beyond the existing literature \citep{bandelt1985,bandeltdahlmannschutte1987}, which cover networks that are absolute retracts, which are a strict subset of the those that have well-structured cycles.  For example, any modular network embedding an open cube that is a block has breadth at least three and hence is not an absolute retract.\footnote{We do not provide all graph theoretic definitions here, so see \cite{bandelt1985,bandeltdahlmannschutte1987}, for instance, for definitions of absolute retracts and their relation to modular networks of breadth at most two.} 

In a cube, the corner opposite the median draws support from three directions at once, and no single neighbor of the median collects all of it; openness ensures that this dispersed support never adds up to a majority.

Figure \ref{fig:tight-modular} in the Online Appendix demonstrates that modularity alone---without the restriction on well-structured cycles---does not guarantee existence of a coup-stable node. 
In particular, that figure shows that the chordless-cycle restriction in Theorem \ref{thm:modular} cannot simply be dropped.

\subsection{Local hubs and a Meta Theorem}
\label{sec:localhubs}

We now present a more general result: a single, simple condition that guarantees coup-stability across a large class of networks, encompassing the results above.
The result is more encompassing, but involves a condition that is more directly about a node rather than a network.  The condition is easy to check in some networks but hard to check in others, so this theorem is complementary to our other results.

A node $i$ is a \emph{local hub} if $i$ is a median and for every $j \ne i$ with $|P(i,j)| \leq n/2$, there exists a neighbor $k \in N_i$ such that $d(k,h) < d(i,h)$ for every $h \in P(j,i)$. 

In other words, a local hub is a median such that, for each rival it does not defeat, a single neighbor of $i$ is closer than $i$ to every supporter of that rival. Being a local hub guarantees coup-stability, regardless of any other conditions on network structure.

\begin{theorem}[A Meta Theorem]
\label{thm:meta}
If a node $i$ is a local hub, then it is coup-stable.
\end{theorem}

The proof of the theorem is simple, and so we give it here directly. Suppose
that $i$ is a local hub but to the contrary that it is not coup-stable. 
There there exists some $j$ such that $|P(j,i)|>n/2$. Thus, $|P(i,j)| \leq n/2$  so the local hub condition  delivers a neighbor $k\in N_i$ with $d(k,h)<d(i,h)$ for every $h\in P(j,i)$.   Thus, $d(k,h)=d(i,h)-1$, for every $h\in P(j,i)$ for every other node $h$ it follows that $d(k,h)\le d(i,h)+1$, since $k$ is a neighbor of $i$.  Summing over all nodes, $k$ is strictly closer to a strict majority, and no more than one further from other nodes than $i$,  which contradicts that $i$ is a median. Hence no $j$ defeats $i$, and $i$ is coup-stable. 

\medskip

Even though the Meta Theorem is straightforward to prove, verifying that the condition holds for some node in some classes of networks is nontrivial.  For instance, the neighbor step in the proof of Theorem~\ref{thm:modular}, which establishes the local hub condition is involved.
Nonetheless, there are also cases where it is very easy to verify that the local hub condition holds.
The simplest such corollary is for trees.

\begin{corollary}
\label{cor:tree-suff}
Every median of a tree is a local hub, and hence coup-stable.
\end{corollary}

A sketch of the proof that the local hub condition holds for a median in a tree is as follows.    A median node $i$ splits the remaining nodes into branches, none exceeding half the nodes.  One can verify this by noting that if some branch has more than half of the nodes, then the node closest to $i$ on that branch has a lower total distance to all nodes, which contradicts the fact that $i$ is a median.  Each branch's closest node to $i$ satisfies the conditions of the $k\in N_i$ being closer to any node on that branch which are the only possible supporters of any $j$ on that branch against $i$.

\subsection{Split Networks}
\label{sec:split}

A very different kind of network structure also guarantees that every median is a local hub: split networks. 

A network $g$ is a \emph{split network} if the set of nodes $N$ partitions into a nonempty clique $K$ (every pair of nodes in $K$ is linked) and an independent set $I$ (no pair of nodes in $I$ is linked) \citep{foldeshammer1977,Collins_Trenk_2021}.\footnote{There can be multiple partitions of the same split network that satisfy the definition.  $K_5$ minus the edge $\{4,5\}$ admits cores $\{1,2,3\}$, $\{1,2,3,4\}$, or $\{1,2,3,5\}$, with $4$ or $5$ then belonging to the clique without being a median (they are nevertheless coup-stable, by Proposition~\ref{prop:n2}).
In such a case, we take a partition with a largest clique (any one, if there are several).}
Core-periphery networks \citep{hojmanszeidl2008,galeotti2010law} and nested split networks (the threshold graphs of \citealp{chvatalhammer1977,mahadevpeled1995,konig2014nestedness}) are special cases of split networks.

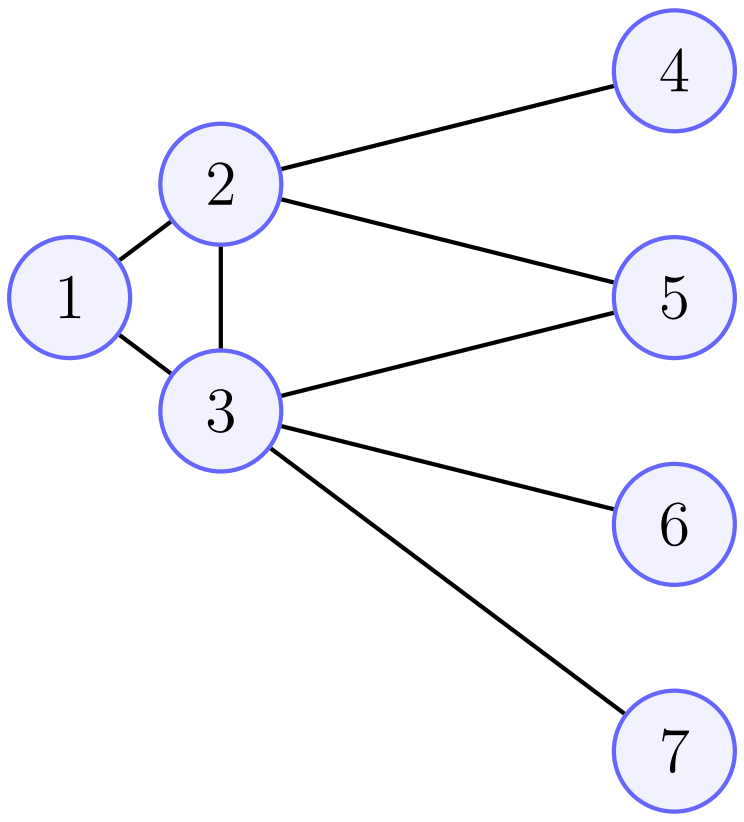
\begin{figure}[H]
\centering
\begin{tikzpicture}[
    node/.style={circle, draw=blue!60, fill=blue!5, thick, minimum size=8mm, inner sep=0pt},
    edge/.style={thick}
]
\node[node] (N6) at (-1,1.5)  {$1$};
\node[node] (N0) at (0,2.25)  {$2$};
\node[node] (N1) at (0,0.75)  {$3$};
\node[node] (N2) at (3,3)     {$4$};
\node[node] (N3) at (3,1.5)   {$5$};
\node[node] (N4) at (3,0)     {$6$};
\node[node] (N5) at (3,-1.5)  {$7$};
\draw[edge] (N1) -- (N5);
\draw[edge] (N6) -- (N0);
\draw[edge] (N6) -- (N1);
\draw[edge] (N1) -- (N4);
\draw[edge] (N0) -- (N3);
\draw[edge] (N1) -- (N3);
\draw[edge] (N0) -- (N2);
\draw[edge] (N0) -- (N1);
\end{tikzpicture}
\caption{A split network: nodes $1,2,3$ form the clique $K$, and $4,5,6,7$ form the independent set $I$.
}
\label{fig:splitgraph}
\end{figure}

\begin{corollary}
\label{cor:split-hub}
If $g$ is a split network, then every median lies in the clique, and every median is a local hub and hence coup-stable.
\end{corollary}

The logic behind Corollary~\ref{cor:split-hub} is as follows. 
First, note that every median must be in the core.   Any periphery node cannot be connected to all of the core (or we could increase the core size, contrary to our definition of the core).  Thus, some core node has all of the same connections as the periphery node (other than itself), plus at least one additional connection.
So, 
consider a median node $i$. 
Consider any 
challenger $j$ that $i$ does not defeat.
If $j$ is independent, then only $j$ itself supports the challenge, since every other node is at least as close to the median.  Then $j$ itself, if it is linked to the median, and otherwise any member of the core that $j$ is connected to satisfies the conditions of $k$.
If $j$ is another clique node, the coalition consists of $j$ together with whichever independent nodes are adjacent to $j$ but not to the median. That coalition is reached from $i$ through a single neighbor of $i$:  $j$ itself (since they are both in the core). 

Split networks that have a core of at least three nodes are not modular.  Thus, these are a  distinct class of networks that are still covered by the Meta Theorem. Their stability does not come from centrality (alone): instead clique members are equidistant from one another and indifferent in any contest between two of them, and so the nodes in a large clique are balanced in terms of their support: none of them has a commanding lead over others.
This is the \emph{stability from balance} described in the introduction, and the larger the clique, the more nodes who are indifferent (Section~\ref{sec:split-robust} makes this precise).

In a special subclass of split networks---nested split networks---in which connectivity is organized by nested neighborhoods, we can 
completely characterize the coup-stable nodes.

\begin{proposition}
\label{prop:nested-split}
In a connected nested split network, $\mathrm{CS}(g)=\{i:|N_i|\ge n/2\}$.
\end{proposition}

The threshold is $n/2$ because the coup rule requires a \emph{strict} majority: at $|N_i|=n/2$ exactly, the strongest challenger commands $n/2$ nodes, one short of a majority, so $i$ survives.

The degree condition is not necessary on split networks more generally: a node can be coup-stable below the $n/2$ degree threshold and, moreover, non-median nodes can be coup-stable, as we show in the Online Appendix.
Indeed, Corollary~\ref{cor:split-hub} above only establishes that medians of a split network are coup-stable. The next result fully characterizes the coup-stable set for split networks.

For an independent node $i$, let $F(i) := \{v \in I \setminus \{i\} : N_v \cap N_i = \varnothing\}$ denote the independent nodes sharing no clique neighbor with $i$.

\begin{proposition}
\label{prop:split-CS}
Let $g\ne K_n$ be a connected split network with clique $K$ and independent set $I$, and for a clique node write $N_I(\cdot)$ for its neighbors in $I$. A clique node $i$ is coup-stable if and only if
\[
\max_{j\in K\setminus\{i\}} \bigl|N_I(j)\setminus N_I(i)\bigr| \;\le\; \Bigl\lfloor\tfrac{n}{2}\Bigr\rfloor - 1.
\]
An independent node $i$ is coup-stable if and only if it is not defeated by any clique member:
\[
\bigl|K\setminus N_i\bigr| \;+\; \max_{j\in K}\bigl|N_I(j)\cup F(i)\bigr| \;\le\; \left\lfloor\frac{n}{2}\right\rfloor.
\]
\end{proposition}

\subsection{The Partition Theorem}
\label{sec:partition}

The Meta Theorem (Theorem~\ref{thm:meta}) works by exhibiting, for every possible challenger, a single neighbor of the incumbent that is closer than the incumbent to every member of the challenger's coalition, and so commands that coalition entirely. Now, we define a structural condition of a different kind, based on partitioning the network around a single node into subnetworks that are not too large, which guarantees the centrality of that single node.  That condition is sufficient by itself for that node to be a network median and 
coup-stable.

A network $g$ is {\sl partitionable} if there is a {\sl bridge node} $i$ such that the nodes $N\setminus i$ can be partitioned into $m$
groups $C_1, \ldots C_m$ where the largest group is of size at most $\frac{n}{2}$, and if $j,k$ are in different groups then all geodesics between them pass through $i$.

\begin{theorem}[The Partition Theorem]
\label{thm:partition}
If a network is partitionable with bridge node $i$, then $i$ is a network median and is coup-stable.
\end{theorem}

On trees, Theorem~\ref{thm:partition} gives not merely sufficiency but necessity, and so pins down the coup-stable set exactly.

\begin{corollary}
\label{thm:tree}
Let $g$ be a tree network. Then a node $i$ is coup-stable if and only if it is a network median; i.e.\ $\mathrm{CS}(g) \;=\; \mathrm{Med}(g)$.
This implies that if $n$ is odd, the network median is the unique coup-stable leader, and if $n$ is even, there are at most two coup-stable leaders, and they are adjacent in the tree.
\end{corollary}

Corollary~\ref{thm:tree} shows that the classical results on trees 
mentioned above are implied by the Partition Theorem.%
\footnote{\citet{demange1982single}'s Theorem~2(a) gives a non-empty core for any proper simple game with strict single-peaked preferences; distance-based preferences on a tree are one instance, by her Example~2, when no voter is equidistant from two nodes, with the core's $Q$-maximal element coinciding with our network median; when voters can be equidistant, as here, the inclusion $\mathrm{Med}(g)\subseteq\mathrm{CS}(g)$ follows from Theorem~1 of \citet{HansenThisse1981}. Theorem~\ref{thm:partition} delivers both inclusions and the cardinality of $\mathrm{CS}(g)$ directly.}

Theorem \ref{thm:partition} neither implies the Meta Theorem nor is implied by it.  
It is easy to see that the Meta Theorem is not a corollary:  for instance, an example is the network in Figure \ref{fig:modulargraph}, where node $m$ is the median but the group of nodes to $m$'s left are more than $\frac{n}{2}$. 

To show that Theorem \ref{thm:partition} is not a corollary of the Meta Theorem requires a more elaborate argument. Consider a network on $n=10$ nodes with unique median node $i$ 
that has two paths of two nodes each, attached to the rest of the network only through $i$, and two further neighbors $a,b$; with $j$ adjacent to $a$ and $b$; $x$ adjacent to $a$ and $j$; $y$ adjacent to $b$ and $j$. The two paths and $C=\{a,b,x,y,j\}$ satisfy the partition hypothesis, so $i$ is coup-stable. But $j$ is not defeated by $i$ ($|P(i,j)|=5=n/2$), and $P(j,i)=\{x,y,j\}$ is reached from $i$ through two separate nodes — $x$ only via $a$, $y$ only via $b$. This network is also neither modular nor a split network, and $i$ has only four links, fewer than $n/2$, so the Partition Theorem is the only result that covers it.

\begin{figure}[t!]
\centering

\begin{tikzpicture}[
  node/.style={circle,draw=blue!60,fill=blue!5,thick,minimum size=5mm,inner sep=0pt,font=\footnotesize},
  small/.style={circle,draw=blue!60,fill=blue!5,thick,minimum size=3.2mm,inner sep=0pt},
  edge/.style={thick}]
  \node[small] (i)  at (0,0)   {};
  \node[small] (a1) at (1.3,0.5) {};
  \node[small] (a2) at (1.3,-0.5){};
    \draw[edge] (a1)--(a2);
  \node[small] (b1) at (2.6,0.5) {};
  \node[node] (b2) at (2.6,-0.5){$i$};
  \node[small] (c)  at (3.9,0)  {};
  \node[small] (j)  at (5.2,0)  {};
  \draw[edge] (b1)--(c)--(j);
  \draw[edge] (i)--(a2)--(b2)--(c);
  \draw[edge] (a1)--(b2); 
  \node[small] (bj1) at (6.4,0.7){}; 
  \node[small] (bj2) at (6.4,-0.7){};
  \node[small] (bj3) at (7.5,0.2){}; 
  \node[small] (bj4) at (7.5,-1.0){};
  \draw[edge] (bj3)--(bj4);
  \draw[edge] (j)--(bj1); 
  \draw[edge] (j)--(bj2)--(bj3); 
  \draw[edge] (bj2)--(bj4);
  \node[small] (aj1) at (4.6,1.5){}; 
  \node[small] (aj2) at (5.6,2.0){}; 
  \node[small] (aj3) at (3.7,2.1){};
  \draw[edge] (aj2)--(aj3);
  \draw[edge] (c)--(aj1)--(aj2); 
  \draw[edge] (aj1)--(aj3);
  \node[small] (bi1) at (-1.3,0.6){}; 
  \node[small] (bi2) at (-1.3,-0.6){};
  \draw[edge] (bi1)--(bi2);
  \node[small] (bi3) at (-2.4,0){};
   \draw[edge] (bi1)--(bi3);
  \draw[edge] (i)--(bi1); 
  \draw[edge] (i)--(bi2)--(bi3);
  \node[small] (ai1) at (-0.8,-1.8){}; 
  \node[small] (ai2) at (0.2,-2.3){}; 
  \node[small] (ai3) at (-1.8,-1.6){};
  \draw[edge] (a2)--(ai1)--(ai2); 
  \draw[edge] (ai1)--(ai3);
    \draw[edge] (bi2)--(ai3);
  \node[small] (I1) at (2.6,-1.9){}; 
  \node[small] (I2) at (3.5,-2.3){};
  \draw[edge] (b2)--(I1)--(I2);
\end{tikzpicture}

\caption{A network satisfying the conditions of Theorem \ref{thm:partition} that is neither modular nor a split network.}
\label{fig:Cs}
\end{figure}
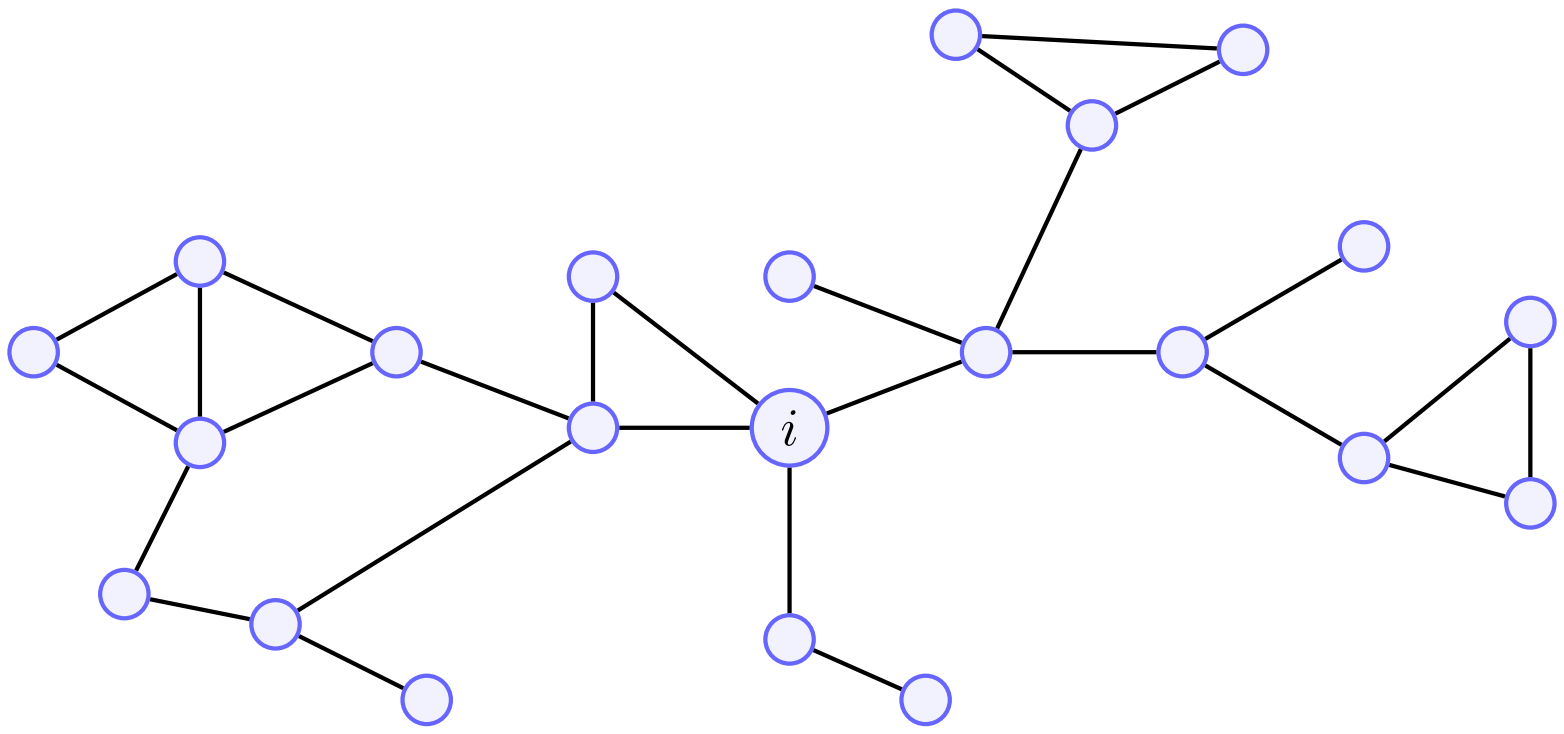

Theorem \ref{thm:partition} is illustrated in Figure \ref{fig:Cs}. It depicts a network satisfying the conditions of Theorem \ref{thm:partition} that is neither modular nor a split network.

Our results on existence 
are summarized in Figure~\ref{fig:netsummary}.
The results on coup-stable leadership form follow two distinct logics. One class are the trees, modular networks with well-structured cycles, and partitionable networks.  For these sorts of networks stability from centrality is guaranteed by the existence of some node(s) that sit in central positions and cannot be defeated. 
The other classes include split networks with a multiple-node clique at the core.  For split networks stability instead arises from balance: with a large enough clique none of the core has sufficiently more supporters than any other. 

\subsection{A Non-Median Coup-Stable Node}
\label{sec:nonmedian}

We conclude our main results on existence of coup-stable nodes with a note. In all our examples so far, a median has been coup-stable. This is not always true: a network can have a unique coup-stable node that is not a median.

\begin{figure}[H]
\centering
\begin{tikzpicture}[x=1.15cm,y=1cm,
  node/.style={circle,draw=blue!60,fill=blue!5,thick,minimum size=7mm,inner sep=0pt,font=\footnotesize},
  win/.style={node,draw=Green!60!black,fill=Green!12},
  med/.style={node,draw=CombinatoricaRed,fill=CombinatoricaRed!10},
  edge/.style={thick}]
  \node[win]  (n1) at (0,0)       {$1$};
  \node[node] (n2) at (1.8,2.25)  {$2$};
  \node[node] (n3) at (1.8,0.75)  {$3$};
  \node[node] (n4) at (1.8,-0.75) {$4$};
  \node[node] (n5) at (1.8,-2.25) {$5$};
  \node[node] (n6) at (3.6,1.5)   {$6$};
  \node[node] (n7) at (3.6,-1.5)  {$7$};
  \node[med]  (n8) at (5.4,0)     {$8$};
  \node[node] (n9) at (7.0,0)     {$9$};
  \foreach \u in {n2,n3,n4,n5}{\draw[edge] (n1)--(\u);}
  \draw[edge] (n2)--(n6); \draw[edge] (n3)--(n6);
  \draw[edge] (n4)--(n7); \draw[edge] (n5)--(n7);
  \draw[edge] (n6)--(n8); \draw[edge] (n7)--(n8); \draw[edge] (n8)--(n9);
\end{tikzpicture}
\caption{A network on nine nodes. Node $8$ (red) is the unique network median, yet the unique coup-stable node is $1$ (green): against $8$, node $1$ is supported by itself and its four neighbors, while $8$ is supported only by itself, $6$, $7$ and $9$.}
\label{fig:nine-node}
\end{figure}
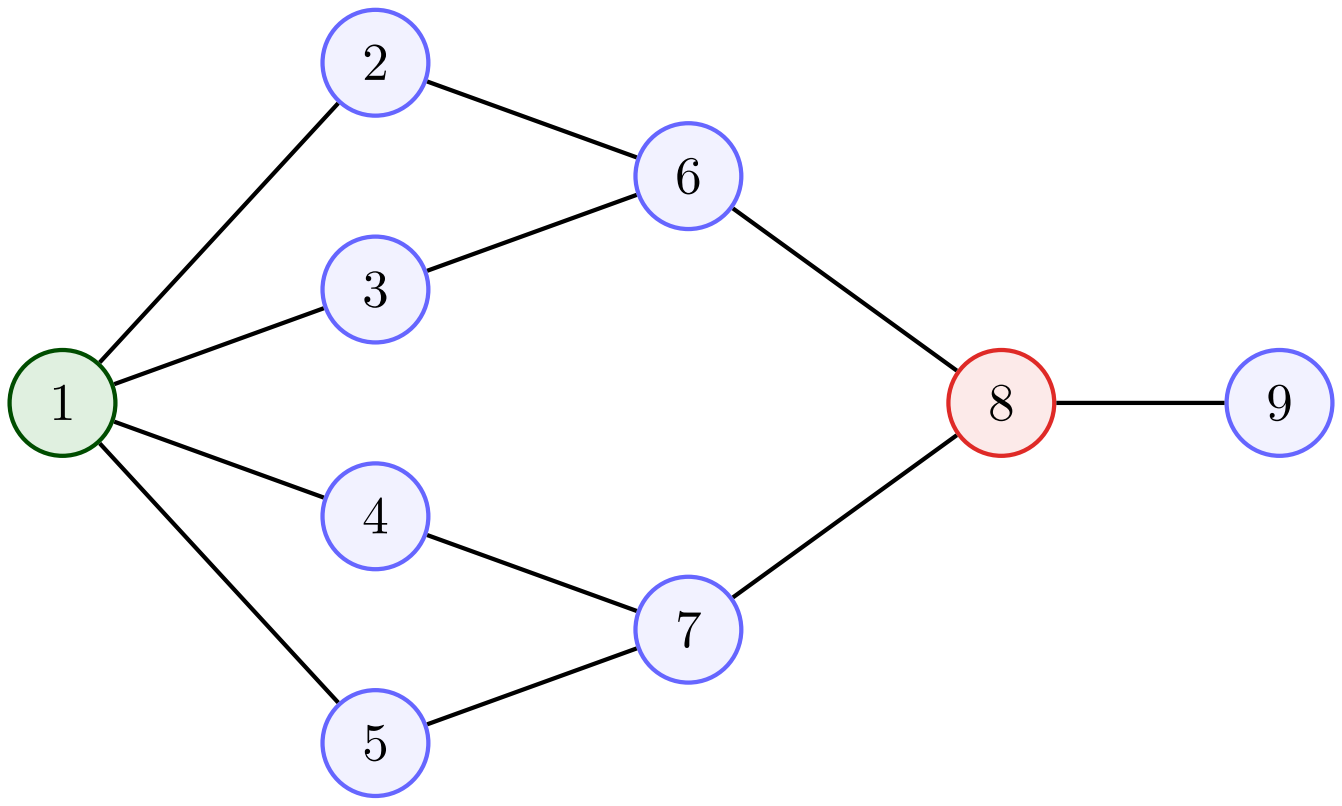

Consider the network in Figure~\ref{fig:nine-node}, with $n=9$. Node $8$ is the unique network median, with $\sigma(8)=14$ while every other node has total distance at least $15$. Yet $1$ is the unique coup-stable node: no challenger attracts more than four supporters against $1$, while $1$ defeats $8$ with the coalition $\{1,2,3,4,5\}$, and every other node is likewise defeated by $1$ or $8$.

The difference between the median and the coup-stable node reflects the difference between summing overall distances, as opposed to being close to a majority of nodes, but then more distant from a minority. Against $8$, node $1$ has five supporters and $8$ only four. But the supporters of $8$ gain more from their choice: $8$ and $9$ are each three steps closer to $8$ than to $1$, whereas each of $2,3,4,5$ is only one step closer to $1$ than to $8$. Since this network contains a chordless six-cycle, $1$--$2$--$6$--$8$--$7$--$4$--$1$, and falls into none of the classes covered by our results, it also suggests that a full characterization of coup stability is unlikely to rest on simple conditions.

More generally, a non-median node can be coup-stable for two reasons: it is close to a majority of the elite, as here, or its connections are shared with its challengers, so that many members are indifferent and abstain, as in two examples in the Online Appendix (and, for a node with at least $n/2$ connections, Proposition~\ref{prop:n2}).

A non-median coup-stable node can moreover defeat every other node by a strict majority. Taking three copies of the network in Figure~\ref{fig:counterexample-multi} and identifying their nodes $1$ and $6$ gives a network with $n=41$ in which node $1$ is the unique median, yet node $6$ defeats every other node, with at least $21$ supporters against each, while no challenger attracts more than $16$ against it. The details are in the Online Appendix.

\section{Fragility and Robustness}
\label{sec:robust}

The networks that admit coup-stable nodes for different reasons (stability from centrality and from balance) also turn out to have different fragilities. 
In particular, we now detail how fragile networks are to small changes in the network. To this end, it is useful to first define how ``far'' a coup-stable leader is from being deposed.

Two distinct quantities drive how fragile a leader or network is to changes: how many additional votes some challenger needs, which is the margin defined next, and how many votes a given change to the network can lead to. In a tree, where only additions matter because deleting a link disconnects the network, a single added link can change the preferences of a whole subtree (Proposition~\ref{thm:tree-fragile}). 
In a split network, adding links generally does not change much (if there is a large core) and deleting links, and a core leader survives any perturbation that changes fewer links than its margin and leaves its own core ties intact (Proposition~\ref{thm:split-robust}).  Cutting one of the leader's own core ties, by contrast, can move a whole bloc (Theorem~\ref{thm:ownties}). The proofs of Propositions~\ref{thm:tree-fragile} and~\ref{thm:split-robust} are in the Appendix, and the remaining proofs of this section are in the Online Appendix.

The \emph{margin} of a coup-stable node $i$ is defined by
\[
\mu(i) \;:=\; \min_{j\ne i}\bigl(\lfloor n/2 \rfloor +1 - |P(j,i)| \bigr).
\]
Node $i$ is coup-stable if and only if $\mu(i) > 0$.  The margin measures how many additional votes the strongest challenger would need to depose $i$. Write $\bar S(i):=\max_{j\ne i}|P(j,i)|$ for the size of the strongest challenger's coalition, so that $\mu(i)=\lfloor n/2\rfloor+1-\bar S(i)$.

A \emph{perturbation} of size $q$ of a network $g$ is a set of  $q$ changed (added if not present or deleted if present) links, producing a new network $g'$ that is required to remain connected. We say that a perturbation \emph{deposes} a coup-stable node $i$ if $i$ is not coup-stable in $g'$. 

Let $\Omega$ denote the nodes involved in links changed under the perturbation, so $|\Omega|\le 2q$, and let $d'$, $P'$ denote distances and preference relationships relative to the perturbed network $g'$.

\subsection{Hierarchies are Fragile}
\label{sec:hierarchies-fragile}

First, when it comes to trees (hierarchies), we note that a single added link can completely alter the coup-stable set.

On the one hand, 
Figure~\ref{fig:counterexample-multi} shows that adding a single link to a tree can result in the non-existence of coup-stable nodes.   Deleting any link from the cycle in that network makes that network into a tree, so it can be obtained by adding a single link to a tree.

Differently, we show that it is also possible for a single added link to change the set of coup-stable nodes to be completely different from the original coup-stable set and still nonempty. 

For a tree $g$ and a node $i$, the \emph{branches} at $i$ are the components of $g-i$; for any node $y\ne i$, write $B_y(i)$ for the branch containing $y$. For any node $k\ne i$, let $T_k(i)$ denote the set of nodes whose shortest path to $i$ passes through $k$, including $k$ itself. 

On a tree, the coalition supporting any challenger $j$ against $i$ satisfies $P(j,i)\subseteq B_j(i)$: any node outside $j$'s branch reaches $j$ only through $i$, and so prefers $i$.  Only members of $B_j(i)$ might prefer $j$. If  $j$ is the branch root (the node in the branch closest to $i$), then the inclusion is an equality, $P(j,i)=B_j(i)$, since every $y\in B_j(i)$ has $d(y,i)=d(y,j)+1$.
In particular,
a lateral shortcut between two nodes---joining a neighbor $j$ of the incumbent $i$ to a node $k$ lying in a different component of $g-i$ and sitting at distance at least two from $i$---makes every node whose path to $i$ passes through $k$ strictly closer to $j$ than to $i$, so those nodes now prefer $j$ to $i$ along with $j$'s original branch.

\begin{proposition}
\label{thm:tree-fragile}
Let $g$ be a tree, $i\in\mathrm{CS}(g)$, $j$ a neighbor of $i$ and let $k\notin B_j(i)\cup\{i\}$ be any node with $d(i,k)\ge 2$. If
\[
|B_j(i)|+|T_k(i)| \;>\; \frac n2,
\]
then adding the single link $\{k,j\}$ leads $j$ to defeat $i$ and $j$ becomes a coup-stable node.
\end{proposition}

\begin{figure}[H]
\centering
\begin{tikzpicture}[
  node/.style={circle,draw=blue!60,fill=blue!5,thick,minimum size=7mm,inner sep=0pt,font=\footnotesize},
  lead/.style={circle,draw=green!55!black,fill=green!12,thick,minimum size=7mm,inner sep=0pt,font=\footnotesize},
  edge/.style={thick}, x=1.5cm]
  \node[lead] (i) at (0,0) {$i$};
  \node[node] (jj) at (-1,0) {$j$};
  \node[node] (b1) at (-2,0.55) {};
  \node[node] (b2) at (-2,-0.55) {};
  \node[node] (v) at (1,0) {};
  \node[node] (kk) at (2,0) {$k$};
  \node[node] (t1) at (3,0.55) {};
  \node[node] (t2) at (3,-0.55) {};
  \draw[edge] (b1)--(jj)--(i)--(v)--(kk)--(t1);
  \draw[edge] (b2)--(jj);
  \draw[edge] (kk)--(t2);
  \draw[edge,red!70,dashed] (kk) to[bend right=35] (jj);
  \node[red!70,font=\footnotesize] at (0.5,0.95) {added link};
  \draw[decorate,decoration={brace,mirror,amplitude=4pt},thick]
    (-2.45,-1.0) -- (-0.6,-1.0) node[midway,below=4pt,font=\footnotesize] {$B_j$};
  \draw[decorate,decoration={brace,mirror,amplitude=4pt},thick]
    (1.6,-1.0) -- (3.45,-1.0) node[midway,below=4pt,font=\footnotesize] {$T_k$};
\end{tikzpicture}
\caption{Illustration of Proposition~\ref{thm:tree-fragile}. The lateral link $\{k,j\}$ is such that all nodes in $T_k$ now prefer
$j$ to $i$. If $|B_j|+|T_k| >n/2$, the branch root $j$ deposes the leader $i$.}
\label{fig:treefragile}
\end{figure}
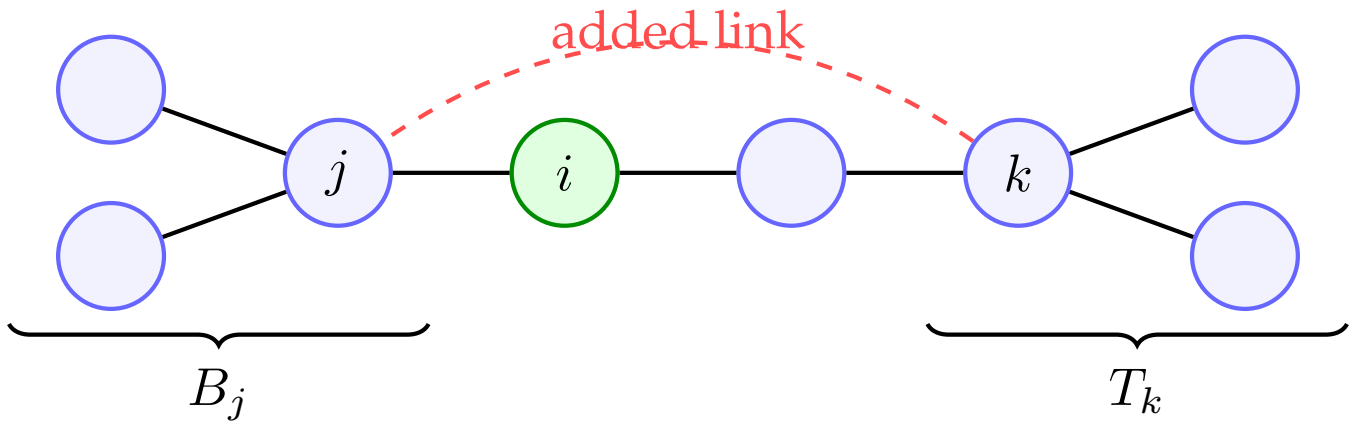

Figure~\ref{fig:treefragile} illustrates Proposition~\ref{thm:tree-fragile}: the added link gives $T_k(i)$ a one-step route to $j$, bypassing $i$, and leading $j$ to defeat $i$.

Proposition~\ref{thm:tree-fragile} says: if $j$'s own branch, together with the nodes behind some node $k$ at least two steps away in a different branch form a strict majority, then a single new link between $k$ and $j$ is enough to defeat $i$ and make $j$ coup-stable. By contrast, the center of a star keeps its $n-1$ connections after any added link, so it remains coup-stable (Proposition~\ref{prop:n2}); no node lies at distance two from it.

Line networks, and more generally hierarchies in which a median node has binary followers, are such that the proposition applies.

\begin{corollary}
\label{cor:tree-fragile-instances}
\

\begin{enumerate}[label=(\roman*)]
\item \emph{Path/Line Networks.} In line with $n\geq 5$ nodes, a median is defeated due to one added link.  If $n$ is odd with median $m^*=(n+1)/2$, then there are at least $n-3$ such links, of the form $\{m^*-1,k\}$ for $k\ge m^*+2$ (or its mirror image); and if $n$ is even with the medians $\{n/2,n/2+1\}$, the link $\{n/2-2,n/2+1\}$ suffices.
\item \emph{Two medians.} If $n\geq 4$ is even and a tree $g$ has two medians $i$ and $j$, then the branch at $i$ containing $j$ has exactly $n/2$ nodes, so $i$'s margin is $1$.  If, in addition, some node $k$ lies at distance at least two from $i$ on the $i$-side of the edge $ij$ (that is, $i$ has a neighbor other than $j$ that is not a leaf), then adding the link $\{k,j\}$ makes $j$ defeat $i$.
\item \emph{Hierarchies in which a median has binary followers.} In a tree of depth $h\ge 2$ with $n\ge5$ nodes, rooted at a median $i$ that has two connections, a link from the node $j$ at the head of the larger branch to any node in the other branch at distance at least two from $i$ allows $j$ to defeat $i$ and become coup-stable. 
\end{enumerate}
\end{corollary}

Read politically, the fragility of central coup-stable nodes in trees
 defines the logic of hierarchical rule.
Because links across large branches can be enough to defeat a leader, the leader 
must either (i) keep branches isolated or (ii) ensure that each branch is small so that many would need to be cross connected to defeat the leader.\footnote{ The leader could be directly linked to at least half of the elite, so having many branches, in which case Proposition~\ref{prop:n2} protects it against any added links.}   
This offers an explanation for why hierarchical and totalitarian regimes are so often marked by recurring purges of the officer corps or any members who make connections across branches \citep[compare the coup-proofing practices in][]{quinlivan1999coup}: the underlying network is fragile in exactly the sense of Corollary~\ref{cor:tree-fragile-instances}.  Staying in power means continually breaking up cross-cutting ties that would otherwise accumulate into a rival coalition. Section~\ref{sec:electorate-robust} considers the related instruments of adding or removing members.

This also provides the logic of why a government wants to split military and other branches of government into many small parts rather than allowing large branches to have a majority of the government or to have few branches that could collaborate.

Hierarchies in which two branches together hold a majority can be fragile.  
Politically, this echoes the purge logic above: policing lateral ties between branches can be essential when two branches could together command a majority.

\subsection{Core-Periphery Networks are Robust}
\label{sec:split-robust}

Next, we examine the robustness of the other broad class of networks in which coup stability was established:  split networks, in which stability comes from balance. We show that on a split network, a median node's margin is at least half the size of the clique (rounded down), so that a large core requires a correspondingly large number of link changes before coup-stability is altered, as long as the median's own ties to the core are left intact. We give an exact formula for the margin of every member of the core and identify which one is hardest to destabilize in nested split networks.

\begin{proposition}
\label{prop:core-margin}
Consider a split network and a node $i\in K$ in its clique.
\[
\mu(i) \;=\; \lfloor n/2 \rfloor - \max_{j\in K\setminus\{i\}}\bigl|N_I(j)\setminus N_I(i)\bigr|.
\]
When $K=\{i\}$ and $n\ge2$, $\mu(i)=\lfloor n/2\rfloor$.
On a nested split network, the margin is maximized at the median (possibly with ties), so a most-connected core member is also a highest margin node.
\end{proposition}

The formula shows that a core member's margin is governed by exposure: the size of the largest slice of the periphery that some rival reaches but $i$ does not. On a nested split network, periphery neighborhoods are totally ordered by inclusion, so exposure is minimized, and margin maximized, exactly at the member with the largest periphery neighborhood, the median (Corollary~\ref{cor:split-hub}).

Note that the median's margin satisfies $\mu(i)\ge\lfloor n/2\rfloor-\lfloor |I|/2\rfloor\ge\lfloor |K|/2\rfloor$.
This follows from the formula since a median's exposure is
at most half the periphery, which is $(n-|K|)/2$.

\begin{proposition}
\label{thm:split-robust}
Let $i\in K$ be a coup-stable member of the core clique with margin $\mu(i)$.
\begin{enumerate}[label=(\alph*)]
\item If $g'$ is obtained from $g$ by deleting any set of links among core members other than $i$, then $i$ remains coup-stable, regardless of how many links are deleted.
\item If $g'$ is any perturbation of size $q$ that does not delete any of $i$'s own ties to the core, then $i$ remains coup-stable whenever $q<\mu(i)$.
\end{enumerate}
\end{proposition}

A leader with a strong core only needs to watch their own ties: rewiring among other core members never touches $i$'s own relationships, since every clique member still reaches $i$ in one step and every periphery member's route to $i$ is unaffected, so no rival can gain a supporter against $i$ however much rewiring happens elsewhere. This is the opposite of a tree, where a single added link circumventing the leader can flip an entire branch of followers.

For additions, the margin is a lower bound on the price. Each new link brings the rival who receives it at most one new supporter, so closing a gap of $\mu(i)$ votes takes at least $\mu(i)$ links. This makes margin the appropriate measure for robustness to additions: a higher-margin core member has a weakly larger lower bound on the number of additions required. Proposition~\ref{prop:addition-cost} below characterizes when the bound can be attained.
This applies more generally, as long as $i$'s own core ties are left alone. Each added link can only net a challenger one more supporter, and deleted links not involving $i$ cannot by themselves help.   

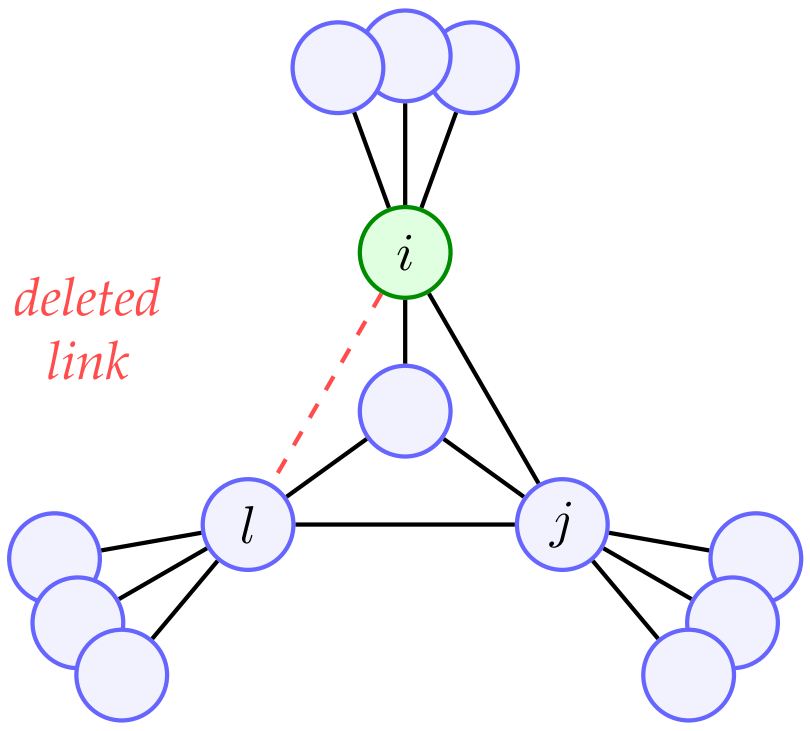
\begin{figure}[t!]
\centering
\begin{tikzpicture}[
  node/.style={circle,draw=blue!60,fill=blue!5,thick,minimum size=6mm,inner sep=0pt,font=\footnotesize},
  lead/.style={circle,draw=green!55!black,fill=green!12,thick,minimum size=6mm,inner sep=0pt,font=\footnotesize},
  edge/.style={thick}]
  \node[lead] (i) at (90:1.2) {$i$};
  \node[node] (l) at (210:1.2) {$l$};
  \node[node] (j) at (-30:1.2) {$j$};
  \node[node] (v4) at (90:0.15) {};
  \draw[edge] (i)--(j); \draw[edge] (l)--(j); \draw[edge] (i)--(v4);
  \draw[edge] (l)--(v4); \draw[edge] (j)--(v4);
  \draw[edge,red!70,dashed] (i)--(l);
  \node[red!70,font=\footnotesize\itshape,align=center] at (-2.1,0.7) {deleted\\link};
  \foreach \ang/\host in {70/i,90/i,110/i}{
    \node[node] (p\ang) at ([shift={(\ang:1.3)}]\host) {};
    \draw[edge] (\host)--(p\ang);}
  \foreach \ang/\host in {190/l,210/l,230/l}{
    \node[node] (q\ang) at ([shift={(\ang:1.3)}]\host) {};
    \draw[edge] (\host)--(q\ang);}
  \foreach \ang/\host in {-10/j,-30/j,-50/j}{
    \node[node] (r\ang) at ([shift={(\ang:1.3)}]\host) {};
    \draw[edge] (\host)--(r\ang);}
\end{tikzpicture}
\caption{The construction of this section with $\kappa=4$, $m=3$, $n=13$. Deleting the leader's clique tie $\{i,l\}$ hands $l$'s descendants to every rival: $P'(j,i)=\{j,l\}\cup \Phi_j\cup \Phi_l$ has $8>13/2$ members.}
\label{fig:exception}
\end{figure}

The one channel Proposition~\ref{thm:split-robust} leaves open is severing $i$'s own ties within the core.  This can lead other core members' peripheral connections to now be closer to another core member, for instance.
This is pictured in Figure~\ref{fig:exception}. Let $K=\{v_1,\dots,v_\kappa\}$, $\kappa\ge3$, and let $i=v_1$, $l=v_2$, $j=v_3$ each have $m$ peripheral connections, with $m\ge\max(\kappa-3,1)$, while the remaining clique nodes have none; $n=\kappa+3m$. The medians are $\{i,l,j\}$ and all three are coup-stable.

Now, delete the clique link $\{i,l\}$: $i$'s own tie to $l$. Every follower of $l$ now reaches $i$ in three links, through the rest of the clique, but reaches $j$ in two, and $l$ itself is at distance $2$ from $i$ and $1$ from $j$. So challenger $j$ commands
\[
P'(j,i) \;=\; \{j,l\}\cup \Phi_j\cup \Phi_l, \qquad |P'(j,i)| = 2+2m \;>\; \frac n2 \iff m\ge\kappa-3,
\]
where $\Phi_j,\Phi_l$ are the peripheral followers of $j$ and $l$, and $j$ defeats $i$. One deletion suffices, for every core size $\kappa$ (given $m\ge\kappa-3$). This is the destabilizing exception, and it is exactly the case excluded from Proposition~\ref{thm:split-robust}: severing the leader's own tie to a lieutenant who commands a large retinue pushes that retinue one step further from the leader while leaving it two steps from a rival. By contrast, deleting links among other core members leaves the incumbent's opposing coalitions unchanged.

Figure~\ref{fig:exception} shows the $\kappa=4$, $m=3$ instance: deleting $\{i,l\}$ hands $l$ and their three followers to $j$ in one move, eight votes out of thirteen.

The next result generalizes the construction of Figure~\ref{fig:exception}: it gives the exact effect of cutting some of $i$'s own ties, with the exact threshold when the best-placed rival lies outside the cut. For $D\subseteq K\setminus\{i\}$, write
\[
R_D(i) \;:=\; \{v\in I:\ v\notin N_I(i)\ \text{and}\ N(v)\subseteq D\}, \qquad r_D:=|R_D(i)|,
\]
for the periphery members whose only clique neighbors lie in $D$: the exclusive followers of the members $i$ cuts ties with.

\begin{theorem}
\label{thm:ownties}
Delete the links from $i$ to $D\subseteq K\setminus\{i\}$, and nothing else, keeping $g'$ connected. Then for every clique rival $j\notin D$,
\[
P'(j,i) \;=\; P(j,i)\cup D\cup R_D(i), \qquad |P'(j,i)| \;=\; 1+|N_I(j)\setminus N_I(i)|+|D|+r_D,
\]
while $P'(j,i)\subseteq P(j,i)\cup(D\setminus\{j\})\cup R_D(i)$ for a clique rival $j\in D$, and $P'(j,i)\subseteq\{j\}\cup D\cup R_D(i)$ for an independent rival. Consequently:
\begin{enumerate}[label=(\alph*)]
\item $i$ remains coup-stable whenever $|D|+r_D<\mu(i)$;
\item the bound is exact: if some rival attaining $i$'s exposure lies outside $D$, then $i$ survives if and only if $|D|+r_D<\mu(i)$.
\end{enumerate}
\end{theorem}

The next result formalizes the ranking claim in the discussion following Proposition~\ref{thm:split-robust}(b): that, among the core members that can be deposed by added links, a higher-margin core member never needs fewer added links to be deposed than a lower-margin core member. 
For a coup-stable core member $i$, let $\delta_+(i)$
denote the minimum number of link additions required
to depose $i$, with $\delta_+(i)=\infty$ if no such
additions exist. Let
\[
c_i=|I\setminus N_I(i)|
\]
denote the number of peripheral nodes not directly
connected to $i$.

\begin{proposition}\label{prop:addition-cost}
Fix $H=\lfloor n/2\rfloor$. Then,
\[
\delta_+(i)=\begin{cases}
\mu(i),&c_i\ge H,\\
\infty,&c_i<H.
\end{cases}
\]
Among core members with finite addition costs, the ranking by addition costs agrees exactly with the ranking by margins.
\end{proposition}

\subsection{Robustness to Changes in the Electorate}
\label{sec:electorate-robust}

The results above concern rewiring among existing nodes; we also ask the complementary question of adding or removing nodes themselves. We focus on the simplest such changes, involving a \emph{pendant node}, or leaf: a node with a single link.

\begin{theorem}
\label{thm:pendant}
Let $i$ be coup-stable. After attaching $q$ new pendant nodes to the network at arbitrary locations, $i$ remains coup-stable regardless of placement if and only if $q\le\rho(i):=n-2\bar S(i)$, where $\bar S(i)=\max_{j\ne i}|P(j,i)|$. For $q=\rho(i)+1$, placing all $q$ pendants at a challenger attaining the margin deposes $i$. A single new voter can depose a stable incumbent exactly when $n$ is even and $\mu(i)=1$.
\end{theorem}

A pendant node changes no distances among existing nodes, so its vote is determined entirely by which existing node it attaches to; Theorem~\ref{thm:pendant} says the electorate slack $\rho(i)$ is exactly the number of such votes an incumbent can absorb, however they are placed, before some single challenger's coalition can be pushed over half the enlarged electorate. The single-pendant case is sharp: one added voter suffices to depose $i$ if and only if $n$ is even and some challenger already commands exactly half the electorate, i.e.\ $\mu(i)=1$.

\begin{proposition}
\label{prop:leafdel}
Deleting a leaf from a tree with $n\ge3$ nodes moves every median of the resulting tree to a node that was, in the original tree, either already a median or adjacent to one.
\end{proposition}

Node \emph{deletion} is not simply the reverse of node addition, since removing a node can only weakly increase remaining distances.  Proposition~\ref{prop:leafdel} shows the effect stays local when the deleted node is a leaf. Deleting an interior node is not similarly contained: the fifteen-node network of Figure~\ref{fig:counterexample-multi}, which has no coup-stable leader at all, becomes stable once a single well-placed interior node is added connecting its hubs $1$ and $6$, and reverts to having none if that same node is removed---a single node can carry the entire stability of a network.

\section{Iterated Coup Stability on Hierarchies}
\label{sec:hierarchy}

So far, we have examined coup stability of a single node:  an overall leader.  Now we examine whether various sub-branches of a hierarchical government are also stable.

Specifically, if any given node's leadership can only be challenged by members of their own sub-organization, when is the entire hierarchy simultaneously stable, at every level? We formalize this question with a rooted version of the tree networks studied above.

A \emph{hierarchy} is a rooted tree $(T,i)$, where $i$ denotes the root of the tree $T$.
 
The rooted tree then has a series of subtrees, $T_k$ as defined above, and we now examine the stability of each $k$'s leadership within their subtree.

A challenge to $k$'s leadership of $T_k$ comes from within $T_k$: a challenger $j\in T_k\setminus\{k\}$ draws support $\{l\in T_k : d(l,j)<d(l,k)\}$. 
Node $k$ is \emph{sub-coup-stable} if no challenger's support within $T_k$ exceeds $|T_k|/2$, and a hierarchy is \emph{iteratively coup-stable} if every node is sub-coup-stable.

\begin{proposition}
\label{prop:balance}
Node $k$ is sub-coup-stable if and only if every descendant $c$ of $k$ satisfies $|T_c|\le|T_k|/2$. A hierarchy is iteratively coup-stable if and only if this balance condition holds at every node: no immediate subordinate's sub-organization ever exceeds half of their superior's.
\end{proposition}

Read plainly: a manager is safe exactly when no subordinate presides over more than half of the manager's own organization, and the whole hierarchy is iteratively coup-stable exactly when this holds everywhere.

The coup-stability condition has a familiar face given the tree structure: it is exactly being a median, applied locally within each subtree.

\begin{corollary}
\label{prop:centroid}
Node $k$ is sub-coup-stable if and only if $k$ is a network median of its own subtree $T_k$ (computed using $T_k$'s internal distances). A hierarchy is therefore iteratively coup-stable if and only if every node is the median of their own sub-organization.
\end{corollary}

Thus, iterated coup-stability is ordinary coup-stability, nested: a hierarchy survives at every level exactly when each manager occupies a central position among their subordinates.

Two natural families show how restrictive this balance condition is in practice. In an iteratively coup-stable hierarchy, a node with a single child is immune only if that child is a leaf, so no two consecutive single subordinate links can both be immune. Consequently, a line admits an iteratively coup-stable rooting if and only if $n\le 5$, whereas every complete binary tree (one in which every non-leaf node has two children and all leaves are at the same depth) is iteratively coup-stable.

This is a hierarchical counterpart of the strategy, discussed in Section~\ref{sec:hierarchies-fragile}, of splitting an organization into many small parts: an organization protects its leadership at every level exactly when authority branches into smaller sub-branches, none of which have a majority of nodes.

\begin{figure}[H]
\centering
\begin{tikzpicture}[
  ok/.style={circle,draw=green!55!black,fill=green!12,thick,minimum size=7mm,inner sep=0pt,font=\footnotesize},
  bad/.style={circle,draw=red!70!black,fill=red!12,thick,minimum size=7mm,inner sep=0pt,font=\footnotesize},
  leaf/.style={circle,draw=blue!60,fill=blue!5,thick,minimum size=5.5mm,inner sep=0pt,font=\scriptsize},
  edge/.style={thick}, x=1cm, y=1cm]
  \begin{scope}
    \node[ok] (r) at (0,0) {$10$};
    \node[ok] (A) at (-1.7,-1.5) {$4$};
    \node[ok] (B) at (0.1,-1.5) {$3$};
    \node[ok] (C) at (1.8,-1.5) {$2$};
    \node[leaf] (a1) at (-2.5,-3.0) {$1$}; \node[leaf] (a2) at (-1.7,-3.0) {$1$};
    \node[leaf] (a3) at (-0.9,-3.0) {$1$};
    \node[leaf] (b1) at (-0.3,-3.0) {$1$}; \node[leaf] (b2) at (0.5,-3.0) {$1$};
    \node[leaf] (c1) at (1.8,-3.0) {$1$};
    \draw[edge] (r)--(A); \draw[edge] (r)--(B); \draw[edge] (r)--(C);
    \draw[edge] (A)--(a1); \draw[edge] (A)--(a2); \draw[edge] (A)--(a3);
    \draw[edge] (B)--(b1); \draw[edge] (B)--(b2); \draw[edge] (C)--(c1);
    \node[font=\footnotesize,align=center] at (0,-4.1)
      {every manager is the median of their own\\ sub-organization: $4,3,2\le10/2$ and $1\le4/2,3/2,2/2$};
  \end{scope}
  \begin{scope}[xshift=8.4cm]
    \node[ok] (r2) at (0,0) {$10$};
    \node[bad] (A2) at (-1.4,-1.5) {$5$};
    \node[ok] (B2) at (1.5,-1.5) {$4$};
    \node[ok] (W) at (-1.4,-3.0) {$4$};
    \node[leaf] (w1) at (-2.2,-4.4) {$1$}; \node[leaf] (w2) at (-1.4,-4.4) {$1$};
    \node[leaf] (w3) at (-0.6,-4.4) {$1$};
    \node[leaf] (e1) at (0.7,-3.0) {$1$}; \node[leaf] (e2) at (1.5,-3.0) {$1$};
    \node[leaf] (e3) at (2.3,-3.0) {$1$};
    \draw[edge] (r2)--(A2); \draw[edge] (r2)--(B2);
    \draw[edge] (A2)--(W); \draw[edge] (W)--(w1); \draw[edge] (W)--(w2); \draw[edge] (W)--(w3);
    \draw[edge] (B2)--(e1); \draw[edge] (B2)--(e2); \draw[edge] (B2)--(e3);
    \begin{scope}[on background layer]
      \node[draw=red!70!black,dashed,rounded corners=6pt,fit=(W)(w1)(w3),inner sep=4pt] {};
    \end{scope}
    \node[red!70!black,font=\footnotesize] at (-1.4,-5.15) {$T_w$: $4$ of $5$};
    \node[font=\footnotesize,align=center] at (0.5,-6.0)
      {the root is immune ($5\le10/2$), its deputy is not:\\ a single direct report holds $4>5/2$};
  \end{scope}
\end{tikzpicture}
\caption{Iterated coup stability. The number inside a node $j$ is the size of the branch starting from it. Left: a hierarchy that is
iteratively coup-stable. Right: the same ten nodes such that the root node is coup-stable but its left deputy fails to be sub-coup-stable.}
\label{fig:hierarchy}
\end{figure}
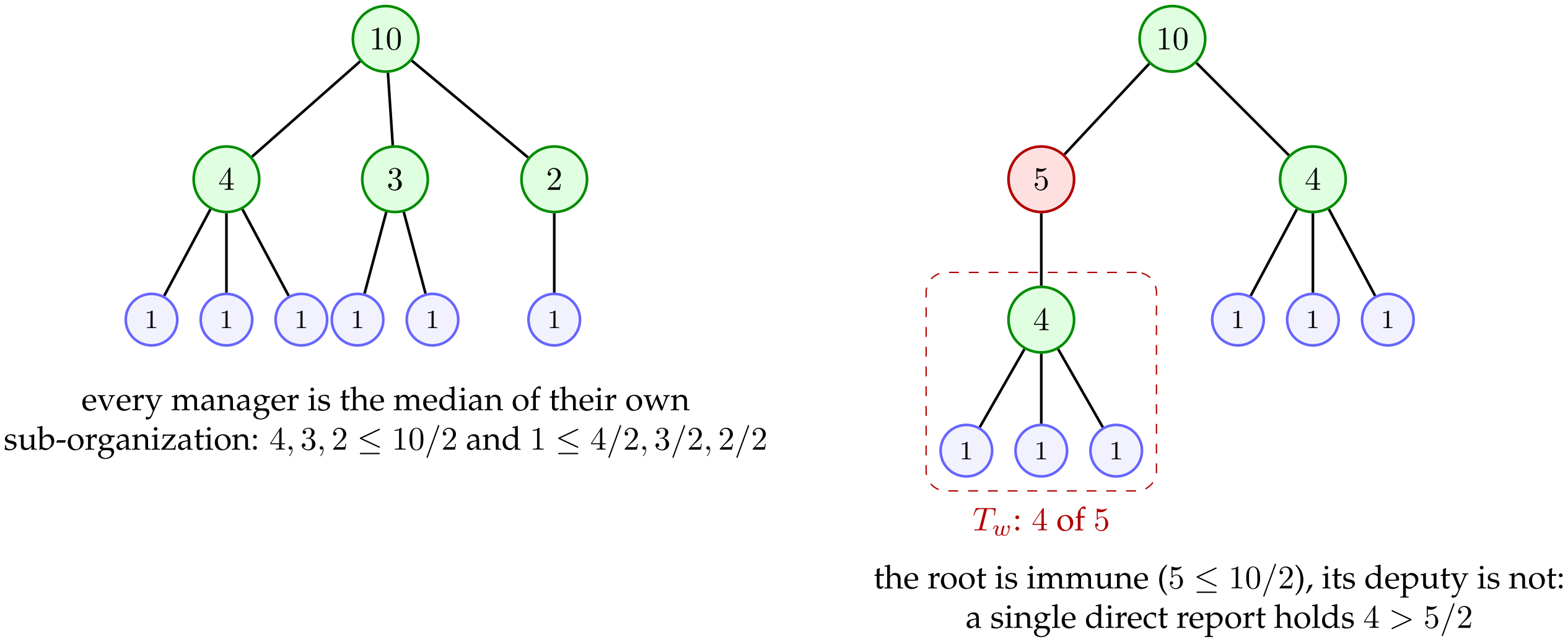

\noindent The figure displays the main idea: the strongest challenger is always an immediate descendant and iterative stability comes from 
each root being the median of its descendant branch (Corollary~\ref{prop:centroid}).  Any branch in which a node has a single direct descendant and more than one descendant fails stability, as in the right part of the figure.

\section{Conclusion}
\label{sec:conclusion}

We have studied leadership stability when people rank potential leaders by their distance in a network of ties, and define a leader coup-stable if no rival is preferred by a strict majority.   We showed that certain kinds of cycles can preclude existence of a coup-stable leader
We also identified two distinct (but overlapping) logics of stability. In trees, in modular networks with well structured cycles, and in partitionable networks, stability comes from centrality: a central node (a local hub, or a bridge node that splits the elite into sub-majority groups) is coup-stable.  The local hub condition of the Meta Theorem together with the Partition Theorem covers these cases. In core-periphery networks with a large core stability comes from balanced support among the core members:  none commands a large following relative to others. 
We showed that a coup-stable leader need not be a median. 
Different classes of networks differ in robustness: a single added link can overturn the leader in a hierarchy or tree, whereas a core leader withstands any rewiring among the other core members and any number of changes smaller than its margin that leave its own core ties intact. 

Several natural variations of the model leave our main conclusions intact. Under alternative definitions of coup stability (defeat by a strict plurality rather than a strict majority, or beating every rival rather than being unbeaten), our notion is the most permissive, so our existence results hold under the weakest requirement and our non-existence example is the sharpest. Distance-based preferences can also be grounded in resources: when a leader shares a budget with transfers that decline with distance, stability depends only on challengers willing to lead, and coincides with our baseline when resources are abundant. And if majority coalitions can instead reallocate a budget freely, stable allocations go only to medians that belong to every winning coalition. See the Online Appendix for details.

Giving each member equal weight in determining a majority, allows us to establish existence that go far beyond the existing literature.  If one requires stability against every possible weighting of nodes, then any network which has our non-existence example embedded in it has non-existence for some weightings.  Such a strong requirement thus limits one to much narrower extensions of trees.\footnote{
For modular networks, a coup-stable node exists for every weighting of the nodes exactly when the network has breadth at most two \citep{bandelt1985,bandeltdahlmannschutte1987}. The interval between nodes $u$ and $w$ is the set of nodes on shortest paths between them. A network has breadth at most two if, whenever the intervals from a node $u$ to the nodes of some set $W$ have only $u$ in common, the intervals from $u$ to some two nodes of $W$ already have only $u$ in common.  Since a cube has breadth three, every network with a cube block admits some weighting that leaves no node coup-stable. With equal weights, by contrast, Theorem~\ref{thm:modular} shows that every median of a modular network with well-structured cycles is coup-stable, including networks with open-cube blocks.}

Natural extensions of our analysis include endogenizing the network and studying the dynamics of challenges and selections among coup stable nodes.

\clearpage
\baselineskip0.45cm

\bibliography{coup
}

\clearpage
\baselineskip0.65cm

\section*{Appendix}
\label{app:proofs}

\subsection*{Proof of Theorem~\ref{thm:modular}}

\emph{Step 1: reduction to blocks.} Fix a median $i$. If a rival $j$ shares no block with $i$, let $a\ne i$ be the node at which the route from $i$ toward $j$ leaves the first block containing $i$. Removing $a$ separates $i$ from $j$. Every voter on $j$'s side of $a$ reaches $i$ through $a$, and so strictly prefers $a$ to $i$. Every other voter reaches $j$ through $a$, so a strict preference for $j$ over $i$ implies a strict preference for $a$ over $i$. Hence $P(j,i)\subseteq P(a,i)$, and it suffices to consider rivals in the blocks containing $i$. Fix such a block $B$. Every voter $h$ outside $B$ reaches $B$ through a single node $s_h$ of $B$, so $d(h,u)=d(h,s_h)+d(s_h,u)$ for every $u\in B$. Thus $h$ compares any two nodes of $B$ exactly as $s_h$ does.

\emph{Step 2: blocks without chordless cycles of six or more nodes.} Let $B$ be such a block, and let $j\in B$. A path that leaves $B$ can return only through the node at which it left, so shortest paths between nodes of $B$ stay in $B$; hence a median of any three nodes of $B$ lies in $B$, and $B$ is itself a modular network. We show that some neighbor $k$ of $i$ is closer than $i$ to every node of $B$ that strictly prefers $j$ to $i$. By Step 1, $k$ is then closer than $i$ to every voter who strictly prefers $j$, so $P(j,i)\subseteq P(k,i)$.

Regard $B$ as a network in its own right, fix distinct nodes $i,j$ of $B$, and write $S_j=P(j,i)$ for the nodes of $B$ strictly preferring $j$ to $i$. We exhibit a neighbor of $i$ that is closer than $i$ to every node of $S_j$, without any assumption on the size of $S_j$.

We use that a modular network is bipartite. If $m$ is a median of $x,y,z$, then $d(x,y)+d(y,z)+d(x,z)=2\bigl(d(x,m)+d(y,m)+d(z,m)\bigr)$ is even. But a shortest odd cycle $C$ of length $2r+1$ is isometric, and three of its nodes that cut it into arcs of lengths $r$, $r$ and $1$ have pairwise distances equal to the arc lengths, hence an odd sum $2r+1$; so a modular network has no odd cycle.

Case 1: $i,j$ are at distance at most two.

If they are at distance $1$, then $j$ itself is the witness: $g$ is bipartite, so $d(j,h)$ and $d(i,h)$ differ by exactly one for every $h$, and every $h\in S_j$ has $d(h,j)<d(h,i)$ by definition, giving $d(j,h)=d(i,h)-1$. If they are at distance $2$, let $c$ be a common neighbor of $i,j$ lying on a shortest $i$--$j$ path; then $c$ is the witness. For $h\in S_j$, bipartiteness makes $d(h,i)-d(h,j)$ even and positive, hence at least $2$, so $d(h,j)\le d(h,i)-2$, whence $d(c,h)\le 1+d(j,h)\le d(h,i)-1$, and the triangle inequality from $i$ forces equality: $d(c,h)=d(i,h)-1$.

Case 2: $i,j$ are at distance at least three.

Let $S_i=P(i,j)$. Let $\mathcal B_j$ denote the set of nodes $k\in S_j$ such that every shortest path from them to $i$ passes through $j$.   Similarly, define $\mathcal B_i$.  
Let $A_j=S_j\setminus \mathcal B_j$, and similarly $A_i =S_i\setminus \mathcal B_i $. Let $\Gamma_j$ denote the nodes $k$ in $S_j$ that lie on a shortest path between $i$ and $j$ (these include $j$), and define $\Gamma_i=S_i\cap I(i,j)$.     
Note that for each node $k\in A_j\setminus \Gamma_j$, given modularity there is a median node of $k,i,j$, denoted $h$ that lies on a shortest path between $i,j$.  That node $h$ has to be in $\Gamma_j$ (otherwise $k$ would not be closer to $j$ than $i$).  Moreover, all medians of  $k,i,j$ (that must lie on shortest paths between $i,j$) must be at the same distances as $h$ from $i,j$.       We record one fact about $h$ for use in the final step. Since $g$ is bipartite, $d(i,k)-d(j,k)$ is a positive integer of the same parity as $d(i,j)$, and $d(i,h)=\tfrac12\bigl(d(i,j)+d(i,k)-d(j,k)\bigr)$, so for $d(i,j)\ge 3$ we have $d(i,h)\ge\tfrac12(3+1)=2$. Thus every such median $h$ lies at distance at least $2$ from $i$ on the corridor.
Remaining nodes $Z$ are indifferent between $i$ and $j$ and either lie equidistant on a shortest path between $i,j$ or, given modularity, have a shortest path that passes through another node in $Z$ that lies on a shortest path between $i,j$.  
Let $M_i=\Gamma_i\cap N_i$, so these are the nodes at distance 1 from $i$ that lie on shortest paths to $j$. 

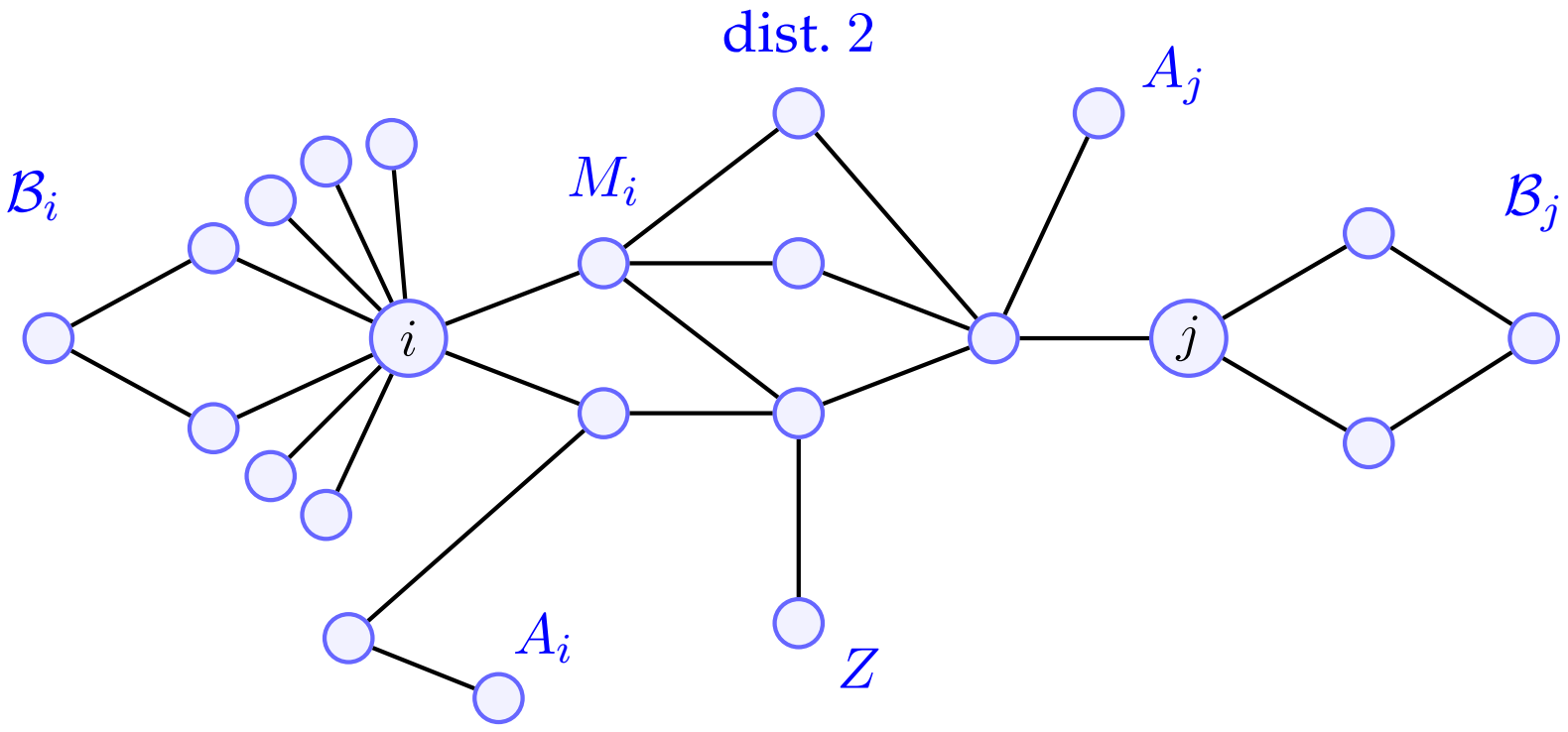
\begin{figure}[H]
\centering

\begin{tikzpicture}[
  node/.style={circle,draw=blue!60,fill=blue!5,thick,minimum size=5mm,inner sep=0pt,font=\footnotesize},
  small/.style={circle,draw=blue!60,fill=blue!5,thick,minimum size=3.2mm,inner sep=0pt},
  edge/.style={thick}]
  \node[node] (i)  at (0,0)   {$i$};
  \node[small] (a1) at (1.3,0.5) {};
  \node[small] (a2) at (1.3,-0.5){};
  \node[small] (b1) at (2.6,0.5) {};
  \node[small] (b2) at (2.6,-0.5){};
  \node[small] (b3) at (2.6,1.5){};
  \node[small] (c)  at (3.9,0)  {};
  \node[node] (j)  at (5.2,0)  {$j$};
  \draw[edge] (i)--(a1)--(b1)--(c)--(j);
  \draw[edge] (a1)--(b3)--(c);
  \draw[edge] (i)--(a2)--(b2)--(c);
  \draw[edge] (a1)--(b2);
  \node[font=\small,blue] at (1.3,1.05) {$M_i$};
  \node[font=\small,blue] at (2.6,2.05) {dist.\ $2$};
  \node[small] (bj1) at (6.4,0.7){}; \node[small] (bj2) at (6.4,-0.7){};
  \node[small] (bj3) at (7.5,0){};
  \draw[edge] (j)--(bj1)--(bj3); \draw[edge] (j)--(bj2)--(bj3);
  \node[font=\small,blue] at (7.5,0.9) {$\mathcal B_j$};
  \node[small] (aj1) at (4.6,1.5){};
  \draw[edge] (c)--(aj1);
  \node[font=\small,blue] at (5.1,1.75) {$A_j$};
  \node[small] (bi1) at (-1.3,0.6){}; \node[small] (bi2) at (-1.3,-0.6){};
  \node[small] (bi3) at (-2.4,0){};
  \draw[edge] (i)--(bi1)--(bi3); \draw[edge] (i)--(bi2)--(bi3);
  \foreach \a in {95,115,135,225,245}{
    \node[small] (p\a) at (\a:1.3){};
    \draw[edge] (i)--(p\a);
  }
  \node[font=\small,blue] at (-2.5,0.95) {$\mathcal B_i$};
  \node[small] (ai1) at (-0.4,-2.0){}; \node[small] (ai2) at (0.6,-2.4){};
  \draw[edge] (a2)--(ai1)--(ai2);
  \node[font=\small,blue] at (0.9,-2.0) {$A_i$};
  \node[small] (I1) at (2.6,-1.9){};
  \draw[edge] (b2)--(I1);
  \node[font=\small,blue] at (3.0,-2.2) {$Z$};
\end{tikzpicture}

\caption{The proof configuration: $i$ and $j$ joined by the geodesic corridor through $M_i$. $\mathcal B_j,A_j$ are nodes behind and off-corridor toward $j$; $\mathcal B_i,A_i$ the analogues for $i$; $Z$ the indifferent nodes. In the network drawn here, $i$ is the unique median and is coup-stable.}
\label{fig:modularproof}
\end{figure}

The configuration is pictured in Figure \ref{fig:modularproof}.

Claim: there must be a node in $M_i$ that is connected to all nodes on paths between $i,j$ that are at distance 2 from $i$.   
If $M_i$ has just one node then this is direct.   

\begin{figure}[H]
\centering

\begin{tikzpicture}[
  node/.style={circle,draw=blue!60,fill=blue!5,thick,minimum size=8mm,inner sep=0pt},
  edge/.style={thick},
  nonedge/.style={dashed,red!55,thick}]
  \node[node] (i)  at (0,0)      {$i$};
  \node[node] (h)  at (1.7,1.35) {$h$};
  \node[node] (hp) at (4.1,1.35) {$h'$};
  \node[node] (t)  at (5.8,0)    {$t$};
  \node[node] (kp) at (4.1,-1.35){$k'$};
  \node[node] (k)  at (1.7,-1.35){$k$};
  \draw[edge] (i)--(h)--(hp)--(t)--(kp)--(k)--(i);
  \draw[nonedge] (h)--(kp);
  \draw[nonedge] (k)--(hp);
  \node at (2.9,0)    {\footnotesize $h,k\in M_i$};
  \draw[->,thick,gray] (t) -- ++(1.4,0);
  \node at (7.9,0) {\footnotesize toward $j$};
\end{tikzpicture}

\caption{The forbidden induced cycle from the Claim. The edges $hh'$ and $kk'$ exist, the cross-links $hk'$ and $kh'$ are absent, and the routes $h'$--$t$ and $t$--$k'$ represent shortest-path segments, possibly containing intermediate vertices. Together with $i,h,k$, these form an induced cycle of length at least six.}
\label{fig:sixcycle}
\end{figure}
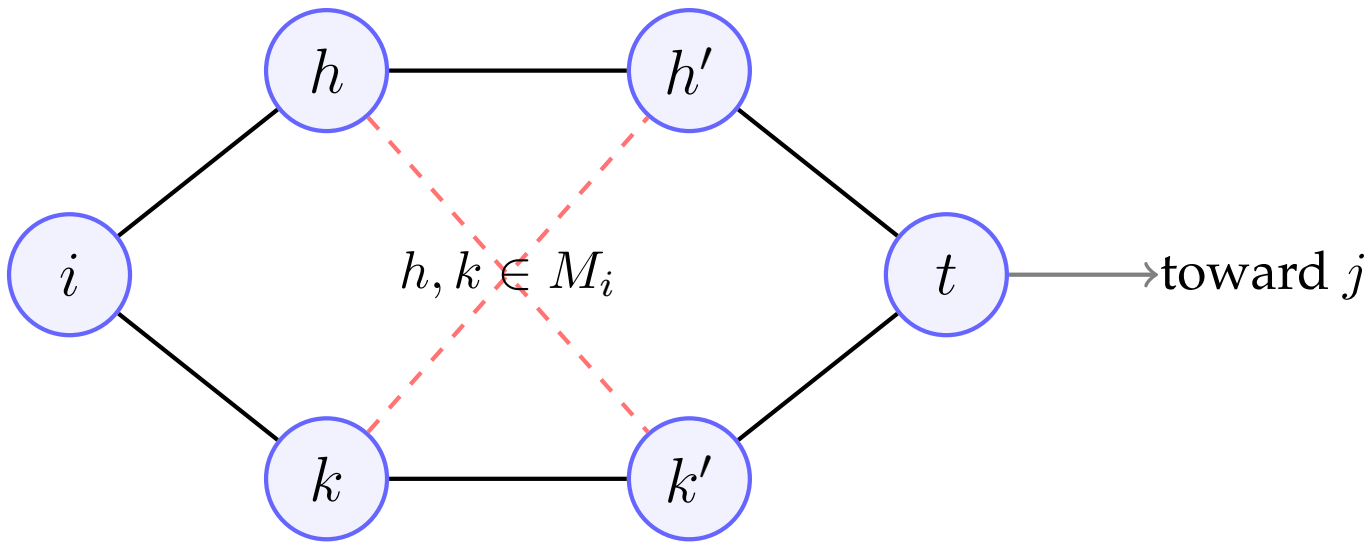

Suppose $M_i$ has two nodes $k,h$.  Suppose to the contrary.  Then this implies that there are some further nodes on shortest paths to $j$,  $k',h'$ such that $k$ is connected to $k'$ and $h$ to $h'$ but the links $kh'$ and $hk'$ are both absent.   Then it follows that we can construct at a cycle that includes $h'h, hi, ik,kk'$ and then follows paths forward towards $j$ from $h'$ and $k'$ until they intersect, which must be at least a six cycle and does not have any cords, which is a contradiction.\footnote{There cannot be $hk$ or $h'k'$ or those would produce an odd cycle, which contradicts the fact that modular networks only have even cycles.}
To see that this cycle is genuinely chordless, take the meeting point to be the median $t=\mathrm{med}(h',k',j)$. Then the arc $h'$--$t$--$k'$ is a single shortest path, hence has no chords, every vertex $z$ on the first arm satisfies $d(i,z)=2+d(h',z)$: the upper bound follows via $h'$, and the lower from $d(i,j)\le d(i,z)+d(z,j)$ and $d(h',j)=d(i,j)-2$. The analogous equality holds on the second arm. Hence every interior node of the arc lies at distance at least $3$ from $i$, so it cannot be adjacent to $i$ or to $h,k$, which are at distance at most $1$ from $i$. Together with the absent links $hk',kh'$ and, by bipartiteness, $hk,h'k'$, the cycle $i$--$h$--$h'$--$\cdots$--$t$--$\cdots$--$k'$--$k$--$i$ is induced and has length at least six.
Figure \ref{fig:sixcycle}.
So, if $M_i$ has just two nodes, then one of them is adjacent to all corridor nodes at distance $2$ from $i$.    

If there are three or more nodes in $M_i$ and the claim were to be false then, combinatorially, there must still exist (at least) two nodes $k,h$ in $M_i$  that have the property   that there are some further nodes on shortest paths to $j$,  $k',h'$ such that $k$ is connected to $k'$ and $h$ to $h'$ but the links $kh'$ and $hk'$ are both absent.  To see this, suppose the claim were false,
and consider a node $h$ in $M_i$ that has the most connections to nodes at distance 2 from $i$ on paths to $j$.  Given that the supposition is that the claim is false, then $h$ is not connected to at least one of the nodes at distance 2, call that $k'$.  Find, some node $k$ in $M_i$ that is connected to $k'$, which must exist given that $k'$ is on a shortest path from $i$ to $j$. Given the maximality of $h$, $k$ must not be connected to at least one $h'$ that $h$ is connected to that lies at distance 2 from $i$ on a path to $j$.  Then we repeat the argument above to reach a contradiction.  Thus, the claim is true.

Let $i'$ be the node identified in the claim. Then $i'$ is closer than $i$ to \emph{every} node of $S_j$, not only to $\mathcal B_j$. For a node on a shortest $i$--$j$ path this is immediate, since $i'$ is adjacent to all nodes at distance $2$ from $i$ on the corridor and hence lies on a shortest path to it. For a node in $\mathcal B_j$, behind $j$, it holds because $i'$ is one step closer to $j$ than $i$ is. For a node $k\in A_j$ off the corridor, the median $h$ of $\{i,j,k\}$ lies on the corridor at distance at least $2$ from $i$ (recorded above), so $i'$ is closer to $h$, hence $d(i',k)\le d(i',h)+d(h,k)=d(i,k)-1$. So $i'$ is closer than $i$ to every node of $S_j$, and hence $i'$ is a local hub witness for $j$.

In every case such a neighbor exists.

\emph{Step 3: open cubes.} Let $B$ be an open cube, with $i=000$. If $j$ differs from $i$ in one or two coordinates, a node of $B$ strictly prefers $j$ to $i$ only if it agrees with $j$ in each of those coordinates, so the neighbor $k$ of $i$ obtained by changing one of them satisfies $P(j,i)\subseteq P(k,i)$. Now let $j=111$. For each corner $s$, write $e_s$ for the number of voters outside $B$ that enter $B$ at $s$, and let $E=\sum_s e_s$. The eight voters in $B$ split evenly in each comparison of $000$ with a neighbor and with $111$. Writing $s_k$ for the $k$-th coordinate of $s$ and $|s|$ for its number of ones,
\begin{align*}
000\text{ is not defeated by its neighbors in }B&\iff \textstyle\sum_{s:\,s_k=1}e_s\le E/2\quad(k=1,2,3),\\
111\text{ defeats }000&\iff \textstyle\sum_{s:\,|s|\ge2}e_s>E/2.
\end{align*}
Suppose both hold. If $e_{000}=0$, every outside voter enters at a corner with at least one coordinate equal to one, and a strict majority of them at a corner with at least two. The three sums on the left then add up to more than $3E/2$, which is impossible. Thus $e_{000}>0$. If $e_{110}=0$, every outside voter who prefers $111$ enters at a corner whose third coordinate is one, so the third sum exceeds $E/2$, which is impossible. By symmetry, $e_{110},e_{101},e_{011}>0$. Then each of the corners $000$, $011$, $101$ and $110$ has a link leaving $B$, which contradicts openness.

\emph{Conclusion.} Let $j$ be any rival. By Step 1 we may take $j$ in a block $B$ containing $i$. If $B$ has no chordless cycle of six or more nodes, or if $B$ is a cube and $j$ is not the opposite corner of $i$, Steps 2 and 3 give a neighbor $k$ of $i$ with $P(j,i)\subseteq P(k,i)$. Since the network is bipartite, every voter's distance changes by exactly one between adjacent nodes, so $\sigma(k)-\sigma(i)=n-2|P(k,i)|$, and $\sigma(i)\le\sigma(k)$ gives $|P(j,i)|\le|P(k,i)|\le n/2$. If $B$ is an open cube and $j$ is the opposite corner, the same inequality shows that no neighbor defeats $i$, and Step 3 shows that $j$ does not defeat $i$ either. Hence $i$ is coup-stable. Since every network has a median, a unique coup-stable node must be a median. \hfill$\square$

\subsection*{Proof of Corollary~\ref{cor:tree-suff}}
Let $i\in\mathrm{Med}(g)$ on a tree. Deleting $i$ splits the remaining nodes into branches, one per neighbor $x_\ell\in N_i$; write $C_\ell$ for the branch containing $x_\ell$. If some $|C_\ell|>n/2$, then moving from $i$ to $x_\ell$ gets one step closer to every node of $C_\ell$, a strict majority, and at most one step farther from every other node, giving $\sigma(x_\ell)<\sigma(i)$, contradicting $i\in\mathrm{Med}(g)$. So every branch has $|C_\ell|\le n/2$. Fix a challenger $j\ne i$ not defeated by $i$, lying in some branch $C_\ell$ with base $x_\ell$. Since a tree has unique paths, every $h\in P(j,i)$ lies in $C_\ell$ (the path from $i$ to any node outside $C_\ell$ does not pass through $x_\ell$, so such a node cannot be closer to $j$ than to $i$), and every such $h$ has its unique path from $i$ starting with the edge to $x_\ell$, so $d(x_\ell,h)=d(i,h)-1<d(i,h)$. Hence $x_\ell$ is a local hub witness for $j$, and since $j$ was arbitrary, $i$ is a local hub, so $i$ is coup-stable by Theorem~\ref{thm:meta}. \hfill$\square$

\subsection*{Proof of Corollary~\ref{cor:split-hub}}
Write $K$ for the clique and $I$ for the independent set. Distances in a connected split network take only the values $1,2,3$: any two nodes of $K$ are adjacent; a node $u\in I$ and $k\in K$ are at distance $1$ if linked and $2$ otherwise, since $u$'s neighbors all lie in $K$ (independence) and $K$ is a clique; two nodes $u,v\in I$ are at distance $2$ if they share a neighbor in $K$ and $3$ otherwise, since any path between them passes through $K$.

If $g=K_n$, every node is a median and, for any challenger $j$, every third node is equidistant from $i$ and $j$ and abstains, so $P(j,i)=\{j\}$ and $j$ itself is a local hub witness. Otherwise, a direct count of the distance formula above shows a clique node's status is $\sigma(k)=(n-1)+(|I|-|N_I(k)|)$, where $N_I(k)$ is $k$'s independent neighbors, so status is minimized by maximizing $|N_I(k)|$ among clique nodes. Let $k^*\in K$ maximize $|N_I(\cdot)|$. For any $u\in I$, every node other than $u$ and its neighbors is at distance at least $2$, and $N(u)\subseteq K$, so
\[
\sigma(u)\;\ge\;|N(u)|+2\bigl(n-1-|N(u)|\bigr)\;=\;2(n-1)-|N(u)|\;\ge\;2(n-1)-|K|,
\]
whence $\sigma(u)-\sigma(k^*)\ge(n-1)-|K|-|I|+|N_I(k^*)|=|N_I(k^*)|-1\ge0$, the last step because connectivity forces some clique node to have an independent neighbor. If equality held, then $|N_I(k^*)|=1$ and $|N(u)|=|K|$, so $u$ is adjacent to every clique node; but then every clique node has $u$ among its independent neighbors, and maximality with $|N_I(k^*)|=1$ means $u$ is the only independent node with a clique neighbor, so $I=\{u\}$ and $g$ is complete, excluded. So $\sigma(u)>\sigma(k^*)$, and the median $i$ lies in $K$ and maximizes $|N_I(\cdot)|$ there.

Fix a challenger $j$. If $j\in I$: every clique node $k\ne i$ has $d(k,i)=1\le d(k,j)$, and every independent node $v\ne j$ has $d(v,i)\le2\le d(v,j)$, so $P(j,i)=\{j\}$, and if $j$ is adjacent to $i$ then $j$ is its own witness, while if $d(i,j)=2$ any clique neighbor of $j$ (which exists, since $N(j)\subseteq K$) is a neighbor of $i$ at distance $1$ from $j$, hence a witness. If $j\in K$: every other clique node is equidistant from $i$ and $j$ and abstains, and an independent node strictly prefers $j$ exactly when it is adjacent to $j$ but not to $i$; so $P(j,i)=\{j\}\cup(N_I(j)\setminus N_I(i))$, and $j$ itself, being adjacent to $i$ and to distance $1$ from every member of this set, is a local hub witness. In every case $i$ is a local hub, so $i$ is coup-stable by Theorem~\ref{thm:meta}. \hfill$\square$

\subsection*{Proof of Theorem~\ref{thm:partition}}

\emph{Coup-stability.} Fix any challenger $j$, and let $C_\ell$ be the group containing $j$. We claim $P(j,i)\subseteq C_\ell$. Let $k\in P(j,i)$, so $d(k,j)<d(k,i)$. Then $k\ne i$, since $d(i,j)>0=d(i,i)$ rules out $i\in P(j,i)$. Suppose $k$ lay in a different group $C_{\ell'}$, $\ell'\ne\ell$. Then $k$ and $j$ are in different groups, so every geodesic between them passes through $i$, giving $d(k,j)=d(k,i)+d(i,j)>d(k,i)$, which contradicts $k\in P(j,i)$. Hence $k\in C_\ell$, so $P(j,i)\subseteq C_\ell$ and $|P(j,i)|\le|C_\ell|\le n/2$. No challenger commands a strict majority, so $i$ is coup-stable.

\emph{$i$ is a network median.} Fix any $v\ne i$, say $v\in C_\ell$. For every node $k$ outside $C_\ell$, that is $k=i$ or $k$ in another group, every geodesic from $v$ to $k$ passes through $i$, so $d(v,k)=d(v,i)+d(i,k)$ and thus $d(v,k)-d(i,k)=d(v,i)$; there are $n-|C_\ell|$ such nodes. For each of the $|C_\ell|$ nodes $k\in C_\ell$, the triangle inequality gives $d(v,k)-d(i,k)\ge -d(v,i)$. Summing,
\[
\sigma(v)-\sigma(i)=\sum_{k}\bigl(d(v,k)-d(i,k)\bigr)\ \ge\ (n-|C_\ell|)\,d(v,i)-|C_\ell|\,d(v,i)=(n-2|C_\ell|)\,d(v,i)\ \ge\ 0,
\]
since $|C_\ell|\le n/2$. Hence $i$ minimizes $\sigma$ and is a network median. \hfill$\square$

\subsection*{Proof of Proposition~\ref{thm:tree-fragile}}
Write $t=d(i,k)\ge2$ and $e=\{k,j\}$; note $e\notin g$, since $k$ and $j$ lie in different branches at $i$. Since a shortest path in $g'=g+e$ uses $e$ at most once, for all $y,z$,
\[
d'(y,z) \;=\; \min\bigl(d(y,z),\ d(y,k)+1+d(j,z),\ d(y,j)+1+d(k,z)\bigr).
\]
We show every node of $B_j\cup T_k$ is strictly closer to $j$ than to $i$ in $g'=g+e$; since the two sets are disjoint (they lie in different branches at $i$), this gives $|P'(j,i)|\ge |B_j(i)|+|T_k(i)|>n/2$, and $j$ deposes $i$.

\emph{Nodes $y\in B_j$.} In $g$, $d(y,i)=d(y,j)+1$, $d(y,k)=d(y,j)+1+t$, and $d(k,i)=t$. Applying the displayed formula with $z=i$,
\[
d'(y,i)=\min\bigl(d(y,j)+1,\ [d(y,j)+1+t]+1+1,\ d(y,j)+1+t\bigr)=d(y,j)+1,
\]
since $t\ge2$ makes the third term at least $d(y,j)+3$. Meanwhile $d'(y,j)\le d(y,j)<d'(y,i)$, so $y$ strictly prefers $j$.

\emph{Nodes $y\in T_k$.} In $g$, $d(y,i)=d(y,k)+t$ and $d(y,j)=d(y,k)+t+1$ (the path to $j$ passes through $k$ and then $i$). Applying the formula with $z=i$,
\[
d'(y,i)=\min\bigl(d(y,k)+t,\ d(y,k)+2,\ [d(y,k)+t+1]+1+t\bigr)=d(y,k)+2,
\]
again using $t\ge2$. The new link gives $d'(y,j)\le d(y,k)+1<d'(y,i)$, so $y$ strictly prefers $j$ as well. 

It remains to show that $j$ is coup-stable. Fix a challenger
$x\notin\{i,j\}$ and let $C$ be the original branch at $i$
containing $x$. If $C=B_j$, every voter outside $C$ reaches $x$
through $j$, so cannot strictly prefer $x$ to $j$. If $C\ne B_j$,
voters in $B_j$ reach $x$ through $j$, while for remaining voters
$v$ outside $C$, any route to $x$ through $i$ has length at least
$d'(v,i)+1$, whereas $d'(v,j)\le d'(v,i)+1$. Hence
$P'(x,j)\subseteq C$. As $i$ is a tree median,
$|C|\le\lfloor n/2\rfloor$. Finally, $i$ cannot defeat $j$ because
$j$ already has a strict majority against $i$. Thus $j$ is
coup-stable. \hfill$\square$

\subsection*{Proof of Proposition~\ref{thm:split-robust}}
\emph{(a)} Only deletions occur here, so distances weakly increase: $d'(x,y)\ge d(x,y)$ for all $x,y$.

Every old supporter keeps supporting: a supporter $v\in P(j,i)$ has $d(v,j)=1$, either along a clique-independent link, or $d(v,j)=0$ when $v=j$, and every clique-independent link is intact, so $d'(v,j)=d(v,j)=1$ still, while $d'(v,i)\ge d(v,i)$; hence $v$ still strictly prefers $j$ to $i$ in $g'$.

Conversely, no new supporter appears. A clique node $k\ne i$ retains its link to $i$, since only links among clique members other than $i$ are deleted, so $d'(k,i)=1$, and $k$ can prefer no challenger. An independent node $v$ adjacent to $i$ retains that link, so $d'(v,i)=1$ likewise. An independent node $v$ not adjacent to $i$ has some clique neighbor $l$, with $\{v,l\}$ and $\{l,i\}$ both intact (the former a clique-independent link, the latter one of $i$'s own ties, neither touched), so $d'(v,i)=2$; for $v$ to newly prefer $j$ would require $d'(v,j)<2$, i.e.\ $d'(v,j)=1$, which needs an existing link $\{v,j\}$ (no new links are created by a perturbation restricted to deletions), putting $v$ in $P(j,i)$ already.

So $P'(j,i)=P(j,i)$ for every challenger $j$: no challenger gains or loses a supporter, and $i$'s coup-stability is unaffected. ($g'$ is automatically connected: every node lies within two intact steps of $i$.)

\emph{(b)} Let $g'$ be any perturbation of size $q$ that deletes none of $i$'s own ties to the core, and let $\Omega$ be the set of endpoints of the modified links, so $|\Omega|\le2q$. Take $v\notin \Omega$, $v\ne i,j$; we show $v\in P'(j,i)\Rightarrow v\in P(j,i)$.

If $v\in K\setminus\{i\}$: $\{v,i\}$ is untouched by hypothesis, so $d'(v,i)=1$, the minimum possible, so $v\notin P'(j,i)$ for any $j$.

If $v\in I$ and $v\in N_I(i)$: since $v\notin \Omega$, none of $v$'s links are modified, so $\{v,i\}$ survives and $d'(v,i)=1$; again $v\notin P'(j,i)$ for any $j$.

If $v\in I$ and $v\notin N_I(i)$: $v$ has a clique neighbor $l$ with $\{v,l\}$ surviving (since $v\notin \Omega$) and $\{l,i\}$ surviving (an own tie of $i$, untouched by hypothesis), so $d'(v,i)\le2$. For $v\in P'(j,i)$, we need $d'(v,j)\le1$, i.e., $v$ adjacent to $j$ in $g'$; since $v\notin \Omega$, this holds in $g'$ exactly when $\{v,j\}\in g$ already, in which case $d(v,j)=1<2=d(v,i)$ and $v\in P(j,i)$ already.

So $P'(j,i)\setminus P(j,i)\subseteq \Omega$ for every challenger $j$.
Moreover, each newly recruited supporter can be associated with a
distinct modified link. Every such supporter lies in the original
periphery. If its link to $i$ was deleted, associate it with that
deletion. If it retains an original core neighbor but becomes closer
to $j$, associate it with a newly added link to $j$. Otherwise,
associate it with a deleted link to one of its original core
neighbors. Each assigned link has the newly recruited peripheral
node as an endpoint, and no link is assigned twice: a deleted link joins a periphery node to a core node, so it has only one periphery endpoint, and an added link $\{v,j\}$ has the challenger $j$, who is not newly recruited, as its other endpoint. Consequently,
\[
|P'(j,i)\setminus P(j,i)|\le q,
\qquad |P'(j,i)|\le |P(j,i)|+q.
\]
Since
\[
|P(j,i)|\le\left\lfloor\frac n2\right\rfloor+1-\mu(i),
\]
we obtain
\[
|P'(j,i)|\le\left\lfloor\frac n2\right\rfloor+1-\mu(i)+q.
\]
If $q<\mu(i)$, no challenger obtains a strict majority,
so $i$ remains coup-stable.
\hfill$\square$

\subsection*{Proof of Proposition~\ref{prop:balance}}
For $k\in T_i\setminus T_{c_\ell}$ and $j\in T_{c_\ell}$, the unique path from $k$ to $j$ in the tree passes through $i$, so $d(k,j)=d(k,i)+d(i,j)>d(k,i)$, and $k$ does not support $j$ over $i$; hence $j$'s support lies inside $T_{c_\ell}$. For $k\in T_{c_\ell}$, the unique path to $i$ passes through $c_\ell$, so $d(k,i)=d(k,c_\ell)+1>d(k,c_\ell)$, and every such $k$ supports $c_\ell$ over $i$; hence $c_\ell$'s support is exactly $T_{c_\ell}$. Any deeper challenger $j\in T_{c_\ell}\setminus\{c_\ell\}$ has support contained in $T_{c_\ell}$ by the first part (applied within the subtree), hence of size at most $|T_{c_\ell}|$, so no challenger anywhere in $T_i\setminus\{i\}$ exceeds the support commanded by the child of the largest subtree.

Consequently, the largest possible challenge to $i$ within $T_i$ has size $\max_c|T_c|$ over children $c$ of $i$, attained by the child itself. This exceeds $|T_i|/2$ if and only if some child's subtree does, giving the stated equivalence node by node, and hence for the whole hierarchy simultaneously. \hfill$\square$

\subsection*{Proof of Corollary~\ref{prop:centroid}}
In the tree $T_k$, with voters and distances restricted to $T_k$, node $k$ is sub-coup-stable exactly when no challenger in $T_k\setminus\{k\}$ commands more than $|T_k|/2$ supporters, that is, exactly when $k$ is coup-stable in $T_k$. By Corollary~\ref{thm:tree} this holds if and only if $k$ is a network median of $T_k$. \hfill$\square$

\subsection*{Proof of Corollary~\ref{thm:tree}}

 \emph{Sufficiency, $\mathrm{Med}(g)\subseteq\mathrm{CS}(g)$.} On a tree, any network median $i$ satisfies the hypothesis of Theorem~\ref{thm:partition}. Deleting $i$ splits the tree into components, one per neighbor $x_\ell$ of $i$; let $C_\ell$ be the component containing $x_\ell$, that is $x_\ell$ together with the nodes closer to $x_\ell$ than to $i$. Because a tree has unique paths, any two nodes in different components have their geodesic through $i$. Each $|C_\ell|\le n/2$: if some $|C_\ell|>n/2$, then moving from $i$ to $x_\ell$ would come one step closer to a strict majority (the nodes of $C_\ell$) and one step farther from the rest, so $\sigma(x_\ell)<\sigma(i)$, contradicting that $i$ is a median. So the partition hypothesis holds and Theorem~\ref{thm:partition} gives that $i$ is coup-stable.

\emph{Necessity, $\mathrm{CS}(g)\subseteq\mathrm{Med}(g)$.} The same branch decomposition gives necessity. Suppose $i$ is coup-stable on a tree but not a network median. Deleting $i$ splits the tree into branches $C_1,\dots,C_m$, one per neighbor $x_\ell$, and $\sigma(x_\ell)-\sigma(i)=n-2|C_\ell|$ as above. Since $i$ is not a median, some branch has $|C_\ell|>n/2$: were every branch at most $n/2$, the partition hypothesis of Theorem~\ref{thm:partition} would already make $i$ a median, contrary to assumption. On a tree the nodes strictly closer to $x_\ell$ than to $i$ are exactly that branch, so $P(x_\ell,i)=C_\ell$ and $|P(x_\ell,i)|>n/2$: the base node $x_\ell$ commands a strict majority and deposes $i$, contradicting coup-stability. Hence every coup-stable node is a median, and with the inclusion above, $\mathrm{CS}(g)=\mathrm{Med}(g)$.

The cardinality claims follow from the classical Jordan--Ore theorem \citep{jordan1869,ore1962}, which establishes that the median of a tree is either a single node or two adjacent nodes (the latter only if $n$ is even). \hfill$\square$

\subsection*{Proof of Proposition~\ref{prop:nested-split}}

The inclusion $\supseteq$ is Proposition~\ref{prop:n2}. For $\subseteq$, suppose $|N_i|<n/2$ and let $u$ be a dominating node; a connected nested split network always has one. Since $u$ is adjacent to everyone, $d(k,u)=1$ for $k\ne u,i$, so $P(u,i)=\{u\}\cup(N\setminus N[i])$, of size $n-|N_i|>n/2$, and $u$ defeats $i$. \hfill$\square$

\subsection*{Proof of Proposition~\ref{prop:split-CS}}
For a clique node $i$ and clique challenger $j$, write $s=|N_I(j)\setminus N_I(i)|$; the proof of Corollary~\ref{cor:split-hub} above computed $P(j,i)=\{j\}\cup(N_I(j)\setminus N_I(i))$, so $|P(j,i)|=1+s$, and $i$ is defeated by $j$ exactly when $1+s>n/2$, i.e.\ $s\ge\lfloor n/2\rfloor$. This gives the clique-node characterization directly: $i$ is coup-stable iff no clique rival $j$ attains $s\ge\lfloor n/2\rfloor$, i.e.\ iff $\max_j|N_I(j)\setminus N_I(i)|\le\lfloor n/2\rfloor-1$. Independent challengers against a clique incumbent were shown in Corollary~\ref{cor:split-hub}'s proof to always have $|P(j,i)|=1$, so they never bind, regardless of $i$.

For an independent incumbent $i$ and clique challenger $j\in K$, the coalition is
\[
P(j,i) \;=\; \bigl(K\setminus N[i]\bigr)\cup\{j\}\cup\bigl(N_I(j)\setminus\{i\}\bigr)\cup\bigl(F(i)\setminus N_I(j)\bigr),
\]
since nodes of $K\setminus N[i]$ are at distance $1$ from $j$ and $2$ from $i$; independent neighbors of $j$ other than $i$ are at distance $1$ from $j$ and at least $2$ from $i$; and a node of $F(i)$ not already an independent neighbor of $j$ is at distance $2$ from $j$ and $3$ from $i$. Counting by cases on whether $j\in N_i$ --- the challenger's own vote and the exclusion of $i$ exactly offset --- gives
\[
\bigl|P(j,i)\bigr| \;=\; \bigl|K\setminus N_i\bigr| \;+\; \bigl|N_I(j)\cup F(i)\bigr|.
\]
An independent node $i$ is defeated by some clique rival exactly when this exceeds $n/2$, giving the stated threshold.

For an independent challenger $j\in I$ against independent incumbent $u$: fix any clique neighbor $k$ of $j$, and take $x\in P(j,u)$. If $x=j$: $d(j,k)=1<2\le d(j,u)$. If $x\in K$: preferring $j$ forces $x\in N(j)\setminus N(u)$, so $d(x,k)\le1<2=d(x,u)$. If $x\in I$: preferring $j$ forces $d(x,u)=3$, while $d(x,k)\le2$. In every case $x\in P(k,u)$, so $P(j,u)\subseteq P(k,u)$ and $j$'s coalition is contained in $k$'s, never binding beyond what $k$ already tests. Hence only clique challengers bind against an independent incumbent, as claimed. \hfill$\square$

\newpage

{\center{\bf  Online Appendix for the paper ``Stable Leadership and Coups in Political Networks''  

by Jackson, Safi, and Sonin }}

This appendix follows the order of the paper. It first extends Proposition~\ref{fact:cubefree} to median networks with cubes, with its proof and an example. It then gives further examples for Section~\ref{sec:main}: a modular network with no coup-stable node, and three networks with non-median coup-stable nodes. Next come the proofs of results in Section~\ref{sec:robust} that are not shown in the Appendix, followed by further results on iterated coup stability on hierarchies. It closes with several extensions of the model: alternative definitions of coup stability, a resource-based foundation for distance-based preferences, and discretionary allocation, in which majority coalitions can freely reallocate a budget.

\subsection*{Median Networks and Class Defense}

We now extend Proposition \ref{fact:cubefree} to show that the cube-free requirement can be weakened. What is critical is not the total absence of cube-like subnetworks, as in Proposition \ref{fact:cubefree}, but the way they are embedded in the network. 
We capture that as follows.

In a median network $g$, two edges $ij\in g$ $hk\in g$ are \emph{$\Theta$-related} if $d(i,h)+d(j,k)\neq d(i,k)+d(j,h)$ \citep{djokovic1973,winkler1984}. This relation captures the idea that two edges are ``parallel'' to each other in graph-theoretic sense. In median networks, this relationship is transitive and partitions the edges of $g$ into \emph{$\Theta$-classes}. Removing the edges of a single class $F$ always disconnects $g$ into exactly two connected pieces, the ``two \emph{sides} of $F$'', and the distance between any two nodes equals the number of classes separating them. 

In a median network, a node $i$ is \emph{class-defended} if $i$ lies on a side of size at least $n/2$ of every one of $g$'s $\Theta$-classes. By the majority rule for medians of median networks, the class-defended nodes are exactly the medians \citep{bandeltbarthelemy1984,beneteau2022}. 

A class-defended node $i$ is \emph{cube-shielded} if, for every challenger $j$ whose interval $I(i,j)$ contains an induced copy of $Q_3$, $i$ lies on a side of size at least $3n/4$ of every $\Theta$-class separating $i$ and $j$.


\begin{figure}[H]
\centering
\begin{tikzpicture}[
  node/.style={circle,draw=blue!60,fill=blue!5,thick,minimum size=5mm,inner sep=0pt,font=\footnotesize},
  small/.style={circle,draw=blue!60,fill=blue!5,thick,minimum size=3.2mm,inner sep=0pt},
  edge/.style={thick}]
  \node[small] (i)  at (0,0)   {};
  \node[small] (a1) at (1.3,0.5) {};
  \node[small] (a2) at (1.3,-0.5){};
  \node[small] (b1) at (2.6,0.5) {};
  \node[node] (b2) at (2.6,-0.5){$i$};
  \node[small] (c)  at (3.9,0)  {};
  \node[small] (j)  at (5.2,0)  {};
  \draw[green,edge] (b1)--(c);
  \draw[edge] (c)--(j);
  \draw[green,edge] (i)--(a2);
  \draw[red,edge] (b2)--(c);
  \draw[green,edge] (a1)--(b2);
  \draw[yellow,edge] (i)--(a1);
  \draw[red,edge] (a1)--(b1);
  \draw[yellow,edge] (a2)--(b2);
  \node[small] (bj1) at (6.4,0.7){}; \node[small] (bj2) at (6.4,-0.7){};
  \node[small] (bj3) at (7.5,0.2){}; \node[small] (bj4) at (7.5,-1.0){};
  \draw[edge] (j)--(bj1); \draw[edge] (j)--(bj2)--(bj3); \draw[edge] (bj2)--(bj4);
  \draw[edge] (bj1)--(bj3);
  \node[small] (aj1) at (4.6,1.5){}; \node[small] (aj2) at (5.6,2.0){}; \node[small] (aj3) at (3.7,2.1){};
  \draw[edge] (c)--(aj1)--(aj2); \draw[edge] (aj1)--(aj3);
  \node[small] (bi1) at (-1.3,0.6){}; \node[small] (bi2) at (-1.3,-0.6){};
  \node[small] (bi3) at (-2.4,0){};
  \draw[edge] (i)--(bi1); \draw[edge] (i)--(bi2)--(bi3);
  \draw[edge] (bi1)--(bi3);
  \node[small] (ai1) at (-0.8,-1.8){}; \node[small] (ai2) at (0.2,-2.3){}; \node[small] (ai3) at (-1.8,-1.6){};
  \draw[edge] (a2)--(ai1)--(ai2); \draw[edge] (ai1)--(ai3);
  \node[small] (I1) at (2.6,-1.9){}; \node[small] (I2) at (3.5,-2.3){};
  \draw[edge] (b2)--(I1)--(I2);
\end{tikzpicture}
\caption{A median network with three of its key $\Theta$-classes of edges noted in color.  Node $i$ is the unique class-defended node and is the unique median.}
\label{fig:mediantheta}
\end{figure}
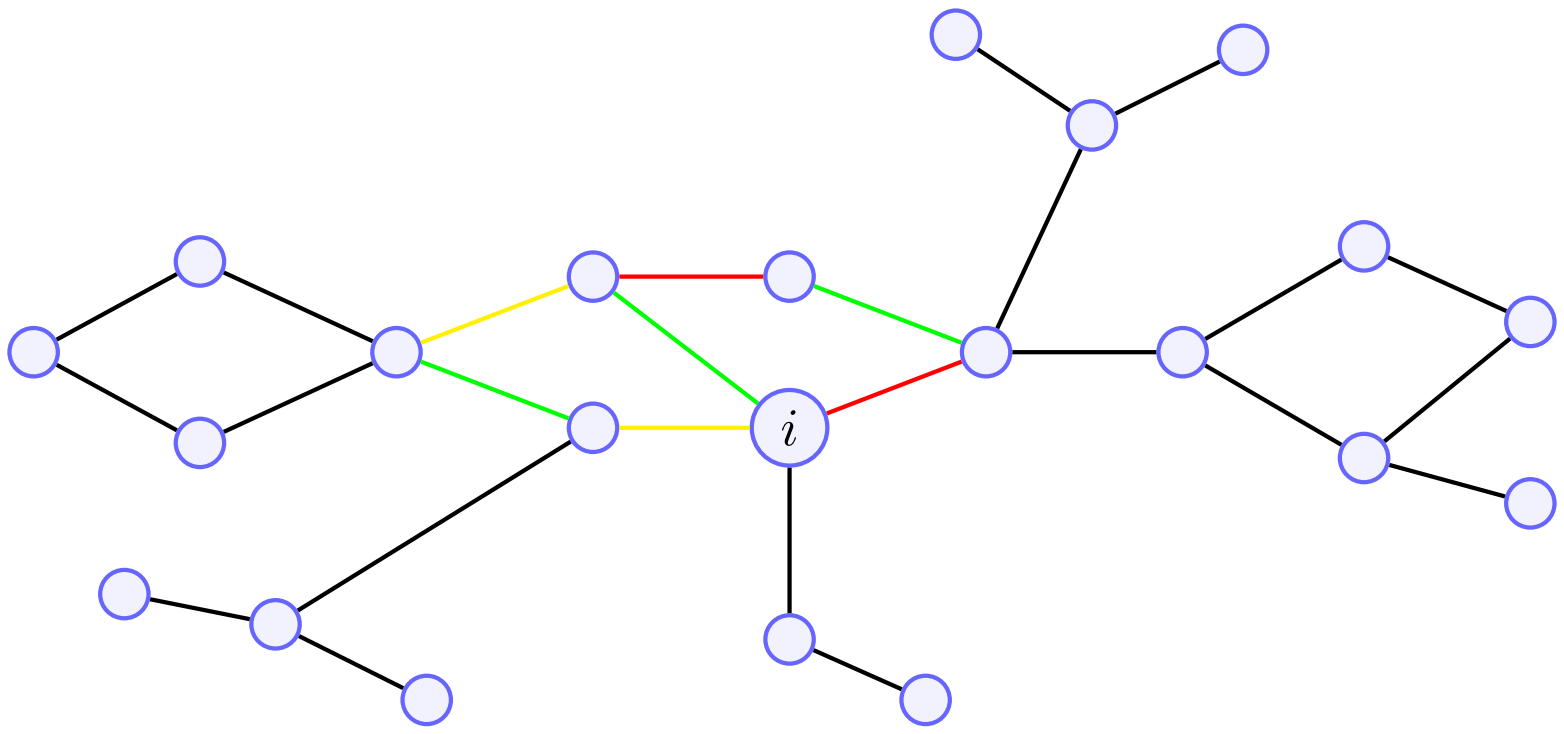

We now provide a result that extended and nests Proposition \ref{fact:cubefree}.

\begin{proposition}
\label{thm:genmeta}
In a median network, a node $i$ is class-defended if and only if it is a median. Every median node that is cube-shielded is coup-stable.
\end{proposition}

Proposition~\ref{thm:genmeta} allows cubes, at the price of a stronger majority requirement. Having the support of the larger side of every $\Theta$-class is what makes $i$ a median. The main issue to tackle in the proof comes from a challenger $j$ whose interval from $i$ contains a cube, such as the corner of a cube opposite $i$. Such a challenger draws support from several directions at once, so no single neighbor of $i$ is closer than $i$ to all of its supporters. Cube-shielding compensates by limiting how many members can sit on $j$'s side of each separating class; a simple count then shows that $j$'s supporters cannot form a majority.\footnote{The three-quarters threshold is a sufficient condition that works uniformly for challengers at any distance; for a challenger at distance three, such as the opposite corner of a cube, two-thirds suffices. It parallels the rule of three-fourths of \citet{wagner1983} for majority voting over several yes-no questions; see also \citet[Theorem~14]{baharav2025}.} Against every other challenger, some neighbor of the median is closer than the median to all of that challenger's supporters, so the median is not defeated.

\subsection*{Proof of Proposition~\ref{thm:genmeta}}

Recall that a median network is a partial cube: its edges partition into $\Theta$-classes, each splitting $g$ into two convex halfspaces, and $d(u,v)$ equals the number of classes separating $u,v$. Consequently each node is determined by its vector of sides, one per class, and $I(u,v)$ consists of the nodes agreeing with $u$ and $v$ on every class not separating them. Three facts about this structure are used repeatedly below.
\begin{enumerate}[label=(\alph*)]
\item \emph{Medians go with majorities.} For any class $F$, the median $\mathrm{med}(x,y,z)$ lies on the $F$-side containing at least two of $x,y,z$: that halfspace is convex, contains two of the points, hence their interval, and the median lies in all three intervals. So in side-vector coordinates, $\mathrm{med}(x,y,z)$ is the classwise majority of $x,y,z$.
\item \emph{Distinct classes cut differently.} If classes $L\ne F$ induced the same bipartition, take an edge $uv\in L$; its endpoints are separated by $L$, hence by $F$; but $d(u,v)=1$ means exactly one class separates $u,v$, and that class contains the edge, so $F=L$.
\item \emph{Nearest points of convex sets are gates.} If $C$ is convex, $\gamma\in C$ nearest to $x$, and $c\in C$, then $\mathrm{med}(x,\gamma,c)\in I(\gamma,c)\subseteq C$ and $\mathrm{med}(x,\gamma,c)\in I(x,\gamma)$, so minimality forces $\mathrm{med}(x,\gamma,c)=\gamma$, i.e.\ $\gamma\in I(x,c)$.
\end{enumerate}

Say two classes \emph{cross} if all four intersections of their halfspaces are nonempty.

In what follows, we will make repeated use of the following two lemmas.

\begin{lemma}[Crossing triples span cubes]
\label{lem:crossQ3}
Let $F_1,F_2,F_3$ be pairwise crossing $\Theta$-classes of a median network. Label the sides of each $F_t$ by $0$ and $1$, and for $\varepsilon\in\{0,1\}^3$ let $W_\varepsilon$ be the set of nodes on side $\varepsilon_t$ of $F_t$ for $t=1,2,3$. Then there exist $a\in W_{000}$ and $b\in W_{111}$ separated by no class other than $F_1,F_2,F_3$, and for any such $a,b$ the interval $I(a,b)$ has exactly one node in each $W_\varepsilon$ and induces a convex $Q_3$ whose edges lie in $F_1\cup F_2\cup F_3$.
\end{lemma}

\begin{proof}
Call each $W_\varepsilon$ an \emph{orthant}. Every orthant is nonempty: given $\varepsilon$, pairwise crossing supplies $p$ on the $\varepsilon$-sides of $F_1,F_2$, $q$ on those of $F_1,F_3$, and $r$ on those of $F_2,F_3$, and by fact (a) the median $\mathrm{med}(p,q,r)$ is on the $\varepsilon_i$-side of each $F_i$, since two of the three points are.

Choose $(a,b)\in W_{000}\times W_{111}$ at minimum distance. The three classes separate $a$ from $b$. We claim nothing else does. Suppose a class $L\notin\{F_1,F_2,F_3\}$ separates $a,b$, with $a$ on side $0$ of $L$.

Take any antipodal pair of orthants $W_\varepsilon,W_{\bar\varepsilon}$ and any $x\in W_\varepsilon$, $y\in W_{\bar\varepsilon}$. Let $a'=\mathrm{med}(a,x,y)$ and $b'=\mathrm{med}(b,x,y)$. For each $F_i$ the sides of $(a,x,y)$ are $(0,\varepsilon_i,1-\varepsilon_i)$, whose majority is $0$, so $a'\in W_{000}$; likewise $b'\in W_{111}$. In coordinates, on any class where $x,y$ agree both medians take that common side, and on any class where $x,y$ differ the medians take the sides of $a$ and $b$ respectively; hence the classes separating $a',b'$ are exactly those separating $a,b$ on which $x,y$ also differ. Minimality of $(a,b)$ then forces every class separating $a,b$ to separate $x,y$; in particular $L$ does. Since $x,y$ ranged over the orthants freely, $L$ is constant on each orthant and takes opposite values on antipodal orthants: writing $f(\varepsilon)$ for the $L$-side of $W_\varepsilon$, we get $f(000)=0$, $f(111)=1$, and $f(\bar\varepsilon)=1-f(\varepsilon)$.

Moreover $f$ commutes with the classwise majority: for representatives $x_\varepsilon,x_\delta,x_\gamma$ of three orthants, $\mathrm{med}(x_\varepsilon,x_\delta,x_\gamma)$ lies in $W_{\mathrm{maj}(\varepsilon,\delta,\gamma)}$ and on the majority $L$-side, so $f(\mathrm{maj}(\varepsilon,\delta,\gamma))=\mathrm{maj}(f(\varepsilon),f(\delta),f(\gamma))$. These constraints force $f$ to be a coordinate. Indeed, antipodality determines $f$ from the values $t=(f(110),f(101),f(011))$; majority applied to $(110,101,011)$ gives $\mathrm{maj}(t)=f(111)=1$, so $t$ has at least two ones, and applying majority to $(110,101,000)$ etc.\ gives $f(100)=f(110)\wedge f(101)$, $f(010)=f(110)\wedge f(011)$, $f(001)=f(101)\wedge f(011)$. If $t=(1,1,0)$ these values are $1,0,0$ and $f$ is the first coordinate; the cases $(1,0,1)$ and $(0,1,1)$ give the second and third coordinates; $t=(1,1,1)$ is impossible, since then $f(100)=1$ contradicts $f(100)=1-f(011)=0$. So $f(\varepsilon)=\varepsilon_i$ for some $i$. But every node lies in the orthant of its own sides, so the $L$-side of every node equals its $F_i$-side: $L$ and $F_i$ induce the same bipartition, contradicting fact (b).

Hence exactly $F_1,F_2,F_3$ separate $a$ from $b$ and $d(a,b)=3$, which gives the existence claim. Now let $a\in W_{000}$ and $b\in W_{111}$ be any pair separated by no class other than $F_1,F_2,F_3$. For each $\varepsilon$, the median $\mathrm{med}(a,b,w)$ with $w\in W_\varepsilon$ has classwise sides $\mathrm{maj}(0,1,\cdot)=\varepsilon_i$ on the $F_i$ and the common side of $a,b$ elsewhere, so it lies in $W_\varepsilon\cap I(a,b)$. A node of $I(a,b)$ differs from $a$ only on a subset of $\{F_1,F_2,F_3\}$, so it is determined by its sign pattern; all eight patterns occur; and distances inside $I(a,b)$ equal the number of differing signs. So $I(a,b)$ induces a $Q_3$, and each of its edges lies in the one class among $F_1,F_2,F_3$ separating its endpoints. It is convex: for $u,v\in I(a,b)$, any $z\in I(u,v)$ agrees with $u,v$, hence with $a,b$, outside the three classes, so $z\in I(a,b)$.
\end{proof}

\begin{lemma}[Gate criterion]
\label{lem:gate-criterion}
Let $i$ be a node and $j$ a challenger in a median network, and write $S=P(j,i)$. A neighbor of $i$ closer than $i$ to every $h\in S$ exists if and only if some $\Theta$-class separates $i$ from all of $S$.
\end{lemma}

\begin{proof}
If such a neighbor $k$ exists, let $F$ be the class of the edge $ik$. For $h\in S$, $d(k,h)=d(i,h)-1$ puts $h$ on $k$'s side of $F$, so $F$ separates $i$ from $S$.

Conversely, suppose a class $F$ separates $i$ from $S$, and let $H$ be the side of $F$ not containing $i$; $H$ is convex and contains $S$. Let $\gamma\in H$ be a node of $H$ nearest to $i$, and let $k$ be the neighbor of $i$ on a shortest $i$--$\gamma$ path. For $h\in S$, fact (c) gives $d(i,h)=d(i,\gamma)+d(\gamma,h)$, so $d(k,h)\le d(k,\gamma)+d(\gamma,h)=d(i,h)-1$.
\end{proof}

\medskip
\noindent\textbf{Part 1: network medians are exactly the class-defended nodes.} Recall that a median network is a partial cube: its edges partition into classes $F_1,\dots,F_r$ under the Djokovi\'c-Winkler relation, and removing the edges of a single class $F_s$ disconnects $g$ into exactly two connected components, the halfspaces $H_s$ and $H_s^c$, with $H_s\cup H_s^c=N$. For any two nodes $u,v$, $d(u,v)$ equals the number of classes separating $u$ and $v$ (a standard partial-cube fact). Distinct classes never induce the same bipartition of $N$, so two majority halfspaces, of size at least $n/2$, from different classes can never be exact complements of one another.

Fix a node $v$. Summing over classes,
\[
\sigma(v)=\sum_{s=1}^r \bigl|\text{halfspace of }F_s\text{ not containing }v\bigr|.
\]
Each term is minimized by placing $v$ on the larger side of $F_s$, so a status-minimizing node, that is, a network median, is exactly a node lying on a weakly-majority side, of size at least $n/2$, of every class $F_s$ --- that is, exactly a class-defended node, giving the ``if and only if'' half of the theorem.

Such a node exists. For each class choose a side of size at least $n/2$ (either one if the class splits the nodes evenly); these halfspaces are convex, since halfspaces of a partial cube are always convex, and any two of them, from distinct classes, intersect: were they disjoint, their sizes, each at least $n/2$, would force both to equal exactly $n/2$ and to partition $N$, making them complements of one another, which we ruled out above. Pairwise-intersecting convex sets in a median network satisfy the Helly property (see the references in Bandelt and Barth\'elemy, 1984, p.~134), giving a common node $m^*$ that lies in all of the chosen halfspaces at once, and is therefore class-defended, hence a network median, by the previous paragraph.

Taken together, the last two paragraphs give the equivalence: the termwise minimization shows $\sigma(v)\ge\sum_s(n-\lambda_s)$ for every node $v$, where $\lambda_s$ is the size of a largest side of $F_s$, with equality exactly for the class-defended nodes, and the existence of $m^*$ shows that the bound is attained. Hence the minimizers of $\sigma$ are exactly the class-defended nodes.

\medskip
\noindent\textbf{Part 2: every cube-shielded node is coup-stable.} Let $i$ be cube-shielded. Then $i$ is class-defended, hence a network median by Part~1. Fix a challenger $j\ne i$ and write $S=P(j,i)$, which is nonempty since $j\in S$. Let $D$ be the set of classes separating $i$ and $j$, so that $m:=|D|=d(i,j)\ge1$, and for each class $F$ let $A_F$ denote the side of $F$ not containing $i$. Since $d(u,v)$ counts the classes separating $u$ and $v$, and classes outside $D$ contribute equally to $d(h,i)$ and $d(h,j)$, every node $h$ satisfies
\begin{equation}
\label{eq:vote}
d(h,i)-d(h,j)=\bigl|\{F\in D:h\in A_F\}\bigr|-\bigl|\{F\in D:h\notin A_F\}\bigr|,
\end{equation}
so $h\in S$ if and only if $h\in A_F$ for more than $m/2$ of the classes $F\in D$. We show $|S|\le n/2$, distinguishing whether some neighbor $k$ of $i$ satisfies $d(k,h)<d(i,h)$ for every $h\in S$ (a \emph{neighbor witness}).

\emph{Step 1: without a witness, three classes of $D$ pairwise cross.} Suppose no neighbor witness exists. By Lemma~\ref{lem:gate-criterion}, no class separates $i$ from every node of $S$. For $h\in S$ let $U_h=\{F\in D:h\notin A_F\}$ be the set of classes of $D$ on which $h$ lies on $i$'s side; by \eqref{eq:vote}, $|U_h|<m/2$. Since every class of $D$ has a node of $S$ on $i$'s side, the sets $U_h$, $h\in S$, cover $D$. Take a minimal subfamily covering $D$. Two members cover fewer than $m$ classes, so it has at least three members, and by minimality each member contains a class lying in no other member. Pick three members $U_{s_1},U_{s_2},U_{s_3}$ and, for each, such a private class $F_a\in U_{s_a}$. Then $s_a$ lies on $i$'s side of $F_a$ and in $A_{F_b}$ for $b\ne a$. For $a\ne b$, the four side patterns of $(F_a,F_b)$ are realized by $i$, $j$, $s_a$ and $s_b$, so $F_1,F_2,F_3$ pairwise cross. In particular $m\ge3$.

\emph{Step 2: the interval $I(i,j)$ contains a cube.} Label the sides of each $F_t$ by $0$ and $1$ and define the orthants $W_\varepsilon$ as in Lemma~\ref{lem:crossQ3}, which supplies $a\in W_{000}$ and $b\in W_{111}$ separated by no class other than $F_1,F_2,F_3$. Put $a'=\mathrm{med}(i,j,a)$ and $b'=\mathrm{med}(i,j,b)$, both in $I(i,j)$. A median lies on the side of every class that contains at least two of its three arguments. On a class of $D$ the nodes $i$ and $j$ lie on different sides, so $a'$ takes the side of $a$ and $b'$ the side of $b$; on a class outside $D$ both take the common side of $i$ and $j$. Hence $a'$ and $b'$ are separated exactly by $F_1,F_2,F_3$, with $a'\in W_{000}$ and $b'\in W_{111}$. By Lemma~\ref{lem:crossQ3}, $I(a',b')$ induces a convex $Q_3$. Finally $I(a',b')\subseteq I(i,j)$, because intervals are convex: a node of $I(a',b')$ agrees with $a'$ and $b'$ on every class not separating them, hence with $i$ and $j$ on every class outside $D$.

\emph{Step 3: the count.} Since $I(i,j)$ contains a cube and $i$ is cube-shielded, $i$ lies on a side of size at least $3n/4$ of every class in $D$, so $|A_F|\le n/4$ for every $F\in D$. By \eqref{eq:vote}, each node of $S$ lies in $A_F$ for at least $\lfloor m/2\rfloor+1$ classes $F\in D$. Counting the pairs $(h,F)$ with $h\in S$, $F\in D$ and $h\in A_F$ in two ways,
\[
|S|\,\bigl(\lfloor m/2\rfloor+1\bigr)\ \le\ \sum_{F\in D}|A_F|\ \le\ \frac{mn}{4},
\qquad\text{so}\qquad
|S|\ \le\ \frac{m}{4(\lfloor m/2\rfloor+1)}\,n\ <\ \frac n2 ,
\]
because $m\le2\lfloor m/2\rfloor+1<2(\lfloor m/2\rfloor+1)$.

\emph{Step 4: with a witness.} Suppose a neighbor witness $k$ exists. Since $k$ and $i$ are adjacent, $d(k,h)\le d(i,h)-1$ for $h\in S$ and $d(k,h)\le d(i,h)+1$ for every other node $h$. Summing, $\sigma(k)-\sigma(i)\le -|S|+(n-|S|)=n-2|S|$, and $\sigma(i)\le\sigma(k)$ because $i$ is a network median, so $|S|\le n/2$.

\emph{Conclusion.} If no neighbor witness exists, Steps~1 and~2 show that $I(i,j)$ contains a cube, and Step~3 gives $|S|<n/2$; otherwise Step~4 gives $|S|\le n/2$. Either way $j$ does not defeat $i$. Since $j$ was arbitrary, $i$ is coup-stable. \hfill$\square$

\emph{Remark: a cube-shielded median is a local hub.} By Steps~1 and~2 of the proof of Proposition~\ref{thm:genmeta} above, a challenger $j$ without a neighbor witness has a cube in $I(i,j)$, and such a challenger is defeated by $i$. Indeed, let $T$ be the set of nodes that do not strictly prefer $i$ to $j$. By \eqref{eq:vote}, every node of $T$ lies in $A_F$ for at least $m/2$ classes $F\in D$, and $j\in T$ lies in $A_F$ for all $m$ of them, so $(|T|-1)\,m/2+m\le\sum_{F\in D}|A_F|\le mn/4$. Hence $|T|\le n/2-1$ and $|P(i,j)|=n-|T|\ge n/2+1$. So every challenger that $i$ does not defeat has a neighbor witness, and $i$ satisfies the local hub condition of Section~\ref{sec:localhubs}.

\begin{figure}[t!]
\centering
\begin{tikzpicture}[scale=0.85,
    node/.style={circle, draw=blue!60, fill=blue!5, thick, minimum size=6.5mm, inner sep=0pt, font=\scriptsize},
    small/.style={circle, draw=blue!60, fill=blue!5, thick, minimum size=2.4mm, inner sep=0pt},
    edge/.style={thick}
]
\node[node] (000) at (0,0)   {$000$};
\node[node] (100) at (4,0)   {$100$};
\node[node] (110) at (4,4)   {$110$};
\node[node] (010) at (0,4)   {$010$};
\node[node] (001) at (1.1,1.1) {$001$};
\node[node] (101) at (2.9,1.1) {$101$};
\node[node] (111) at (2.9,2.9) {$111$};
\node[node] (011) at (1.1,2.9) {$011$};
\draw[edge] (000)--(100)--(110)--(010)--(000);
\draw[edge] (001)--(101)--(111)--(011)--(001);
\draw[edge] (000)--(001) (100)--(101) (110)--(111) (010)--(011);
\node[small] (p1) at (-0.8,0) {};
\node[small] (p2) at (-1.4,0) {};
\node[small] (p3) at (-2.0,0) {};
\node[small] (p10) at (-3.4,0) {};
\draw[edge] (000)--(p1)--(p2)--(p3)--(-2.35,0);
\draw[edge,dotted] (-2.4,0)--(-3.0,0);
\draw[edge] (-3.05,0)--(p10);
\draw[decorate,decoration={brace,amplitude=5pt,mirror}] (-3.55,-0.3)--(-0.65,-0.3) node[midway,below=6pt,font=\scriptsize] {path of 10 nodes};
\draw[edge] (100)--(4.75,-0.55) node[small]{} (100)--(4.75,0.45) node[small]{};
\draw[edge] (010)--(-0.55,4.75) node[small]{} (010)--(0.45,4.75) node[small]{};
\draw[edge] (001)--(1.5,0.4) node[small]{} (001)--(2.05,0.5) node[small]{};
\end{tikzpicture}
\caption{The $24$-node median network of the example: the cube $Q_3$ on the nodes $000,\dots,111$, a path of ten nodes attached to $000$, and two pendant nodes attached to each of $100$, $010$ and $001$. Node $000$ is the unique median and is cube-shielded; it defeats the antipode $111$ by $20$ votes to $4$.}
\label{fig:cube24}
\end{figure}
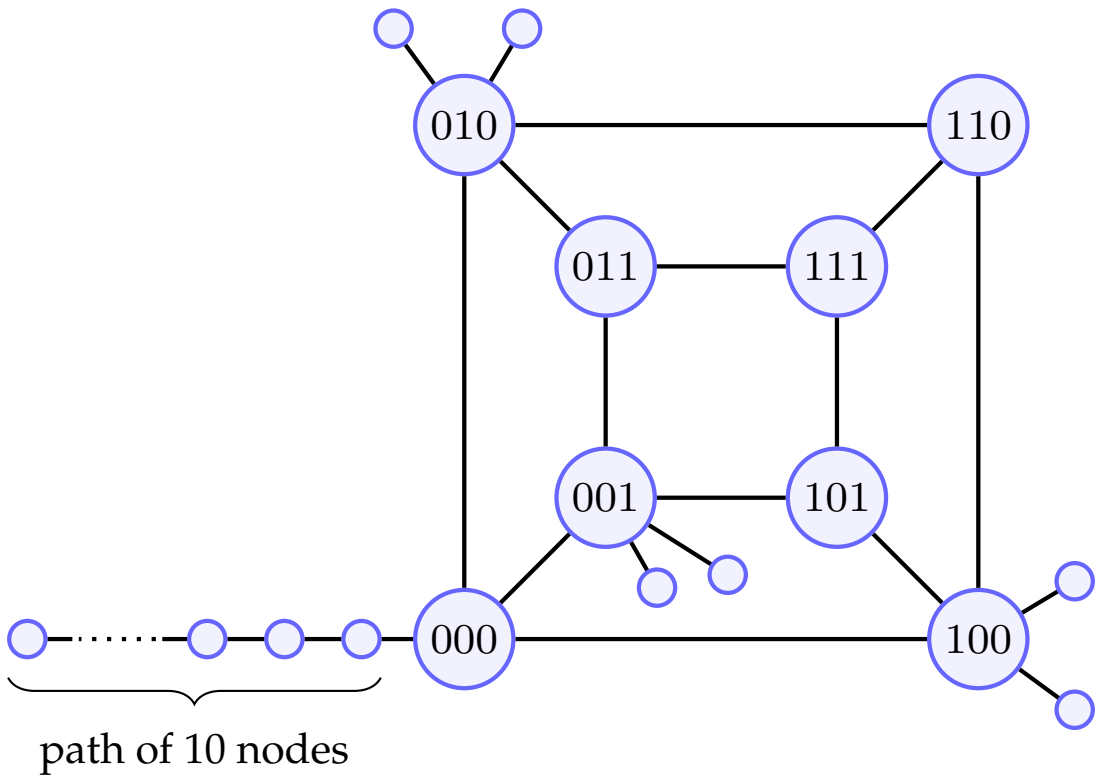

\emph{Example.} Consider the network of Figure~\ref{fig:cube24}: the cube $Q_3$ on the binary strings $000,\dots,111$, with a path of ten nodes attached to $000$ and two pendant nodes attached to each of $100$, $010$ and $001$, so that $n=24$. This is a median network, and $000$ is its unique median. Each of the three $\Theta$-classes of the cube leaves $18=3n/4$ nodes on the side of $000$, and the only challenger whose interval from $000$ contains a cube is the antipode $111$, so $000$ is cube-shielded and hence coup-stable. No single neighbor of $000$ is closer than $000$ to all four supporters of $111$, but $000$ defeats $111$ by $20$ votes to $4$. Neither Proposition~\ref{prop:n2}, nor Proposition~\ref{fact:cubefree}, nor Theorem~\ref{thm:modular}, nor the Partition Theorem of Section~\ref{sec:partition} applies to this network.

\subsection*{A Modular Network with no Coup-Stable Node}

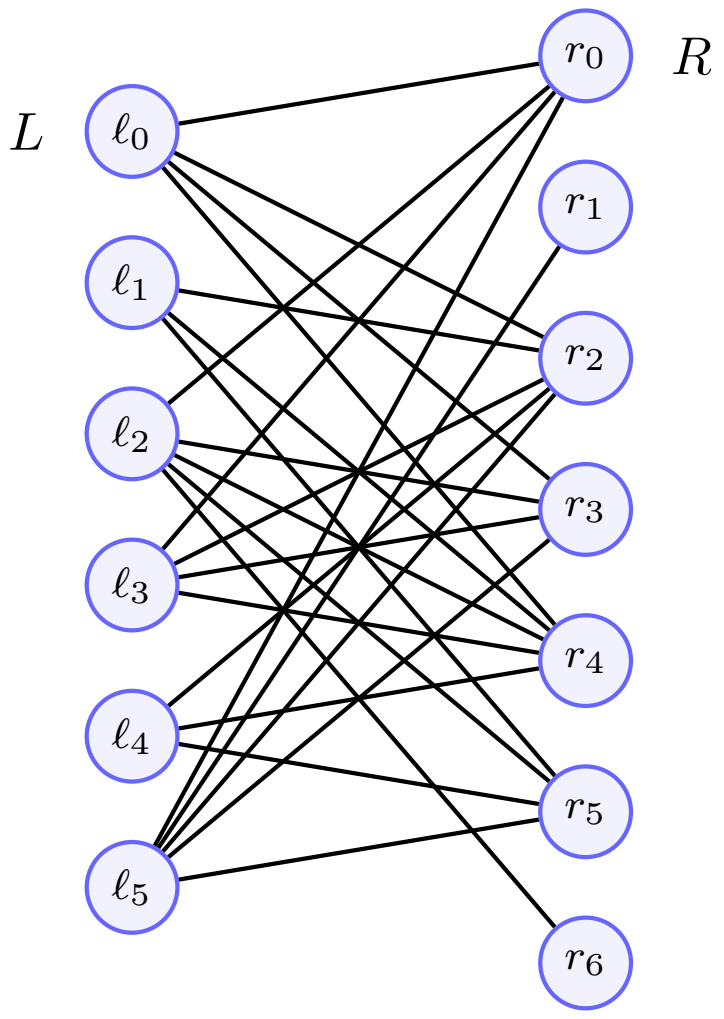
\begin{figure}[H]
\centering
\begin{tikzpicture}[
    node/.style={circle, draw=blue!60, fill=blue!5, thick, minimum size=6mm, inner sep=0pt, font=\scriptsize},
    edge/.style={thick}
]
\node[node] (l0) at (0,2.5)  {$\ell_0$};
\node[node] (l1) at (0,1.5)  {$\ell_1$};
\node[node] (l2) at (0,0.5)  {$\ell_2$};
\node[node] (l3) at (0,-0.5) {$\ell_3$};
\node[node] (l4) at (0,-1.5) {$\ell_4$};
\node[node] (l5) at (0,-2.5) {$\ell_5$};

\node[node] (r0) at (3,3)  {$r_0$};
\node[node] (r1) at (3,2)  {$r_1$};
\node[node] (r2) at (3,1)  {$r_2$};
\node[node] (r3) at (3,0)  {$r_3$};
\node[node] (r4) at (3,-1) {$r_4$};
\node[node] (r5) at (3,-2) {$r_5$};
\node[node] (r6) at (3,-3) {$r_6$};

\draw[edge] (l0)--(r0); \draw[edge] (l0)--(r2); \draw[edge] (l0)--(r3); \draw[edge] (l0)--(r4);
\draw[edge] (l1)--(r2); \draw[edge] (l1)--(r4); \draw[edge] (l1)--(r5);
\draw[edge] (l2)--(r0); \draw[edge] (l2)--(r3); \draw[edge] (l2)--(r4); \draw[edge] (l2)--(r5); \draw[edge] (l2)--(r6);
\draw[edge] (l3)--(r0); \draw[edge] (l3)--(r2); \draw[edge] (l3)--(r3); \draw[edge] (l3)--(r4);
\draw[edge] (l4)--(r2); \draw[edge] (l4)--(r4); \draw[edge] (l4)--(r5);
\draw[edge] (l5)--(r0); \draw[edge] (l5)--(r1); \draw[edge] (l5)--(r2); \draw[edge] (l5)--(r3); \draw[edge] (l5)--(r5);

\node at (-0.7,2.5) {\footnotesize $L$};
\node at (3.7,3) {\footnotesize $R$};
\end{tikzpicture}
\caption{The $13$-node modular network with parts $L=\{\ell_0,\dots,\ell_5\}$ and $R=\{r_0,\dots,r_6\}$. No node of this network is coup-stable.}
\label{fig:tight-modular}
\end{figure}

Figure \ref{fig:tight-modular} shows a connected, modular network with no coup-stable node.  The network is not a median network\footnote{$l_0, l_3, l_5$ have three common neighbors.} and it has a chordless 6 cycle (as discussed below).   

Network $g$ in Figure \ref{fig:tight-modular} is the bipartite network with parts $L=\{\ell_0,\dots,\ell_5\}$ and $R=\{r_0,\dots,r_6\}$, $n=13$, and neighborhoods
\[
\begin{array}{lll}
N(\ell_0)=\{r_0,r_2,r_3,r_4\}, & N(\ell_1)=\{r_2,r_4,r_5\}, & N(\ell_2)=\{r_0,r_3,r_4,r_5,r_6\},\\
N(\ell_3)=\{r_0,r_2,r_3,r_4\}, & N(\ell_4)=\{r_2,r_4,r_5\}, & N(\ell_5)=\{r_0,r_1,r_2,r_3,r_5\}.
\end{array}
\]

Direct verification confirms the network in Figure \ref{fig:tight-modular} is modular.\footnote{The network is the cube $Q_3$ with three of its nodes duplicated and two pendant nodes attached: $\ell_3$, $\ell_4$ and $r_3$ have the same neighbors as $\ell_0$, $\ell_1$ and $r_0$, respectively; $r_1$ and $r_6$ are pendant nodes; and the remaining eight nodes form $K_{4,4}$ minus a perfect matching, that is, $Q_3$. Since $Q_3$ is modular, and neither duplicating a node nor attaching a pendant node destroys modularity, this also shows directly that the pictured network is modular.} 
With $n=13$, a strict majority requires at least $7$ votes; every node loses to some challenger, so $\mathrm{CS}(g)=\varnothing$. For instance, the network median $\ell_2$ (with $\sigma(\ell_2)=21$, tied for minimal with $\ell_5$) loses to $r_2$: the seven nodes strictly closer to $r_2$ are $\ell_0,\ell_1,\ell_3,\ell_4,\ell_5$, each adjacent to $r_2$ and hence at distance $1$ while at distance $2$ from $\ell_2$, together with $r_2$ itself and $r_1$, which reaches $r_2$ in two steps through $\ell_5$ but reaches $\ell_2$ only in three. This is $7>6.5$, so $\ell_2$ is defeated.\footnote{The remaining nodes are checked the same way: $\ell_0\to r_5\ (7)$, $\ell_1\to r_5\ (8)$, $\ell_3\to r_5\ (7)$, $\ell_4\to r_5\ (8)$, $\ell_5\to r_4\ (7)$, $r_0\to \ell_5\ (7)$, $r_1\to \ell_5\ (12)$, $r_2\to \ell_5\ (7)$, $r_3\to \ell_5\ (7)$, $r_4\to \ell_2\ (7)$, $r_5\to \ell_5\ (7)$, $r_6\to \ell_2\ (12)$.} The network contains a chordless $6$-cycle, for example $\ell_0$--$r_0$--$\ell_2$--$r_5$--$\ell_1$--$r_2$--$\ell_0$ is a chordless 6-cycle,\footnote{The network is bipartite, so a chord could only join a left to right node: $l_0 r_5$, $l_2 r_2$ or $l_1 r_0$. None of these is a link.} consistent with some version of Theorem~\ref{thm:modular}'s hypothesis being necessary.

The openness condition cannot be dropped either: attaching two pendant nodes to a cube at $000$ and one to each of $011$, $101$ and $110$ gives a median network whose unique median $000$ loses to $111$ by seven votes to six, and which has no coup-stable node. 

\subsection*{A Non-Median Node that is Coup-Stable in a Modular Network}

\begin{figure}[H]
\centering
\begin{tikzpicture}[
    node/.style={circle, draw=blue!60, fill=blue!5, thick, minimum size=8mm, inner sep=0pt},
    edge/.style={thick}
]
\node[node] (N0) at (0,2.25)  {$1$};
\node[node] (N1) at (0,0.75)  {$2$};
\node[node] (N2) at (3,3)     {$3$};
\node[node] (N3) at (3,1.5)   {$4$};
\node[node] (N4) at (3,0)     {$5$};
\node[node] (N5) at (3,-1.5)  {$6$};
\foreach \r in {N2,N3,N4}{\draw[edge] (N0) -- (\r); \draw[edge] (N1) -- (\r);}
\draw[edge] (N0) -- (N5);
\end{tikzpicture}
\caption{A modular network where a non-median node is coup-stable: $K_{2,4}$ minus the edge $\{2,6\}$. The unique median is node $1$, yet node $2$ is also coup-stable: its shared neighbors $3,4,5$ are equidistant from $1$ and $2$ and abstain, so no challenger reaches a strict majority.}
\label{fig:k24-minus-e}
\end{figure}
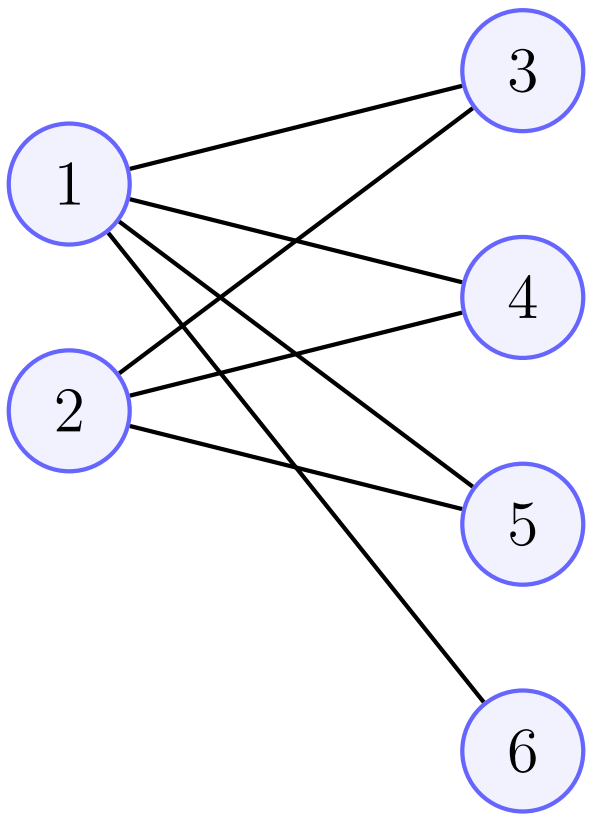

However, if there are multiple coup-stable nodes, then it is possible that there are some non-median nodes that are coup-stable as Figure \ref{fig:k24-minus-e} demonstrates.  

The network in Figure \ref{fig:k24-minus-e} is modular and it falls within the scope of Theorem~\ref{thm:modular}. 
Total sum of distances for nodes are $\sigma(1)=6$ and $\sigma(2)=8$, so $\mathrm{Med}(g)=\{1\}$ (uniquely). Yet node $2$ is coup-stable: the coalitions against $2$ are $P(1,2)=P(6,2)=\{1,6\}$ and $P(j,2)=\{1,6,j\}$ for $j\in\{3,4,5\}$, all of size $\le 3 = n/2$. So node $2$ is coup-stable without being a median: Theorem~\ref{thm:modular} says that every median is coup-stable, not that every coup-stable node is a median. 
The source of 2's coup stability is abstention: nodes $3,4,5$ are equidistant from $1$ and $2$ and so never support a coup of one against the other.\footnote{The same failure occurs outside the modular class too --- e.g.\ on the ``paw'' network (a triangle with one pendant), by the same abstention mechanism.}

\subsection*{A Non-Median Coup-Stable Node in a Split Network}

\begin{figure}[H]
\centering
\begin{tikzpicture}[
  node/.style={circle,draw=blue!60,fill=blue!5,thick,minimum size=7mm,inner sep=0pt,font=\footnotesize},
  win/.style={circle,draw=Green!60!black,fill=Green!12,thick,minimum size=7mm,inner sep=0pt,font=\footnotesize},
  edge/.style={thick}]
  \node[win] (a) at (0,0)     {$a$};
  \node[win] (b) at (2,0)     {$b$};
  \node[win] (c) at (1,1.3)   {$c$};
  \node[node] (p) at (-1.3,0) {$p$};
  \node[node] (q) at (3.3,0)  {$q$};
  \draw[edge] (a)--(b); \draw[edge] (a)--(c); \draw[edge] (b)--(c);
  \draw[edge] (a)--(p); \draw[edge] (b)--(q);
\end{tikzpicture}
\caption{The shaded nodes are coup-stable: $a,b$ are the network medians, and $c$, the apex, is a coup-stable non-median.}
\label{fig:bull}
\end{figure}
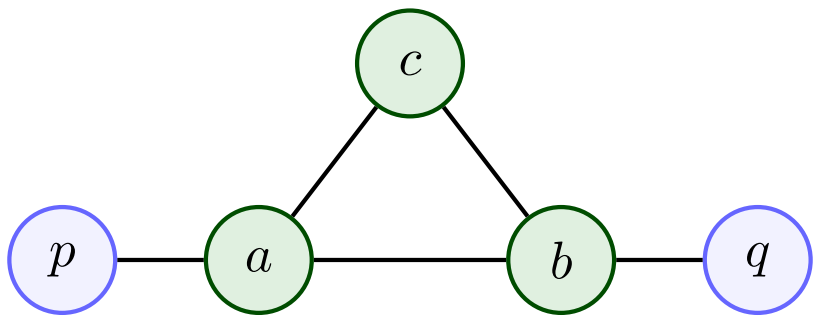

Figure \ref{fig:bull} gives an example of a coup-stable node that is not a median. A triangle $a,b,c$ with a pendant leaf $p$ at $a$ and a pendant leaf $q$ at $b$, so $n=5$, $K=\{a,b,c\}$, $I=\{p,q\}$. Node $c$ is not a median and it is coup-stable.

Total summed distances to other nodes are $\sigma(a)=\sigma(b)=5$ and $\sigma(c)=6$, so $\mathrm{Med}(g)=\{a,b\}$, yet $\mathrm{CS}(g)=\{a,b,c\}$: node $c$, with degree $2<n/2$, is coup-stable purely from abstention. Against $a$, both $b$ and $q$ are equidistant and abstain, leaving $P(a,c)=\{a,p\}$, size $2<2.5$, and symmetrically $P(b,c)=\{b,q\}$; against the pendants, $P(p,c)=\{p\}$ and $P(q,c)=\{q\}$. Proposition~\ref{prop:split-CS} is the full characterization behind this, with the nested-split degree rule of Proposition~\ref{prop:nested-split} as the special case where the added structure collapses the conditions to a simple degree threshold.

\subsection*{A Non-Median Node that Defeats Every Other Node}

This section gives the details of the example at the end of Section~\ref{sec:nonmedian}. Take three separate copies of the network of Figure~\ref{fig:counterexample-multi}, with nodes labeled $\{1,2,3,\dots\}$, $\{1',2',3',\dots\}$ and $\{1'',2'',3'',\dots\}$, and keep all nodes separate except that $1=1'=1''$ and $6=6'=6''$. The result is three overlaid copies of that network that intersect at just the two nodes $1$ and $6$, so that $n=41$.\footnote{So, $6$ is connected to $2,3,2',3',2'',3''$, which are all distinct nodes. $1$ is connected to $4,5,9,4',5',9',4'',5'',9''$. Then, node $2$ has connections $5,6,7$, while node $2'$ has connections $5',6,7'$, and node $2''$ has connections $5'',6,7''$, etc.} We show that node $1$ is the unique median, and that node $6$ is the unique coup-stable node and defeats every other node by a strict majority.

Gluing the copies at $1$ and $6$, which are three steps apart in each copy, preserves distances within each copy; by symmetry, the table lists one node of each class other than $6$.
\begin{center}
\begin{tabular}{lrrr}
\toprule
Node $x$ (in any copy) & $\sigma(x)$ & $|P(6,x)|$ & $|P(x,6)|$\\
\midrule
$1$ & $111$ & $25$ & $16$\\
$2$, $3$ & $131$ & $26$ & $15$\\
$4$, $5$ & $140$ & $21$ & $11$\\
leg at $1$, depth $1$ & $146$ & $25$ & $10$\\
leg at $1$, depth $2$ & $183$ & $31$ & $10$\\
leg at $1$, depth $3$ & $222$ & $31$ & $3$\\
legs at $2$, $3$, depth $1$ & $166$ & $26$ & $3$\\
legs at $2$, $3$, depth $2$ & $203$ & $38$ & $3$\\
legs at $2$, $3$, depth $3$ & $242$ & $38$ & $2$\\
\bottomrule
\end{tabular}
\end{center}
Since $\sigma(6)=120$, node $1$ is the unique median. Every coalition $P(6,x)$ has at least $21>41/2$ members, so $6$ defeats every other node and is the only node that can be coup-stable; and no coalition $P(x,6)$ has more than $16$ members, so $6$ is coup-stable.

\subsection*{Proof of Corollary~\ref{cor:tree-fragile-instances}}
Each part applies Proposition~\ref{thm:tree-fragile}, which requires a neighbor $j$ of $i$ and a node $k\notin B_j\cup\{i\}$ with $d(i,k)\ge2$ and $|B_j|+|T_k|>n/2$. (i) For $n$ odd, $i=m^*=(n+1)/2$ is the unique median by Corollary~\ref{thm:tree}. Take $j=m^*-1$, so $B_j=\{1,\dots,m^*-1\}$ and $|B_j|=(n-1)/2$, and any $k\ge m^*+2$, so $d(i,k)\ge2$ and $T_k=\{k,\dots,n\}$ has $|T_k|\ge1$. Then $|B_j|+|T_k|\ge(n+1)/2>n/2$. There are $n-m^*-1=(n-3)/2$ such $k$, and by symmetry as many mirror-image links $\{m^*+1,k\}$ with $k\le m^*-2$, giving $n-3$ in total. For $n$ even, take $i=m$ and $j=m+1$, so $B_j=\{m+1,\dots,n\}$ and $|B_j|=n/2$, and $k=m-2$, so $d(i,k)=2$ and $|T_k|=m-2\ge1$ since $n\ge6$. Then $|B_j|+|T_k|=n-2>n/2$. (ii) If a tree has two medians $i$ and $j$, they are adjacent by Corollary~\ref{thm:tree}. Since each is a median, every branch at either of them has at most $n/2$ nodes. The branch at $i$ containing $j$ and the branch at $j$ containing $i$ partition $N$, so each has exactly $n/2$ nodes. Thus $|B_j|=n/2$, and the node $k$ on $i$'s side with $d(i,k)\ge2$ assumed in the statement has $|T_k|\ge1$, giving $|B_j|+|T_k|>n/2$. (iii) Let the median $i$ have exactly two neighbors, and let $j$ head the larger of the two branches, so $|B_j|\ge(n-1)/2$. The other branch has at least $n-1-\lfloor n/2\rfloor\ge2$ nodes when $n\ge5$, so it contains nodes $k$ with $d(i,k)\ge2$; any such $k$ has $|T_k|\ge1$, giving $|B_j|+|T_k|\ge(n+1)/2>n/2$. \hfill$\square$

\subsection*{Proof of Proposition~\ref{prop:core-margin}}
Fix $i\in K$ and a challenger $j\ne i$; we compute $|P(j,i)|$.

If $j\in I$: every clique node $k\ne i$ has $d(k,i)=1\le d(k,j)$, so $k$ never strictly prefers $j$. Every independent node $v\ne j$ has $d(v,i)\le2$ and $d(v,j)\ge2$, so $v$ never strictly prefers $j$ either. Hence $P(j,i)=\{j\}$ and $|P(j,i)|=1$.

If $j\in K\setminus\{i\}$: every other clique node $k\notin\{i,j\}$ has $d(k,i)=d(k,j)=1$, so $k$ never strictly prefers $j$. An independent node $v$ has $d(v,i)=1$ if $v\in N_I(i)$ and $d(v,i)=2$ otherwise, and likewise for $j$; so $v$ strictly prefers $j$ to $i$ exactly when $v\in N_I(j)\setminus N_I(i)$. Together with $j$ itself, $P(j,i)=\{j\}\cup(N_I(j)\setminus N_I(i))$, so $|P(j,i)|=1+|N_I(j)\setminus N_I(i)|$.

By definition, using the strict-majority threshold
$\lfloor n/2\rfloor+1$,
\[
\mu(i) \;=\; \lfloor n/2\rfloor+1-\max_{j\ne i}|P(j,i)| \;=\; \lfloor n/2\rfloor-
\max_{j\in K\setminus\{i\}}|N_I(j)\setminus N_I(i)|.
\]
If $K=\{i\}$, there is no core challenger and
$\mu(i)=\lfloor n/2\rfloor$ from the independent-challenger case.

For the second claim, suppose $N_I(i')\subseteq N_I(i)$ for two clique nodes $i,i'$. For every rival $l\notin\{i,i'\}$, $N_I(l)\setminus N_I(i)\subseteq N_I(l)\setminus N_I(i')$, since removing the larger set $N_I(i)$ removes at least as much as removing $N_I(i')$; and $l=i'$ contributes $|N_I(i')\setminus N_I(i)|=0$ to $i$'s exposure term. So every term in $\max_{l}|N_I(l)\setminus N_I(i)|$ is dominated by the corresponding term in $\max_l|N_I(l)\setminus N_I(i')|$, giving $\mu(i)\ge\mu(i')$ by the formula just proved. On a nested split network the neighborhoods $\{N_I(k)\}_{k\in K}$ are totally ordered by inclusion, so this inequality chains across the whole core: margin is maximized exactly at the clique node with the largest periphery neighborhood. That node is, by definition, the one of maximum independent degree among clique nodes, which is precisely the median (Corollary~\ref{cor:split-hub}). 

Finally, for any median $i$ and core rival $j$, set
$x=|N_I(j)\setminus N_I(i)|$ and
$y=|N_I(i)\setminus N_I(j)|$. Since $i$ minimizes total
distance, $|N_I(i)|\ge|N_I(j)|$, hence $y\ge x$.
These two disjoint sets lie in $I$, so $2x\le x+y\le |I|$.
Consequently every median satisfies
\[
\mu(i)\ge \left\lfloor\frac n2\right\rfloor-
\left\lfloor\frac{|I|}{2}\right\rfloor
\ge \left\lfloor\frac{|K|}{2}\right\rfloor.
\] \hfill$\square$

\subsection*{Proof of Theorem~\ref{thm:ownties}}
\begin{proof}
Fix $j\in K\setminus(D\cup\{i\})$. Every node $v\notin D\cup R_D(i)$, $v\ne i,j$, that supported $j$ over $i$ before still does, and no such $v$ newly joins: if $v\in K\setminus(D\cup\{i\})$, $\{v,i\}$ is untouched, so $d'(v,i)=1$, the minimum possible, and $v$ never joins any coalition. If $v\in I\cap N_I(i)$, $\{v,i\}$ is untouched, so $d'(v,i)=1$ likewise. If $v\in I\setminus N_I(i)$ and $v\notin R_D(i)$, then by definition of $R_D(i)$, $v$ has some clique neighbor $x\notin D$, giving a surviving two-step route $v$-$x$-$i$ (both $\{v,x\}$ and $\{x,i\}$ untouched), so $d'(v,i)\le2$; a new supporter of $j$ needs $d'(v,j)=1$, and since $v$'s own links are unmodified, this holds in $g'$ exactly when $\{v,j\}\in g$ already, in which case $d(v,j)=1<2=d(v,i)$ (as $v\notin N_I(i)$), putting $v\in P(j,i)$ already.

Each $l\in D$ has $d'(l,i)\ge2$, since its own tie to $i$ is cut, while $\{l,j\}$ is untouched (only ties to $i$ are deleted), giving $d'(l,j)=1<d'(l,i)$: $l$ joins. Each $v\in R_D(i)$ has every clique neighbor in $D$, so every two-step route to $i$ is broken (each such route needs $\{x,i\}$ for some $x\in N(v)\subseteq D$, and all such links are gone), giving $d'(v,i)\ge3$; meanwhile $v$-$l$-$j$, for any $l\in N(v)\subseteq D$, has both links intact, giving $d'(v,j)\le2<d'(v,i)$: $v$ joins. These three sets, $P(j,i)$, $D$, and $R_D(i)$, are pairwise disjoint ($D$ abstained originally since $\{l,i\}$ was intact then; $R_D(i)\cap N_I(j)=\varnothing$, since every clique neighbor of a member of $R_D(i)$ lies in $D$ and $j\notin D$), which gives the stated count. For $j\in D$, the challenger is itself a member of $D$, contributing its own coalition rather than joining a rival's, and the same argument bounds the rest; for independent $j$, the same localization bounds the coalition by $\{j\}\cup D\cup R_D(i)$.

(a) Every rival's coalition in $g'$ has at most $\bar S(i)+|D|+r_D$ members. For a clique rival $j\notin D$,
\[
|P'(j,i)|\;=\;1+|N_I(j)\setminus N_I(i)|+|D|+r_D\;=\;|P(j,i)|+|D|+r_D
\;\le\;\bar S(i)+|D|+r_D ;
\]
a rival $j\in D$ commands at most $|P(j,i)|+|D|-1+r_D$, and an independent rival at most $1+|D|+r_D$, by the coalition bounds above. If $|D|+r_D<\mu(i)=\lfloor n/2\rfloor+1-\bar S(i)$, each of these numbers is at most $\lfloor n/2\rfloor$, so no rival has a strict majority.

(b) A rival $j^*\notin D$ attaining $i$'s exposure has $|P(j^*,i)|=\bar S(i)$, so it commands exactly $\bar S(i)+|D|+r_D$ in $g'$, which is a strict majority exactly when $|D|+r_D\ge\mu(i)$: $i$ is deposed in that case, and survives otherwise by (a). \qedhere
\end{proof}

\subsection*{Proof of Proposition~\ref{prop:addition-cost}}
\begin{proof}
Fix a rival $j\in K\setminus\{i\}$ and an addition set $E_+$ of size $q$, added anywhere in the network. Write $s_j$ for the supply of $j$: the number of independent nodes other than $j$ adjacent to neither $i$ nor $j$.

Take $v\in P'(j,i)\setminus P(j,i)$, $v\ne j$. Since additions only shrink distances, $d'(v,i)\le d(v,i)\le2$. If $v\in N_I(i)$, then $d'(v,i)=1$ already, so $v$ can never newly prefer $j$; hence $v\in I\setminus N_I(i)$, and $d'(v,i)=2$ whenever $v$ newly supports $j$. For $v$ to newly support $j$, $d'(v,j)=1$ is required; if $\{v,j\}\in g$ already, then since $v\notin N_I(i)$, $d(v,j)=1<2=d(v,i)$ already, putting $v$ in $P(j,i)$, contrary to assumption. So $\{v,j\}\notin g$, forcing $\{v,j\}\in E_+$. Thus every new supporter of $j$ is a supply-eligible independent node reached by an added link at $j$; since $E_+$ has $q$ links total,
\[
|P'(j,i)| \;\le\; |P(j,i)|+\min(q,s_j).
\]
Deposing $i$ through $j$ requires $2|P'(j,i)|\ge n+1$, i.e.\ $\min(q,s_j)\ge t_j$ where $t_j:=\lfloor n/2\rfloor+1-|P(j,i)|$; this forces both $q\ge t_j$ and $s_j\ge t_j$.

\emph{Attainment.} If $s_j\ge t_j$, add links from $j$ to $t_j$ supply-eligible independent nodes. Each becomes a genuine new supporter, giving $|P'(j,i)|=|P(j,i)|+t_j$, and therefore
\[
|P'(j,i)| \;=\; |P(j,i)|+t_j \;=\; \lfloor n/2\rfloor+1,
\]
a strict majority. So deposing $i$ through a clique rival $j$ costs exactly $t_j$ additions when $s_j\ge t_j$, and is impossible through $j$ when $s_j<t_j$. An independent rival $j$ is never cheaper. It starts with the single vote $|P(j,i)|=1$, and a new supporter $v$ of $j$ must become adjacent to $j$ through an added link (since $d'(v,i)\le2$ forces $d'(v,j)=1$, and the original neighbors of $j$ are clique nodes, which never prefer $j$ to $i$); so $j$ needs $\lfloor n/2\rfloor$ additions and as many nodes outside $N_I(i)$, in which case the clique rival attaining $i$'s exposure also qualifies and needs only $\mu(i)\le\lfloor n/2\rfloor$ additions. Since deposing $i$ overall means deposing it through some rival, minimizing over the clique rivals gives
\[
\delta_+(i) \;=\; \min\{t_j : j\in K\setminus\{i\},\ s_j\ge t_j\}
\]
(taken to be $\infty$ if no rival qualifies).

For $j\in K\setminus\{i\}$, put
$e_j=|N_I(j)\setminus N_I(i)|$ and
$c_i=|I\setminus N_I(i)|$. Since
$|P(j,i)|=1+e_j$ and $s_j=c_i-e_j$, we have
\[
t_j=\lfloor n/2\rfloor-e_j=\mu(i)+E_i-e_j,
\qquad E_i=\max_{k\in K\setminus\{i\}}e_k.
\]
If $c_i\ge \lfloor n/2\rfloor$, a rival attaining $E_i$
has $s_j\ge t_j$ and can depose $i$ using exactly
$t_j=\mu(i)$ additions. No rival can depose $i$
using fewer, since each addition recruits at most one
additional supporter and $\mu(i)$ votes are needed.

If $c_i<\lfloor n/2\rfloor$, $i$ and its original
neighbors cannot be recruited by any challenger
through link additions. Thus every challenger's coalition
has at most $1+c_i\le\lfloor n/2\rfloor$ votes, so deposition
by link additions is impossible. This establishes the
claimed characterization. \qedhere
\end{proof}

\subsection*{Proof of Theorem~\ref{thm:pendant}}
A pendant $\ell$ attached at $v$ has $d(\ell,h)=1+d(v,h)$ for every original node $h$, so $\ell$ joins challenger $j$'s coalition against $i$ if and only if $d(v,j)<d(v,i)$, i.e.\ if and only if $v$ itself joins $j$'s coalition (or $v=j$). Fix a challenger $j\ne i$: at most all $q$ pendants can join $j$'s coalition, so the new coalition size satisfies $|P'(j,i)|\le|P(j,i)|+q$ against a new total of $n+q$ voters, and $|P(j,i)|+q\le(n+q)/2$ exactly when $q\le n-2|P(j,i)|$. Taking the worst $j$ over all original challengers gives survival for every placement when $q\le\rho(i):=n-2\bar S(i)$, where $\bar S(i)=\max_{j\ne i}|P(j,i)|$.

A pendant $\ell$ itself is harmless as a challenger: if attached at $i$, every original node and every fellow pendant prefers $i$, so $P'(\ell,i)=\{\ell\}$; if attached elsewhere at $v\ne i$, any voter preferring $\ell$ to $i$ also prefers $v$ to $i$ (an original node $h$ with $1+d(h,v)<d(h,i)$ has $d(h,v)<d(h,i)$; a fellow pendant at $v$ preferring $\ell$ requires $d(v,i)\ge2$, in which case it also prefers $v$), so $\ell$'s coalition against $i$ is contained in $v$'s and binds no harder than $v$ already does.

For the second claim, take $q=\rho(i)+1$ and place all $q$ pendants at a challenger $j^*$ attaining the margin, so $v=j^*$ and every pendant joins $j^*$'s coalition (since $d(j^*,j^*)=0<d(j^*,i)$). Then
\[
|P'(j^*,i)|-\frac{n+q}{2}
=\frac{q-(n-2|P(j^*,i)|)}{2}
=\frac{q-\rho(i)}{2}
=\frac12>0
\]
so $j^*$'s enlarged coalition is a strict majority and $i$ is deposed. Since $\mu(i)=\lfloor n/2\rfloor+1-\bar S(i)$,
$\rho(i)=2\mu(i)-2+(n\bmod 2)$; hence one new pendant
can depose a stable incumbent precisely when $n$ is even and
$\mu(i)=1$. \hfill$\square$

\subsection*{Proof of Proposition~\ref{prop:leafdel}}
Recall that on a tree, $x$ is a median if and only if every branch of the tree at $x$ (each component of the tree with $x$ removed) contains at most half of the nodes of the tree. Let $x$ be a median of the tree $T'$ obtained after deleting leaf $\ell$ from $T$, so $T'$ has $n-1$ nodes and every branch of $T'$ at $x$ has size at most $(n-1)/2$. In $T$, the branches at $x$ are the same as in $T'$ except that $\ell$ either forms a new branch by itself (if its unique neighbor is $x$) or joins the branch that contains its unique neighbor. So every branch of $T$ at $x$ has size at most $(n-1)/2+1$, and only the branch containing $\ell$ can possibly exceed $n/2$; a branch consisting of $\ell$ alone does not, since $n\ge3$.

If no branch of $T$ at $x$ exceeds $n/2$, then $x$ is already a median of $T$, proving the claim in that case. Otherwise the $\ell$-branch $B$ satisfies $n/2<|B|\le(n-1)/2+1=(n+1)/2$, which for integers forces $n$ odd and $|B|=(n+1)/2$. Let $y$ be the node of $B$ adjacent to $x$. In $T$, the branch at $y$ containing $x$ has $n-(n+1)/2=(n-1)/2\le n/2$ nodes, and every other branch at $y$ lies inside $B\setminus\{y\}$, of size at most $(n-1)/2$; so every branch of $T$ at $y$ has at most $(n-1)/2\le n/2$ nodes, making $y$ a median of $T$. Since $y$ is adjacent to $x$, this proves the claim. \hfill$\square$

\subsection*{Iterated Coup Stability on Hierarchies}

The following proposition formalizes the following point: in an iteratively coup-stable hierarchy, a node with a single child is immune only if that child is a leaf, so no two consecutive single-subordinate links can both be immune. Consequently, the path $\mathsf{Path}_n$ admits an iteratively coup-stable rooting if and only if $n\le5$, whereas every complete binary tree admits one.

\begin{proposition}
\label{prop:immunizable}
In an iteratively coup-stable hierarchy, a node with a single child is sub-coup-stable only if that child is a leaf, so no two consecutive single-subordinate links can both be sub-coup-stable. Consequently, the path $\mathsf{Path}_n$ admits an iteratively coup-stable rooting if and only if $n\le5$, whereas every complete binary tree (one in which every non-leaf node has two children and all leaves are at the same depth) admits one.
\end{proposition}

\subsection*{Proof of Proposition~\ref{prop:immunizable}}
The balance condition applies recursively at every node, so a hierarchy is iteratively coup-stable if and only if the root is balanced and each child subtree, rooted at its child, is itself iteratively coup-stable.

(i) If $i$ has a single child $c$, balance at $i$ requires $|T_c|\le|T_i|/2=(|T_c|+1)/2$, which forces $|T_c|\le1$, i.e.\ $c$ is a leaf. So two consecutive single-subordinate links, $i$ over $c$ and $c$ over a further single child, cannot both be sub-coup-stable, since the second would force $c$'s child to be a leaf while $c$ itself would then need to be a leaf too for $i$'s own balance --- contradicting $c$ having a child at all.

(ii) In $\mathsf{Path}_n$ rooted at any node, each side of the root is a chain, i.e.\ a sequence of single-child links; by (i), the top node of any chain of length two or more must have its (only) child be a leaf, so every chain has length at most two. Two chains of length at most two on either side of the root give $n\le1+2+2=5$; rooting $P_5$ at its center realizes this bound, with two arms of two nodes each, both sub-coup-stable by direct check. For $n\ge6$, any choice of root leaves some arm of length at least three, whose top node has a single child heading a subtree of at least two nodes, violating (i).

(iii) In a complete binary tree, a subtree of height $h$ has $2^h-1$ nodes, and each of its two child subtrees has height $h-1$, hence $2^{h-1}-1\le(2^h-1)/2$ nodes, satisfying balance; this holds at every internal node by the same computation applied recursively, and leaves trivially satisfy balance (no children), so the whole tree is iteratively coup-stable. \hfill$\square$

\subsection*{Alternative Definitions of Coup Stability}
\label{sec:four-notions}

There are two distinctions that matter in defining coup-stability.
\begin{itemize}
\item[(i)] When does a challenger $j$ beat an incumbent $i$? 
Does it require a strict majority, $|P(j,i)|>n/2$ (our definition), or simply a \emph{plurality}, $|P(j,i)|>|P(i,j)|$ so that more nodes strictly prefer $j$ than strictly prefer $i$.
\item[(ii)] When is $i$ stable? Does it simply require that $i$ is \emph{unbeaten} (our definition), or does it require that $i$ is \emph{dominant} so that $i$ actually beats every $j\neq i$.
\end{itemize}
The two choices give four definitions. Our definition of coup-stability turns out to be the most permissive one: unbeaten under strict-majority beating.

The four notions are ordered by implication. Let $D$ mean defeating every alternative and $U$ mean being unbeaten. Then
\[
 D_{\mathrm{majority}}\ \Rightarrow\ D_{\mathrm{plurality}}
 \ \Rightarrow\ U_{\mathrm{plurality}}
 \ \Rightarrow\ U_{\mathrm{majority}}.
\]
Indeed, strict-majority defeat implies plurality defeat because the opposing coalitions are disjoint, and plurality defeat is asymmetric. These two defeat relations coincide whenever no voter is indifferent between the two candidates. Thus unbeaten under strict majority, our definition, is the most permissive notion. Existence under this notion does not imply existence under any stronger notion; non-existence under our notion rules out existencen under all four. In particular, the modular non-existence example rules out every notion, while a nonmedian winner under the permissive notion need not be dominant. A strict-majority dominant node is unique and a strict local minimum of status, since for each neighbor $a$,
\[
 \sigma(a)-\sigma(i)=|P(i,a)|-|P(a,i)|>0.
\]
On trees and median networks this implies that the dominant node is a graph median. More generally, if a coup-stable median exists, a dominant node must equal that median, because the dominant node defeats every distinct alternative.

\subsection*{Resources and Willingness}
\label{sec:resources}

Our baseline takes distance-based preferences over leaders as given. Here we ground them in resources, which raises two further questions: whether the leader wants to lead, and whether a challenger wants to.

Suppose a leader $i$ controls a budget $X$. Each other member $j$ receives a transfer $\tau(d(i,j))$, where $\tau$ is positive and strictly decreasing, and $i$ keeps the remainder $X-A_i$, where $A_i:=\sum_{j\neq i}\tau(d(i,j))$ is $i$'s total obligation. A member's utility is the resources received. Members other than $i$ and $j$ then rank $i$ and $j$ exactly by distance, so the coalition supporting $j$ against $i$ is still $P(j,i)$.

Two new conditions arise:
\begin{itemize}
\item \textbf{Leader-compatibility.} Leader $i$ weakly prefers leading to following anyone else. Since $i$'s best alternative is a neighboring leader, this holds if and only if $X\ge A_i+\tau(1)$.
\item \textbf{Willingness.} A challenger $j$ is \emph{willing} against $i$ if $j$ strictly prefers leading to receiving transfers under $i$, that is, $X-A_j>\tau(d(i,j))$. Let $W(i)$ denote the set of willing challengers against $i$.
\end{itemize}

Leader $i$ is \emph{coup-stable under resource constraints} if $i$ is leader-compatible and no willing challenger $j\in W(i)$ has $|P(j,i)|>n/2$. Coup stability thus becomes a Condorcet condition on the willing challengers alone.

\begin{proposition}
\label{prop:resources}
If $X>\max_i A_i+\tau(1)$, the coup-stable leaders under resource constraints are exactly the coup-stable leaders of the baseline.
\end{proposition}

\noindent\emph{Proof.} When $X>\max_i A_i+\tau(1)$, every member is leader-compatible, and $X-A_j>\tau(1)\ge\tau(d(i,j))$ for all $i$ and $j$, so every challenger is willing. The condition on willing challengers is then the baseline condition on all challengers. \hfill$\square$

\medskip
With abundant resources, then, all the results of Section~\ref{sec:main} apply unchanged. When resources bind, leader-compatibility and willingness can fail for some members, and stability then depends on the budget $X$ as well as on the network. Two examples illustrate this.

\medskip
\noindent\textbf{Example (star).} In a star with center $1$, the center owes $A_1=(n-1)\tau(1)$ as leader, and a peripheral node owes $\tau(1)+(n-2)\tau(2)$. So the center is leader-compatible if and only if $X\ge n\tau(1)$, and a peripheral node if and only if $X\ge 2\tau(1)+(n-2)\tau(2)$, a strictly lower threshold. Against a peripheral incumbent, only the center can gather a majority ($n-1$ supporters), and no one can gather one against the center. Hence:
\begin{itemize}
\item if $X<2\tau(1)+(n-2)\tau(2)$, no leader is sustainable;
\item if $2\tau(1)+(n-2)\tau(2)\le X<n\tau(1)$, every peripheral node is coup-stable, because the center, though able to win, prefers remaining a follower;
\item if $X>n\tau(1)$, the center is the unique coup-stable leader.
\end{itemize}
Scarce resources thus favor less central leaders: centrality deters challengers, but it also raises the cost of leading.

\medskip
\noindent\textbf{Example (line).} On a line with nodes $1,\dots,n$, no one can gather a majority against a median, so a median $m$ is coup-stable exactly when it is leader-compatible, $X\ge A_m+\tau(1)$. A non-median node $i$ can be beaten by any node between it and its reflection. The most dangerous of these is the farthest one, $j^*$, since $i$ offers it only the small transfer $\tau(j^*-i)$, so $j^*$ becomes willing to lead first. Node $i$ is therefore coup-stable only for $X$ in a window: at least $A_i+\tau(1)$, so that $i$ wants to lead, and at most $A_{j^*}+\tau(j^*-i)$, so that $j^*$ does not. These windows can be narrow or empty, and as $X$ rises the coup-stable set can jump, with ranges of $X$ in which no node is stable.

In symmetric networks such as complete networks and cycles, ties prevent any majority from forming, so stability reduces to leader-compatibility alone.

\subsection*{Discretionary Allocation}
\label{sec:discretionary}

In the resource-based extension, transfers are committed in advance and decline with distance. Suppose instead that a budget normalized to $1$ can be reallocated at will: any connected coalition holding a strict majority can impose any reallocation that makes each of its members strictly better off. An allocation is stable if no such coalition can block it. Call a node a \emph{veto node} if it belongs to every connected coalition with more than $n/2$ members.

\begin{proposition}
\label{prop:discretionary}
\begin{enumerate}
\item The stable allocations are exactly the divisions of the budget among the veto nodes. In particular, a stable allocation exists if and only if a veto node exists.
\item A node $v$ is a veto node if and only if every component of the network without $v$ has at most $n/2$ nodes. Every veto node is therefore a bridge node of a partitionable network, and hence a coup-stable median.
\item On a tree, the veto nodes are exactly the medians. On a network that stays connected after removing any single node, there is no veto node, so no allocation is stable.
\end{enumerate}
\end{proposition}

\noindent\emph{Proof.} (1) A winning coalition $S$ can make all its members strictly better off exactly when it does not already hold the whole budget, so an allocation is stable if and only if every winning coalition holds the whole budget, that is, the budget sits only on nodes common to all winning coalitions. (2) A connected coalition avoiding $v$ lies within one component of the network without $v$, so a winning coalition avoiding $v$ exists if and only if some such component has more than $n/2$ nodes. When every component has at most $n/2$ nodes, the components themselves form the groups in the definition of a partitionable network with bridge node $v$, since every path between different components passes through $v$, and the last claim follows from Theorem~\ref{thm:partition}. (3) On a tree, the components of the network without $v$ are the branches at $v$, and all branches having at most $n/2$ nodes characterizes the median. On a network that stays connected after removing any single node, removing $v$ leaves a single component of $n-1>n/2$ nodes. \hfill$\square$

\medskip
Discretion thus selects within our coup-stable set rather than overturning it: whenever a stable allocation exists, the budget sits on coup-stable medians. Yet stable allocations rarely exist: no network that stays connected after removing any single node has one. A leader who can commit to a fixed allocation rule escapes this instability, and transfers that decline with distance are a natural such rule when the network mediates access.

\end{document}